\documentclass[preprint,pteplogo]{ptephy_v2}
\preprintnumber{XXXX-XXXX}

\usepackage{boites}
\numberwithin{equation}{section}
\usepackage{amsmath}	

\usepackage{amsmath}
\usepackage{amssymb}
\usepackage{cases}
\usepackage{enumitem}

\usepackage{bm}
\usepackage[subrefformat=parens]{subcaption}

\usepackage{version}	
\begin{document}
\title{Can the adiabatic time-dependent Hartree--Fock equation be solved from a potential minimum?
(II)\\
--- Instability at non-equilibrium points and determination of the collective path ---
}

\author[1,2,3]{Koichi Sato} 

\affil[1]{Faculty of Education, Kochi University, Kochi 780-8520, Japan}
\affil[2]{RIKEN Nishina Center, Wako 351-0198, Japan}
\affil[3]{Research Center for Nuclear Physics (RCNP), Osaka University, Ibaraki 567-0047, Japan}


\begin{abstract}
We investigate the numerical instability of the Villars ATDHF equation
rewritten into the ordinary differential equation (ODE) for the collective
coordinate operator $\hat Q$ at non-equilibrium points of the collective
potential.
We show that the numerical errors grow with each step
 when the ODE for the lowest mode is solved in the uphill direction with
 the finite-difference method.
This property of the error growth is common to the ASCC theory with the
second-order collective operator $\hat Q^{(2)}$.
Here, we propose a possible prescription to determine the collective path
by solving the differential equation from a minimum to a saddle
point.
This prescription is examined with the three-level Lipkin model, and
the excitation energies calculated with the reformulated Villars
equations for the low-lying states are in reasonable agreement with the
exact solution.
The difference between the results obtained with the reformulated Villars equations
and the conventional ASCC equations is small, which implies that
the conventional ASCC theory serves as a good prescription to avoid
the numerical instability in the Villars ATDHF equations.
\end{abstract}

\subjectindex{xxxx, xxx}

\maketitle

\section{Introduction}

In the preceding paper~\cite{Sato2026}, which is referred to as paper (I), we have
investigated the non-uniqueness of the solution to the Villars ATDHF
equations~\cite{Villars1977} by rewriting the Villars equation of $O(p)$ into an ordinary differential equation (ODE) for the
collective coordinate operator $\hat Q(q)$.
This reformulation of the Villars equations is based on the adiabatic
self-consistent collective-coordinate (ASCC) theory~\cite{Matsuo2000};
The ASCC equations without the $O(p^2)$ equation
can be regarded as the reformulation of the Villars equations.
We have seen that, depending on the curvature of the collective
potential and the mode of interest,  arbitrary constants in the general solution around a
potential minimum remain undetermined by the initial condition, which
implies that the solution is non-unique. 
For the lowest mode, the solution around a potential minimum contains
such undermined arbitrary constants while the solution around a saddle
point or a maximum is unique.

As seen in paper (I), to determine the solution uniquely around a
minimum, additional conditions are required to specify the values of the arbitrary constants.
In this paper, which is referred to as paper (II), we show that
 even if the degrees of freedom of the arbitrary constants in the
 solution around potential equilibrium points are fixed, numerical
 instability can
 occur when the ODE is solved with the finite-difference method.
 This is because of the error growth as explained below.
When the ODE is solved for $\hat Q_\lambda(q)$, due to
 numerical errors,
 the calculated value of $\hat Q_\lambda(q)$ contains
 the components of the other modes $\hat Q_{\mu\neq\lambda}$,
some of which are amplified with each step of the integration
of the ODE.
As we shall see in this paper, when the ODE is integrated in the uphill
direction of the collective potential, the components of the modes
higher (lower)
than the mode of interest are amplified (attenuated).
When the ODE is integrated in the downhill direction, the components of
the lower (higher) modes are amplified (attenuated).  
For the lowest mode $\hat Q_{\lambda =0}(q)$, when the ODE is integrated upward, the higher-mode
components $\hat Q_{\lambda >0}(q)$ that are mixed in the calculated
$\hat Q_{\lambda =0}(q)$ are amplified with each step, so the computation becomes
unstable. 
When the ODE is integrated downward, there are no lower modes for
$\lambda=0$, and the higher-mode contaminants are attenuated with each
step, that stabilizes the computation.

In the ODE for $\hat Q_{\lambda}(q)$, there are two sources of numerical instability: one is the
non-uniqueness of the solution around a potential equilibrium point
and the other is the error amplification with each step of the
integration, which will be investigated in this paper.
According to paper (I), the solution for the lowest mode around  a
saddle point is unique.
As neither of the two sources exists, the solution from a saddle point
to a minimum for the lowest mode is numerically stable.
This stability is consistent with
the results of
the Goeke--Reinhard ATDHF calculations \cite{Goeke1981,Goeke1983a, Goeke1983b}.
Since the ODE in the ASCC theory without $O(p^2)$ equation
(the reformulation of the Villars equations) and that in the ASCC theory
with $\hat Q^{(2)}$ have the same form, 
their properties on the error amplification/attenuation are similar.

In paper (I), we have introduced $\{\bm Q^{(L)}_\lambda\}$ dual to $\{\bm Q^{(1)}_\lambda\}$
and analyzed the non-uniqueness of the solution for $\bm Q^{(L)}_\lambda(q)$. 
In this paper, we show that the error amplification/attenuation occurs
also in the ODE for $\bm Q^{(L)}$.
In the ODE for $\bm Q^{(1)}_\lambda$ and that for $\bm Q^{(L)}_\lambda$,
the growing components and the decaying components are interchanged.
When the ODE for $\bm Q^{(L)}_\lambda$ is integrated in the uphill direction,
the components of the modes lower (higher)
than the mode of interest are amplified (attenuated).
When the ODE is integrated in the downhill direction, the components of
the higher (lower) modes are amplified (attenuated).
Thus, the upward integration for the lowest mode $\bm
Q^{(L)}_{\lambda=0}(q)$
is numerically stable.
Again, since the ODE for $\bm Q^{(L)}_\lambda(q)$
in the ASCC theory with $\hat Q^{(2)}$
and that in the ASCC theory without the $O(p^2)$ equation
have the same form, 
their properties on the error amplification/attenuation are similar.

To apply the theory to realistic systems, it is required to
solve the ODE from a potential minimum in the uphill direction.
Here, we present a possible algorithm for solving the ODE suppressing the error amplification,
together with numerical results obtained from the three-level Lipkin model~\cite{Li1970}.
In this approach, we first solve the ODE from a minimum to a saddle
point, and then solve the ODE in the opposite direction to obtain a more accurate solution.
The essential requirement for the algorithm is to reach the correct saddle
point starting from a minimum.
For the calculation from the minimum to the saddle point, 
it suffices to obtain an approximate solution 
as long as the correct saddle point is reached.
An effective algorithm for the ODE in the ASCC theory without the $O(p^2)$
equation can be used for the ODE in the ASCC theory with $\hat
Q^{(2)}(q)$, because they are identical in form aside from the numerical
coefficients and the contribution from the curvature term.
We demonstrate the application of the algorithm to the ODE in the ASCC
theory without the $O(p^2)$ equation.
The purpose of this paper is to elucidate
the reason behind the numerical instability observed in the past ATDHF calculations
and present a possible direction for developing an algorithm to solve
the ODE for $\hat Q(q)$ and determine the collective path.
This work is the first step toward the application of the ASCC theory
with $\hat Q^{(2)}(q)$ to realistic systems.



The paper is organized as follows.
In Sec. 2, we introduce the three-level Lipkin model
and show the basic equations in the present approach with the ODE for
$\hat Q(q)$ and those in the conventional ASCC theory.
In Sec. 3, we illustrate that the ODE for the lowest mode
can be solved stably from a saddle point to a minimum, but that the
integration in the opposite direction, i.e., from a minimum toward a
saddle point, is unstable, showing the numerical results.
We analyze the reason for the stability/instability of the integration,
regardless of the specific microscopic Hamiltonian,
 and show that 
the higher-mode (lower-mode) components are amplified (attenuated) with each step in integrating
the ODE upward, but that
the lower-mode (higher-mode) components are amplified (attenuated) with each step in integrating
the ODE downward.
In Sec. 4, we present a possible prescription to determine the collective path
by solving the ODE for $\hat Q(q)$ from a minimum and show that the
prescription works in the case of the three-level Lipkin model.
We compare the results obtained with the present and conventional ASCC calculations,  and
the exact solution.
Concluding remarks are given in Sec. 5.
In Appendix A, we show numerical results of the integration of the ODE from a
maximum to a saddle point in the three-level Lipkin model. 
According to Ref. \cite{Mukherjee1981} by Mukherjee and Pal,
the solution around a maximum is non-unique.
However, we have found that it is unique in paper (I). 
The conclusions of the two papers on the (non-)uniqueness of the solution are consistent for a minimum and
a saddle point, but they are not for a maximum. 
The calculated results support our conclusions in papers (I) and (II).
The solution around a maximum is unique,
and the integration in the downward direction is stable.


\section{Formulation}

\subsection{The three-level Lipkin model}

In this paper, we perform numerical experiments using the three-level
Lipkin model \cite{Li1970}.
We follow the formulation in Ref. \cite{Moya de Guerra1978}.
The three-level Lipkin model is a system consisting of $N$ fermions
distributed over three $N$-fold degenerate levels with energies
$\epsilon_0 < \epsilon_1 < \epsilon_2$.
The Hamiltonian is given by
\begin{align}
 \hat H = \sum_{i=0}^2 \epsilon_i K_{ii} +\frac{1}{2}\sum_{i<j}
 V_{ij}(K_{ij}^2+K_{ji}^2),
\label{eq:Hamiltonian}
\end{align}
where
\begin{align}
K_{ij}=K_{ji}^\dagger=\sum_{m=1}^N a_{im}^\dagger a_{jm} \,\,\,(i,j=0,1,2).
\label{eq:Kij}
\end{align}
Here, $a_{im}^\dagger$ and $a_{im}$ are creation and annihilation
operators of a fermion in the $m$-th substate of the $i$-th level.
$K_{ij}$ satisfies
\begin{align}
 [K_{ij}, K_{lm}]
 =\delta_{jl}K_{im}-\delta_{im}K_{lj},
\label{eq:[Kij,Klm]}
\end{align}
and
\begin{align}
 \sum_{i=0}^{2}K_{ii}^2
 =\hat N
\end{align}
is the particle number operator.

The ground state in the non-interacting system is given by
\begin{align}
 |N,0,0\rangle :=|0\rangle,
 \label{eq:g.s. with V=0}
\end{align}
for which
\begin{align}
 K_{00}|0\rangle =N|0\rangle, \,\,\, K_{ij}|0\rangle =0\,\,\, (j\neq 0, i=0,1,2).
\end{align}
$|0\rangle$ is the generating state of the representation $[N,0,0]$.
All states within this representation can be written as 
a linear combination of the basis states
\begin{align}
|N-A, n, A-n\rangle
=
\left[\frac{(N-A)!}{N!n!(A-n)!}\right]^{\frac{1}{2}}
K_{10}^n K_{20}^{A-n}|0\rangle.
\end{align}
According to the Thouless theorem \cite{Thouless1960,
Rowe1980, Ring1977, Suzuki1983},
the state vector is written in the form of 
\begin{align}
 |\phi(\lambda_1, \lambda_2)\rangle
& =\mathcal{N}\exp[\lambda_1K_{10}+\lambda_2K_{20}]|0\rangle \notag\\
 & =\mathcal{N}\sum_{A}^N\sum_{n=0}^A
\lambda_1^n\lambda_2^{A-n}\left[\frac{N!}{n!(A-n)!A!}\right]
 |N-A, n, A-n\rangle,
\end{align}
with
\begin{align}
 \lambda_i=\alpha_i+i\beta_i, \,\,\,(i=1,2), \\
 \mathcal{N}=(1+|\lambda_1|^2+|\lambda_2|^2)^{-\frac{1}{2}N}.
\end{align}
Here, we focus on the time-even Slater determinants.
Following Ref.~\cite{Moya de Guerra1978},
we set $\beta_1=\beta_2=0$ and put
\begin{align}
 \alpha_1=\tan\theta_1\cos\theta_2,\\
 \alpha_2=\tan\theta_1\sin\theta_2.
\end{align}
Then, the state vector is written as
\begin{align}
 |\phi(\theta_1,\theta_2)\rangle 
= \exp\left\{ \theta_1 [(K_{20}-K_{20})\cos\theta_2+(K_{10}-K_{01})\sin\theta_2]\right\}
 |0\rangle ,
\end{align}
which can be rewritten as
\begin{align}
 |\phi(\theta_1,\theta_2)\rangle 
= \exp[\theta_2 (K_{21}-K_{12})]\exp[\theta_1 (K_{10}-K_{01})]|0\rangle
:= U_2 U_1 |0\rangle . 
\end{align}
For later convenience, we define $U:=U_2 U_1$. 
Since the state with $\theta_1=0$ is the one where all the $N$ particles
sit in the level 0, our main interest is in the case with $\theta_1 \neq 0$.
The occupation numbers of the levels are given by
\begin{align}
 n_0 &= N\cos^2\theta_1,\\
 n_1 &= N\cos^2\theta_2\sin^2\theta_1,\\
 n_2 &= N\sin^2\theta_2\sin^2\theta_1 .
\end{align}
Here, we shall define $G_{ij}$ by
\begin{align}
 G_{ij}=UK_{ij}U^\dagger=U_2U_1K_{ij}U_1^\dagger U_2^\dagger .
\end{align}
Then, $G_{ij}$ satisfy the same SU(3) algebra (\ref{eq:[Kij,Klm]}),
and we have
\begin{align}
 G_{ij}|\phi(\theta_1, \theta_2)\rangle =U_2U_1K_{ij}|0\rangle ,
\end{align}
in particular,
\begin{align}
 G_{00}|\phi(\theta_1, \theta_2)\rangle &=N|\phi(\theta_1, \theta_2)\rangle ,\\
 G_{i 1}|\phi(\theta_1, \theta_2)\rangle &= G_{i 2}|\phi(\theta_1, \theta_2)\rangle 
=0\,\,\, (i=0,1,2) .
\end{align}
We shall define new fermion operators by
\begin{align}
 \alpha_{im}= U a_{im}U^\dagger= U_2U_1 a_{im}U_1^{-1} U_2^{-1} .
\end{align}
Then, the  new operators satisfy
\begin{align}
\alpha_{1m}|\phi(\theta_1, \theta_2)\rangle  
=\alpha_{2m}|\phi(\theta_1, \theta_2)\rangle  
=\alpha_{0m}^\dagger|\phi(\theta_1, \theta_2)\rangle  =0 .
\end{align}
The new and original fermion operators are related by the unitary transformation,
\begin{align}
 \alpha_{im}=\sum_j A_{ij}a_{jm}
\end{align}
with
\begin{align}
A&=
\begin{pmatrix}
\cos \theta_1             && \sin\theta_1 \cos \theta_2 && \sin\theta_1 \sin\theta_2 \\
-\sin\theta_1             &&  \cos\theta_1\cos\theta_2 && \cos\theta_1\sin\theta_2 \\
0                         &&  -\sin\theta_2             &&  \cos\theta_2
\end{pmatrix}.
\end{align}
Here, $A$ is an orthogonal matrix.
$G_{ij}$ can be written in terms of $\alpha_{im}$ as follows.
\begin{align}
 G_{ij}=\sum_m \alpha_{im}^\dagger \alpha_{jm} =\sum_{kl} A_{ik}A_{jl}K_{kl}.
\end{align}
We define $\beta^\dagger_{\mu m}$ by
\begin{align}
 \alpha _{0m}= \beta _{0m}^\dagger ,\,\,\ \alpha _{im}= \beta _{im} \,\,(i=1,2),
\end{align}
and then $|\phi\rangle$ is a vacuum with respect to $\beta_{\mu m}$.
\begin{align}
 \beta_{0m}|\phi\rangle = \beta_{1m}|\phi\rangle 
= \beta_{2m}|\phi\rangle =0.
\end{align}
With $G_{ij}$ written in terms of $\beta_{im}$, one can easily see that
\begin{align}
G_{i0}=\sum_m \beta_{im}^\dagger \beta_{0m}^\dagger, \,\,
G_{0i}=G_{i0}^\dagger= \sum_m \beta_{0m}\beta_{im} \,\,
\end{align}
are so-called A-terms (two-quasiparticle creation and annihilation terms), and that
\begin{align}
G_{00}=\sum_m \beta_{0m} \beta_{0m}^\dagger = N-\sum_m
 \beta_{0m}^\dagger \beta_{0m}, \,\,
G_{ij}=\sum_m \beta_{im}^\dagger \beta_{jm} \,\,
\end{align}
are B-terms (scattering terms).
In this paper, we follow the parametrization in Ref. \cite{Holzwarth1974}:
\begin{align}
\epsilon_{22}&=-\epsilon_{00}=\epsilon, \,\,\epsilon_{11}=0,\notag \\ 
V_{01}&=V_{02}=V_{12}=V, 
\end{align}
and we set $\epsilon=1$.
Then, the collective potential is given by
\begin{align}
& V(\theta_1, \theta_2)
=\langle \phi(\theta_1,\theta_2)| \hat H |\phi(\theta_1, \theta_2) \rangle \notag\\
=& -\epsilon N\left[
 \cos^2\theta_1 -\sin^2\theta_1\sin^2\theta_2
+\chi \sin^2\theta_1\left(\cos^2\theta_1 +\sin^2\theta_1 \sin^2\theta_2 \cos^2\theta_2\right)
 \right]
\label{eq:V(q)}
\end{align}
with
\begin{align}
\chi= V(1-N)/\epsilon .
\end{align}
As shown in Ref. \cite{Holzwarth1974}, there are  seven HF (Hartree--Fock) solutions
listed below.
\begin{align}
& \rm A: \theta_1=0,             & ^\forall \theta_2&   \quad\,\,&{\rm for} \,\, ^\forall \chi; \\
& \rm B: \theta_1=\frac{\pi}{2}, & \theta_2&=0,\pi    \quad\,\, &{\rm for} \,\, ^\forall \chi; \\ 
& \rm C: \theta_1=\frac{\pi}{2}, & \theta_2&=\pm \frac{\pi}{2}  \quad \,\, &{\rm for}
 \,\, ^\forall \chi ;\\
& \rm D:  \theta_1=\frac{\pi}{2}, & \cos 2\theta_2&=\frac{1}{\chi}  \quad\,\, &{\rm
 for} \,\,  \chi\geq 1 ;\\
& \rm E:  \cos 2\theta_1=\frac{1}{\chi}, & \theta_2&=0,\pi  \quad\,\, &{\rm
 for} \,\,  \chi\geq 1 ;\\
& \rm F:  \cos 2 \theta_1=\frac{2}{\chi}, & \theta_2&=\pm \frac{\pi}{2}  \quad\,\, &{\rm
 for} \,\,  \chi\geq 2 ;\\
& \rm G:  \sin^2 \theta_1=\frac{2\chi-3}{3\chi}, & \cos
 2\theta_2&=\frac{3}{2\chi -3}  \quad\,\, &{\rm
 for} \,\,  \chi\geq 3  .
\end{align}
For $\chi < 1$, A is the only minimum. For $1 \leq \chi \leq 3$, the
absolute minimum is E.
For $\chi >3$, G is the absolute minimum while D, E, and F are saddle points.
In this paper, we consider $\chi>3$.

\subsection{ASCC equations with and without the $O(p^2)$ equation}

In this paper, we perform numerical experiments for
the ASCC equations without the $O(p^2)$ equation (the
reformulated Villars equations).
The equations of motion in this approach are given by
\begin{equation}
 \delta \langle \phi(q)|\hat H -\partial_q V\hat Q
  |\phi(q)\rangle =0,
\label{eq:moving-frame HF}
\end{equation}
\begin{equation}
 \delta \langle \phi(q)|[\hat H , \hat Q] 
-\frac{1}{i}B(q)\hat P |\phi(q)\rangle =0,
\label{eq:moving-frame RPA1 wo Q2}
\end{equation}
and
\begin{align}
 \delta \langle \phi(q)|
[\hat H, \frac{1}{i}B(q)\hat P]
-B(q)C(q)\hat Q-\partial_q V B(q)D_q\hat Q
|\phi(q)\rangle =0.
\label{eq:dq moving-frame HF eq.}
\end{align}
Here, we choose the coordinate system with $B(q) \equiv 1$.
Equations (\ref{eq:moving-frame RPA1 wo Q2}) and (\ref{eq:dq
moving-frame HF eq.})
are written in the matrix form as below.
\begin{align} 
&
\begin{pmatrix}
\bm A- \bm B          & -\bm I\\ 
\partial_qV\bm D -\omega^2_\lambda\bm I & \bm A+ \bm B  \\
\end{pmatrix} 
\begin{pmatrix}
 \bm Q^{(1)}_\lambda \\ \bm P_\lambda 
\end{pmatrix}
 =
\begin{pmatrix}
\bm 0 \\ 
 \partial_qV \partial_q \bm Q^{(1)}_\lambda \\
\end{pmatrix}.
 \label{eq:mfRPA eqs.wo Q2 in matrix form}
\end{align}
These two equations are reduced to the ODE for $\bm Q_\lambda^{(1)}$ below. 
\begin{align}
&\partial_qV\frac{d}{dq}
  \bm Q^{(1)}_\lambda 
=    
\left[\left(\bm A+ \bm B \right)\left(\bm A- \bm B \right)
 +   \partial_qV\bm D_{\rm} 
  -\omega^2_\lambda
  \right]   \bm Q^{(1)}_\lambda.
\label{eq:mfRPA ODF wo Q2}
\end{align}
In the conventional ASCC theory,  the $O(p^2)$ equation of motion,
\begin{align}
& \delta \langle \phi(q)|
  [\hat H, \frac{1}{i}B\hat P]-B(q)C(q)\hat Q
-\frac{1}{2}
\partial_q V[[\hat H,  \hat Q],\hat Q]
|\phi(q)\rangle =0, \label{eq:moving-frame RPA2 wo Q2}
\end{align}
is employed instead of Eq. (\ref{eq:dq moving-frame HF eq.}).
In the matrix form, it becomes
\begin{align}
\left(\bm A+ \bm B \right)\bm P_\lambda
  -\omega^2_\lambda \bm Q^{(1)}_\lambda
 -  \frac{1}{2}\partial_qV\bm C_{\lambda} \bm Q^{(1)}_\lambda
=\bm 0.
\label{eq:mfRPA2 wo Q2 in matrix form}
\end{align}
By substituting the first equation of Eq. (\ref{eq:mfRPA eqs.wo Q2 in
matrix form})
into Eq. (\ref{eq:mfRPA2 wo Q2 in matrix form}),
we obtain the moving-frame RPA (random-phase approximation) equation
\begin{align}
\left[\left(\bm A+ \bm B \right)\left(\bm A- \bm B \right)
 -  \frac{1}{2}\partial_qV\bm C_{\lambda} 
  -\omega^2_\lambda
  \right]   \bm Q^{(1)}_\lambda=\bm 0.
\label{eq:mfRPA wo Q2 in matrix form}
\end{align}

In the ASCC theory, the canonical-variable conditions are imposed \cite{Matsuo2000}.
The canonical-variable conditions of $O(1)$ are given by
\begin{align}
 \langle \phi (q)| \hat Q(q)|\phi(q)\rangle =0,\label{eq:<Q>=0}\\
 \langle \phi (q)| \hat P(q)|\phi(q)\rangle =0.\label{eq:<P>=0}
\end{align}
These conditions are automatically satisfied if $\hat Q$ and $ \hat P$
consist of only A-terms.
The canonical-variable condition of $O(p)$ is given by
\begin{align}
 \langle \phi (q)| \partial_q \hat Q^{(1)}(q)|\phi(q)\rangle =-1. \label{eq:<dqQ>=-1}
\end{align}
From Eq. (\ref{eq:<dqQ>=-1}) and the $q$-derivative of Eq. (\ref{eq:<Q>=0}), we obtain
\begin{align}
 \langle \phi (q)| [\hat Q(q),\hat P(q)]|\phi(q)\rangle =i \label{eq:<[Q,P]]>=i}.
\end{align}

We show the expressions of the basic equations in the case of the three-level Lipkin model below.
The collective operators are given by
\begin{align}
 \hat Q_\lambda(q)& =Q^1_\lambda(q)\left( G_{10} + G_{01} \right)+Q^2_\lambda(q)\left(
 G_{20} + G_{02} \right), \\
\hat P_\lambda(q) & = i P_{\lambda,1}(q)\left( G_{10} - G_{01} \right)+iP_{\lambda,2}(q)\left(G_{20}
 - G_{02} \right) 
\end{align}
We assume that 
$Q^1_\lambda, Q^2_\lambda, P_{\lambda, 1}$, and $P_{\lambda, 2}$ are real.
Note that the collective operators above are written in terms of A-terms only,
which implies that the canonical-variable conditions of $O(1)$ are satisfied.
The moving-frame HF equation (\ref{eq:moving-frame HF}) is written as
\begin{align}
\epsilon
\sin\theta_1 \cos\theta_1
\left[
1+\sin^2\theta_2 -\chi \left(\cos2\theta_1
 +\frac{1}{2}\sin^2\theta_1\sin^2 2\theta_2 \right)\right]
-
\partial_qV Q^{1}_{\lambda=0}=0, 
\label{eq:mfHF1 matome}
 \\
\epsilon\sin\theta_1 \sin\theta_2 \cos\theta_2
\left(1 -\chi \sin^2\theta_1 \cos 2\theta_2 \right)
-
\partial_qV Q^{2}_{\lambda=0}=0. 
\label{eq:mfHF2 matome}
\end{align}
The canonical-variable condition (\ref{eq:<dqQ>=-1}) is written as
\begin{align}
\frac{d\theta_1}{dq} Q^1_{\lambda=0}
 +\sin\theta_1
\frac{d\theta_2}{dq} Q^2_{\lambda=0}
=\frac{1}{2N} .
\label{eq:mfHF constraint in su3}
\end{align}
The moving-frame HF equations (\ref{eq:mfHF1 matome}) and (\ref{eq:mfHF2 matome})
are solved with the constraint (\ref{eq:mfHF constraint in su3}).
The canonical-variable condition (\ref{eq:<[Q,P]]>=i}) becomes
\begin{align}
\bm Q_\lambda(q) \cdot \bm P_\lambda(q)
=\frac{1}{2N}. 
\end{align}
We show the matrix elements of $(\bm A-\bm B)$, $(\bm A+\bm B)$,
and $\bm D$ 
 in the ODE (\ref{eq:mfRPA
ODF wo Q2}) below.
\begin{align}
&(\bm A- \bm B)_{11}\notag \\
=& 
\epsilon\left[
\cos2\theta_1(1+\sin^2\theta_2) 
+\chi
\left\{
2 
-
\cos2\theta_1 
\left(
 \cos2\theta_1
+2\sin^2\theta_1 \sin^2\theta_2\cos^2\theta_2
\right)
\right\}\right],\\
&(\bm A- \bm B)_{12}=(\bm A- \bm B)_{21}\notag\\
=& 
\epsilon 
\cos\theta_1\sin\theta_2\cos\theta_2
\left[
1
+\chi
\sin^2\theta_1
(\sin^2\theta_2 -\cos^2\theta_2)
\right],
\\
&(\bm A- \bm B)_{22}\notag\\
=& 
\epsilon 
\left\{
\cos^2\theta_1 
+\cos^2\theta_2 -\sin^2\theta_1\sin^2\theta_2 
\right.
\notag \\
+&\left.
\chi
\left[
1 
+2\sin^2\theta_1\cos^2\theta_1
+2\sin^2\theta_1 \sin^2\theta_2\cos^2\theta_2 
+2\sin^4\theta_1 \sin^2\theta_2\cos^2\theta_2 
\right]\right\}, 
\\
%
%
%
&(\bm A+ \bm B)_{11}\notag \\
=& 
\epsilon 
\left\{
\cos 2\theta_1 (1+\sin^2\theta_2)
-\chi
\left[
\cos4\theta_1
 +2\sin^2\theta_1 (4\cos^2\theta_1-1) \sin^2\theta_2\cos^2\theta_2
\right]
\right\},
\\
& (\bm A+ \bm B)_{12}=(\bm A + \bm B)_{21}\notag\\
=& 
\epsilon \cos\theta_1\sin\theta_2\cos\theta_2\left[
1
-3\chi 
\sin^2\theta_1 
(\cos^2\theta_2 -\sin^2\theta_2)\right],
\\
&(\bm A+ \bm B)_{22}\notag\\
=& 
\epsilon 
\left[
\cos^2\theta_1  +\cos^2\theta_2 -\sin^2\theta_1\sin^2\theta_2
\right.
\notag\\
+&\left.\chi
 (
 2\sin^2\theta_1 \cos^2\theta_1 
 +8\sin^2\theta_1                \sin^2\theta_2 \cos^2\theta_2
 -2\sin^2\theta_1 \cos^2\theta_1 \sin^2\theta_2 \cos^2\theta_2 
 -1
 )
\right],
\end{align}
and
\begin{align}
 \bm D(q)=
\begin{pmatrix}
 0 & \cos\theta_1\frac{d\theta_2}{dq} \\
-\cos\theta_1\frac{d\theta_2}{dq} & 0
\end{pmatrix}
.
\end{align}

The equations of motion in the conventional ASCC theory is solved
iteratively~\cite{Hinohara2008}.
Also in the present approach with the ODE (\ref{eq:mfRPA
ODF wo Q2}), the basic flow of the iterative procedure
is the same as in the conventional ASCC calculation.
Suppose that the solutions up to  $q=q_0-\delta q$ have been obtained.
Then the solution at the next step $q=q_0$ is obtained through the
following procedure.
First we give the initial guess of $\bm Q_{\lambda}^{[\nu]}(q_0)$
and solve the moving-frame HF equations
(\ref{eq:mfHF1 matome})-(\ref{eq:mfHF constraint in su3})
to obtain
$(\theta_1^{[\nu]},\theta_2^{[\nu]}$, and $\partial_qV^{[\nu]})$,
with which we update the coefficients in the ODE.
We solve the updated ODE to obtain $\bm Q_{\lambda}(q_0)$.
We repeat this procedure until we reach the convergence.
For the initial guess of $\bm Q_{\lambda}(q_0)$, we use $\bm Q_{\lambda}(q_0-\delta q)$.



\section{Instability at non-equilibrium points}

\begin{figure}[htbp]
 \centering
\includegraphics[width=0.7\textwidth]{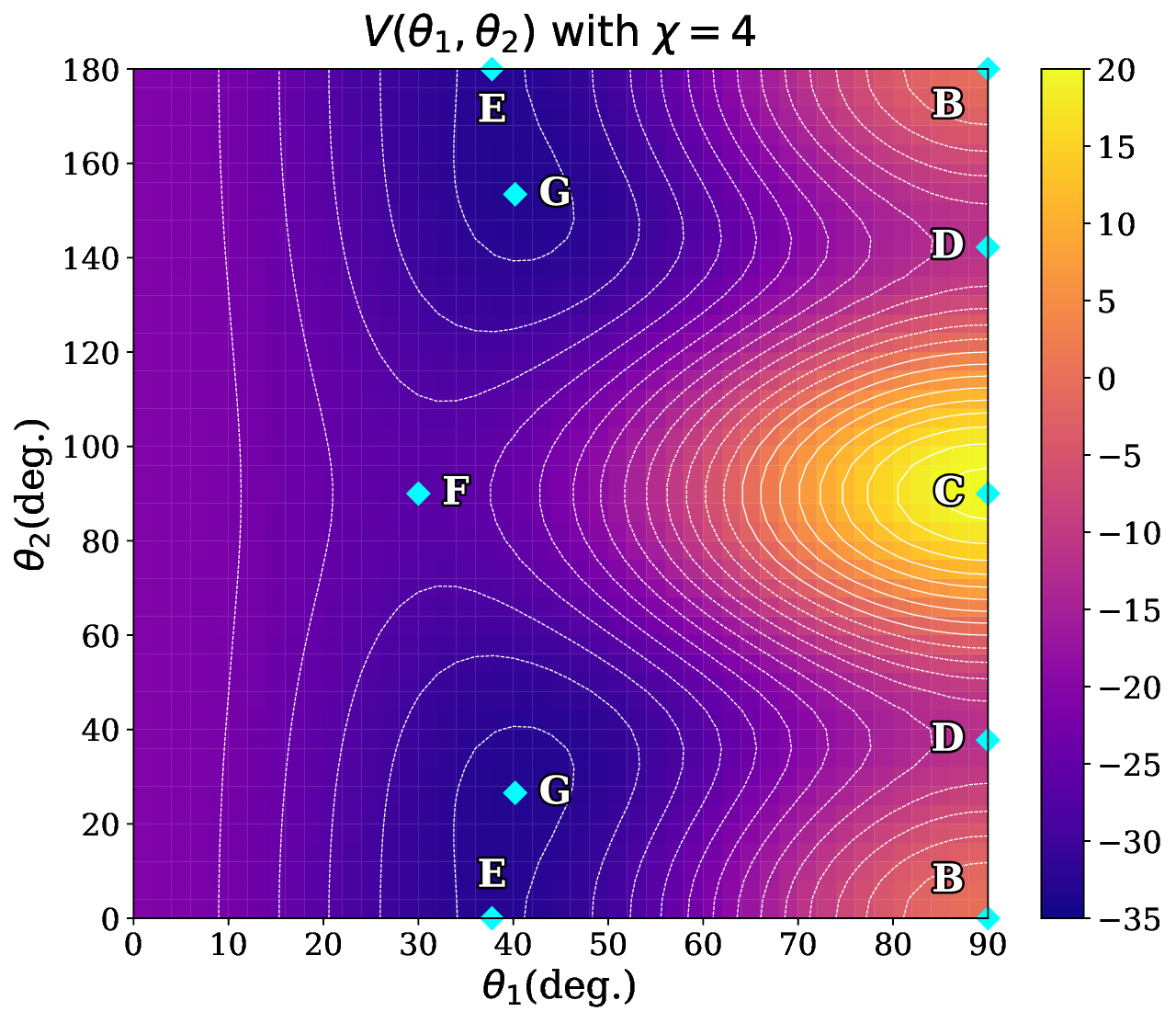}
 \caption{$V(\theta_1, \theta_2)$ for $N=21$ and $\chi=4.0$ for $(0 \leq \theta_1 \leq 90^\circ, 0\leq\theta_2\leq 180^\circ)$. 
The potential equilibrium points B-G are indicated by
diamonds. The contour lines are drawn at intervals of 2.5 within the range $[-35, 20]$.}
\label{fig:PES for chi=4}
\end{figure}

In this section, we show the results obtained by solving the moving-frame HF
equations (\ref{eq:mfHF1 matome})-(\ref{eq:mfHF constraint in su3}) and the ODE (\ref{eq:mfRPA ODF wo Q2}) from a potential minimum.
We set $\chi=4$ and $N=21$ for the results in this section.
Throughout this paper, we set the particle number $N=21$.
In Fig. \ref{fig:PES for chi=4}, we show the potential energy surface, 
in which the equilibrium points B, $\dots$, G are indicated by
diamonds. Here, only the region where $0^\circ\leq \theta_2\leq
180^\circ$
is plotted as $V(\theta_1,\theta_2)$ satisfies $V(\theta_1,-\theta_2)=V(\theta_1,\theta_2)$.
With $\chi=4$, G is the absolute minimum. D, E,and F are saddle points
while C and B are maxima. 
In this section, we analyze the numerical instability in solving the ODE
for $\bm Q_\lambda$ from the minimum G.
In Sec. 3.1,
we first show the numerical results of the integrations of the ODE from
the minimum G
toward the saddle points E and F, which exhibit numerical instability.
Then, we show that, regardless of the specific microscopic Hamiltonian, for the lowest mode,
the integration in the downhill direction 
is numerically stable while the upward integration is unstable.
As mentioned in Sec. 1, the reason for the numerical instability is the
error amplification with each step of the integration.
In Sec. 3.2,  we propose a possible prescription to solve the ODE from a minimum
to a saddle point and show the results of the calculation with the prescription.
The essential requirement is to reach the correct saddle point on the
collective path rather than obtaining an accurate solution from the minimum to the saddle point.
Once one reaches the correct saddle point, a more accurate solution can
be obtained by solving the ODE in the downhill direction from the saddle point.

\subsection{Numerical instability at ordinary points}

We shall compare the results for the lowest mode obtained by solving
the set of equations from the  minimum G with those from the saddle
points E and F.
As shown in paper (I), the solution around a saddle point is unique
while the solution around a minimum contains arbitrary constants $c_{0 i}\,(i>0)$
undetermined by the initial condition.
In order to determine the solution around the minimum, one has to fix
the degrees of freedom of such arbitrary constants. 
In the present case, $c_{01}$ is the only undetermined constant.
Here, we simply set $c_{01}=0$.
[See Sec. 5 of paper (I) for details on how to determine the solution
around the minimum.]
As we shall see in this section, the downward integration of the ODE from a
saddle point to a minimum is numerically stable,
which is consistent with the past ATDHF calculations
\cite{Goeke1981, Goeke1983a,Goeke1983b}.

\begin{figure}[h]
\centering
\begin{minipage}[b]{0.6\columnwidth}
    \centering
     \includegraphics[width=\columnwidth]{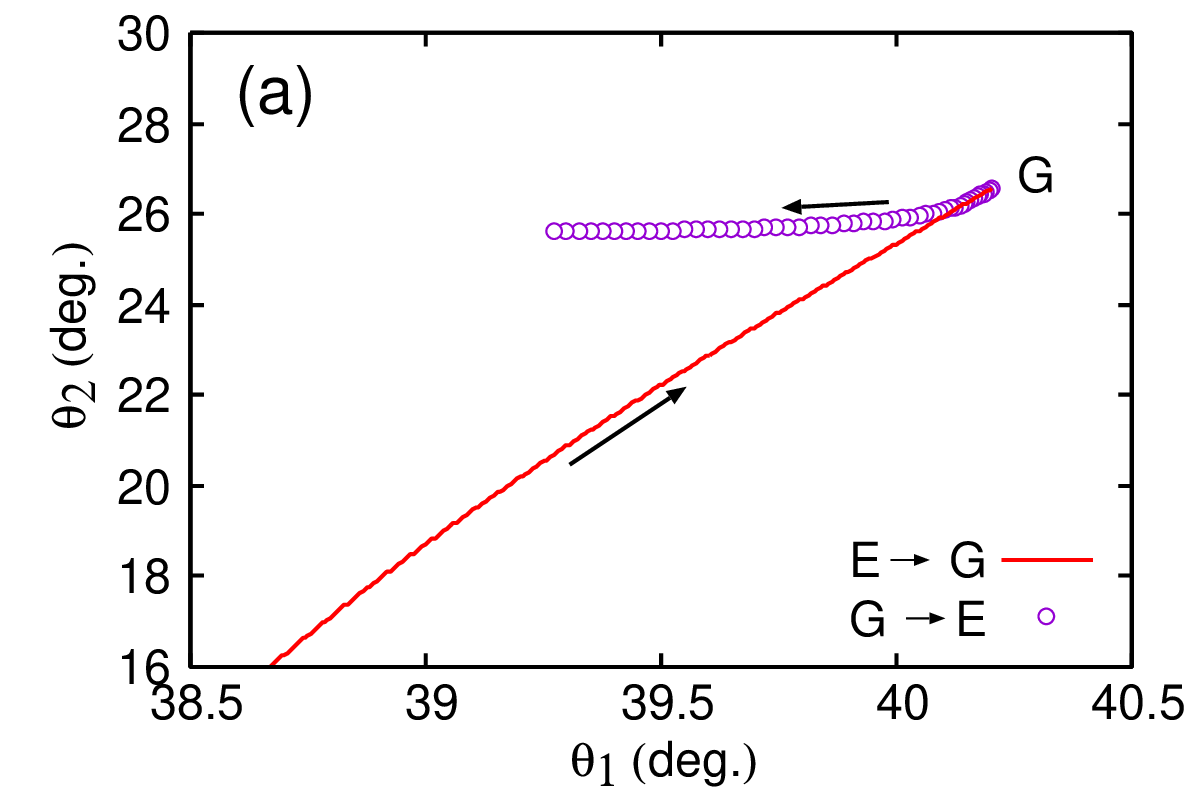}
    \label{fig:path_BDF1GtoE}
\end{minipage}
\begin{minipage}[b]{0.6\columnwidth}
    \centering
    \includegraphics[width=\columnwidth]{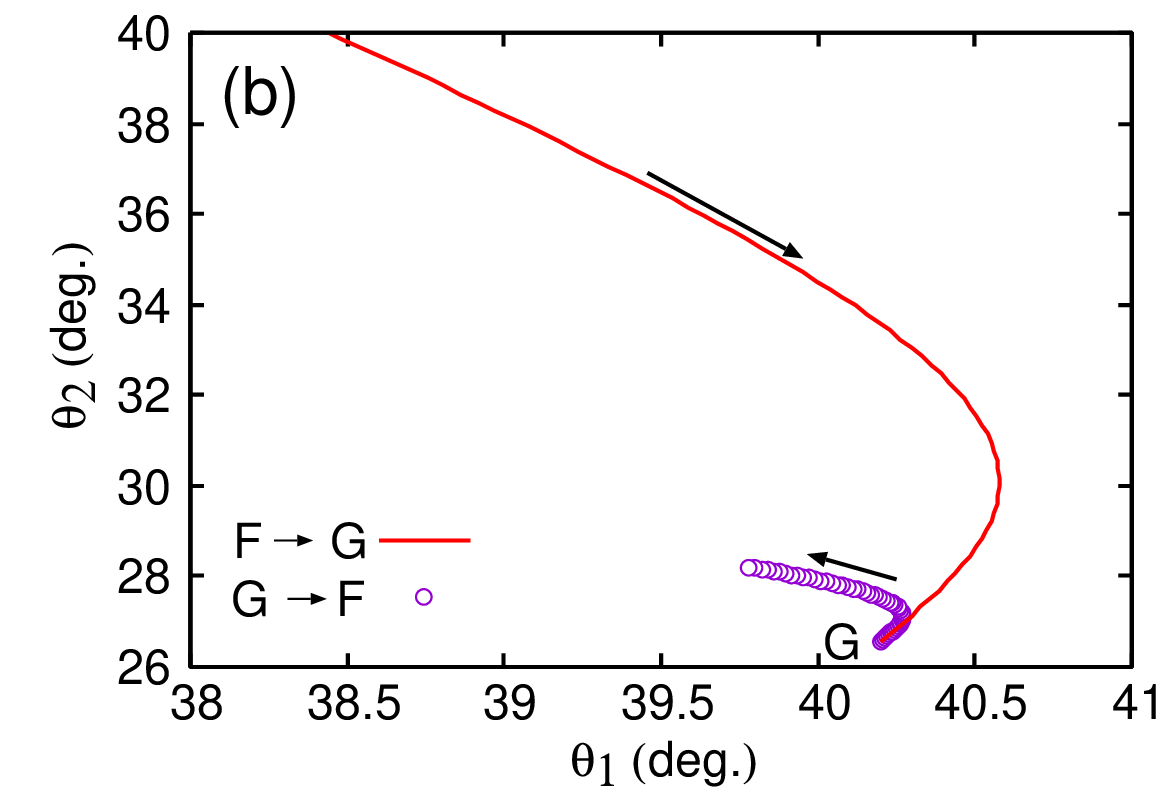}
    \label{fig:path_BDF1GtoF}
\end{minipage}
\caption{Collective path obtained by integrating the ODE for $\bm Q_{\lambda=0}(q)$ from G (open circles) in comparison with that obtained by the downward integration from E/F to G (solid line).}
 \label{fig:path_simpleBDF1}
\end{figure}

Figures \ref{fig:path_simpleBDF1}(a) and (b) show
the calculated results of the collective path  obtained by solving the
ODE from G toward E and from G toward F, respectively.
The results of the integration from G ($q=0$) by 50 steps
with $\delta q=1.0\times 10^{-3}$ and $\delta q=-1.0\times 10^{-3}$ 
are shown in Figs. \ref{fig:path_simpleBDF1}(a) and (b), respectively.
The collective paths obtained by solving from E to G and from F to G are
plotted with solid lines for comparison.
The solutions from G agree with those obtained by solving from E and F
only in the immediate vicinity of G, but they soon begin to deviate.
It was observed that both of the calculations from G to E and from G to F
did not converge at some points beyond $q=50\delta q$
when the computation was continued.
These results exhibit the numerical instability in solving the ODE in
the uphill direction from the minimum.

\begin{figure}[bt]
\centering
\begin{minipage}[b]{0.49\columnwidth}
    \centering
    \includegraphics[width=\columnwidth]{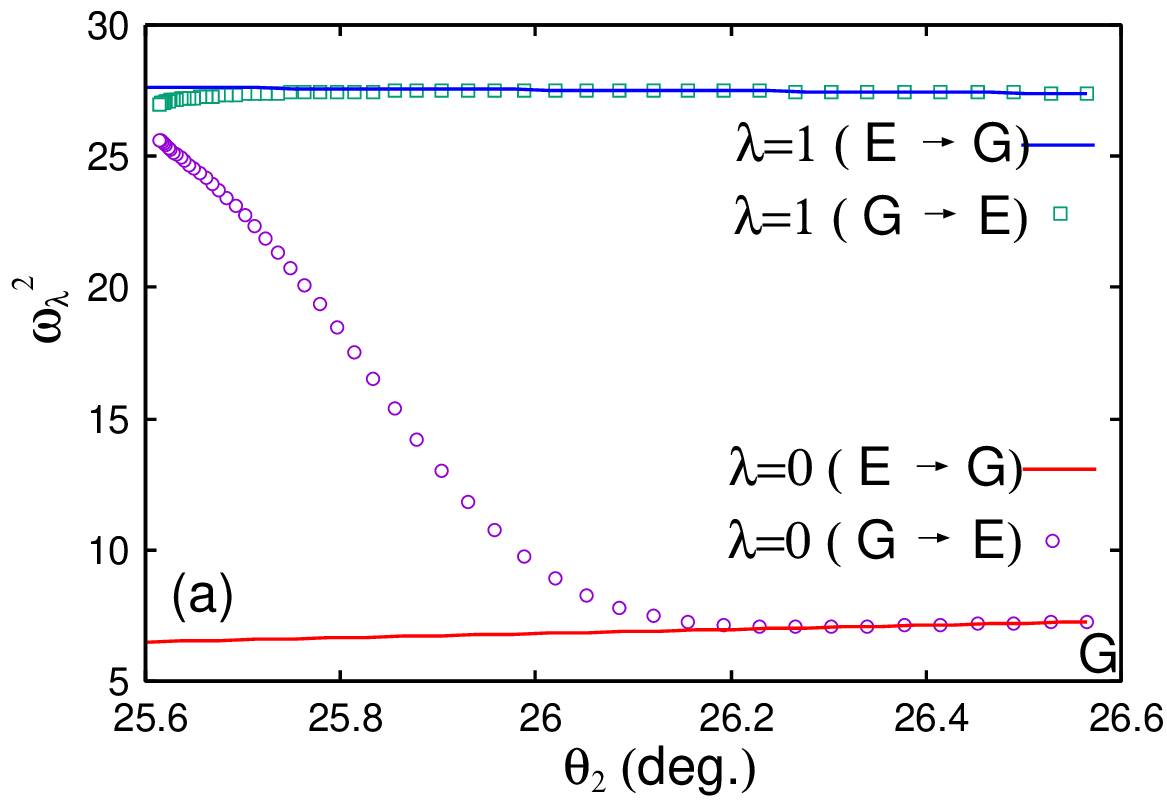}
    \label{fig:omega2_BDF1GtoE}
\end{minipage}
\begin{minipage}[b]{0.49\columnwidth}
    \centering
    \includegraphics[width=\columnwidth]{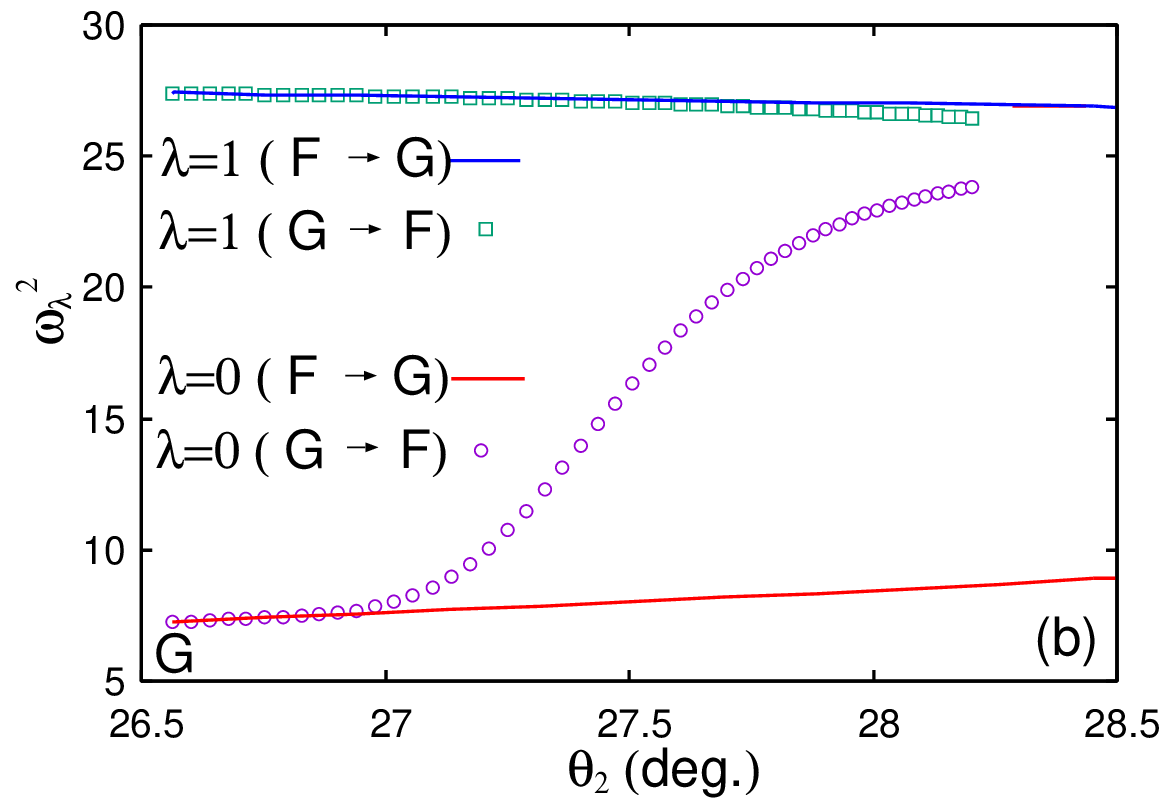}
    \label{fig:omega2_BDF1GtoF}
\end{minipage}
\caption{Eigenfrequencies squared $\omega_\lambda^2$ calculated from
 the minimum G ($\theta_2=26.57^\circ$)
 toward the saddle points E and F
are plotted with open circles for $\lambda=0$ and open squares for $\lambda=1$, respectively.
For comparison, $\omega^2_\lambda$ obtained with the integration from the saddle points 
are also plotted with solid lines.}
\label{fig:omega2 obtained with BDF1 from G}
\end{figure}

\begin{figure}[bt]
\centering
\begin{minipage}[b]{0.49\columnwidth}
    \centering
    \includegraphics[width=\columnwidth]{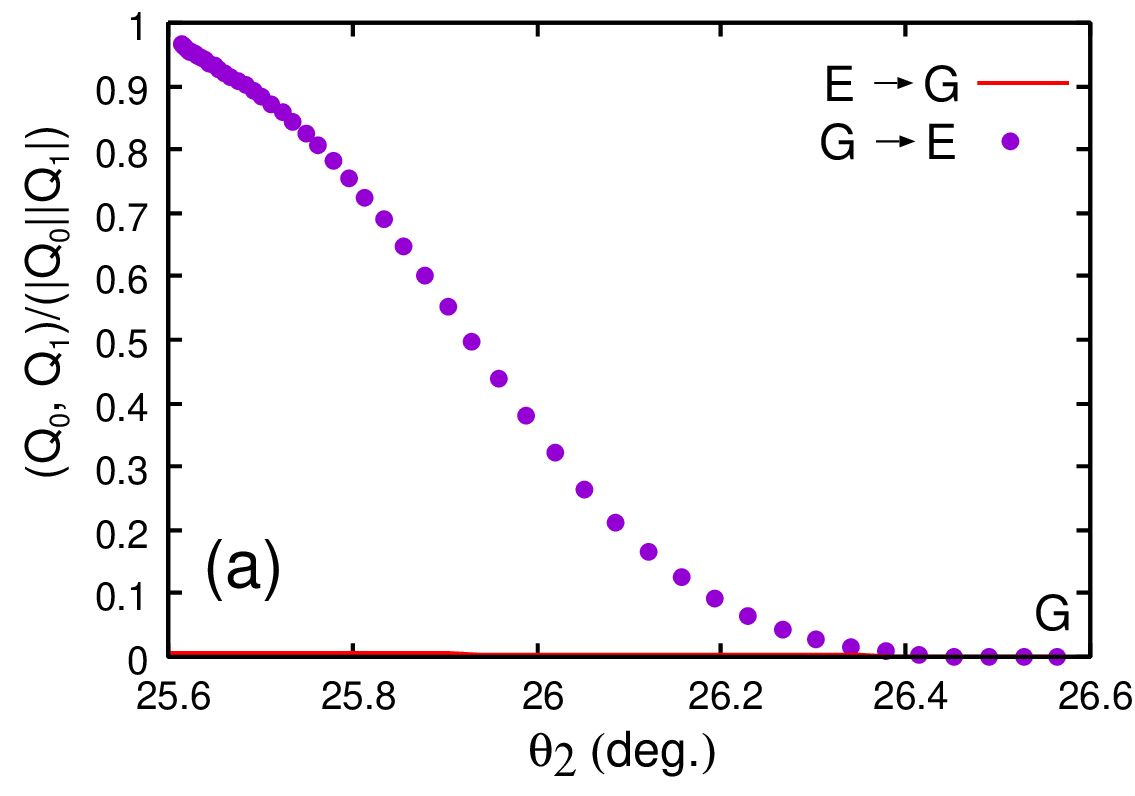}
    \label{fig:QuQs_BDF1GtoE}
\end{minipage}
\begin{minipage}[b]{0.49\columnwidth}
    \centering
    \includegraphics[width=\columnwidth]{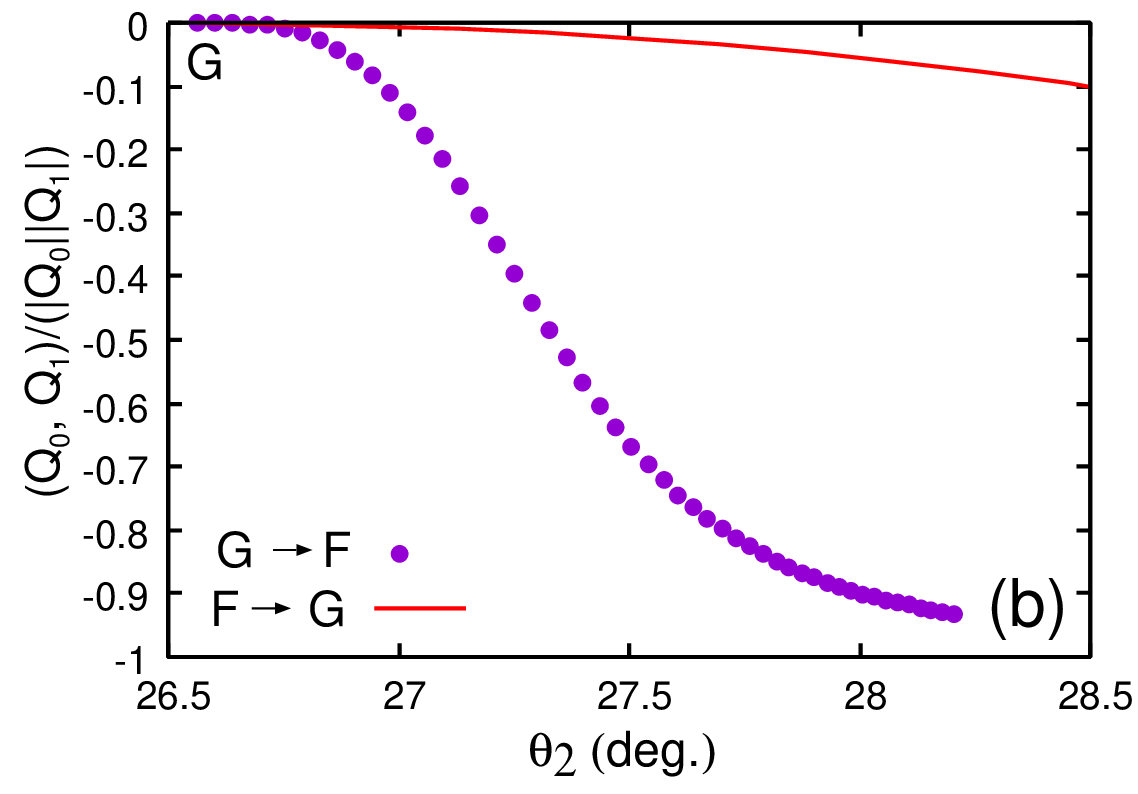}
    \label{fig:QuQs_BDF1GtoF}
\end{minipage}
\caption{Same as Fig. \ref{fig:omega2 obtained with BDF1 from G}
but for the overlap $(\bm Q_0\cdot \bm Q_1)/(|\bm Q_0|\cdot |\bm Q_1|)$.
The overlaps calculated from G are plotted filled circles.
The results calculated from the saddle points E and F are plotted with solid lines.
}
\label{fig:QuQs obtained with BDF1 from G}
\end{figure}

In order to clarify what is happening numerically,
Figs. \ref{fig:omega2 obtained with BDF1 from G} and \ref{fig:QuQs obtained with BDF1 from G}
are useful.
In Fig. \ref{fig:omega2 obtained with BDF1 from G}, we plot the
eigenfrequencies squared $\omega_{\lambda=0,1}^2$ obtained by solving the
ODE from the minimum G toward the saddle points E and F in comparison with
those obtained with the integration from E to G and from F to G.
To compare the results obtained with the integrations in the opposite directions,
they are plotted as functions of $\theta_2$ rather than $q$.
As shown in Fig. \ref{fig:N21chi4dq0.005_locals},
there is a one-to-one correspondence between $\theta_2$ and $q$
on the collective path obtained with the calculations
from E to G and from F to G. 
Both in the G-to-E and G-to-F calculations,
the eigenfrequency squared for the lowest mode $\omega_0^2$ 
obtained from G is in agreement with the result obtained from the
saddle point in the vicinity of G, but soon starts to deviate and approaches the value of the
highest mode $\omega_1^2$.

In Fig. \ref{fig:QuQs obtained with BDF1 from G},
we show the calculated results of the overlap between 
$\bm Q_{\lambda=0}(q)$ and $\bm Q_{\lambda=1}(q)$,
\begin{align}
\frac{\bm Q_{\lambda=0}(q)\cdot\bm Q_{\lambda=1}(q)}{|\bm Q_0(q)||\bm Q_1(q)|}.
\label{eq:overlap}
\end{align}
At the minimum G , the RPA solutions 
$\bm Q_{\lambda=0}(0)$ and $\bm Q_{\lambda=1}(0)$ are orthogonal to each
other, and their overlap vanishes.
On the collective paths obtained by solving the equations from
the saddle points, the magnitude of the overlap is small in the neighborhood
of G, and  $\bm Q_{\lambda=0}(q)$ and $\bm Q_{\lambda=1}(q)$ are almost orthogonal.
On the other hand, the overlaps obtained by solving the ODE from the
minimum G approach $1$ or $-1$ .
This is because the $\bm Q_{\lambda=1}(q)$ component mixes in 
the calculated values of $\bm Q_{\lambda=0}(q)$ as a contaminant due to numerical errors,
and it is amplified with integrating the ODE.
Finally, the $\bm Q_{\lambda=1}(q)$ component dominates over
the true $\bm Q_{\lambda=0}(q)$ component, which is the real target of
the calculation.
Note that the true values of $\bm Q_{\lambda=0}(q)$ and $\bm Q_{\lambda=1}(q)$
are not necessarily orthogonal to each other at non-equilibrium points.

Below we clarify the reason for this error amplification.
First, we consider a two-dimensional system for simplicity.
We denote the calculated and true values of 
$\bm Q_{\lambda}(q)$ by $\bm Q_{\lambda}^{\rm (calc)}(q)$ and $\bm
Q_{\lambda}^{\rm (true)}(q)$,
respectively.
The calculated value contains numerical errors and can be written as 
\begin{align}
 \bm Q_{\lambda=0}^{\rm (calc)}(q)=\left(1+\epsilon_{00}(q)\right)
 \bm Q_{\lambda=0}^{\rm (true)}(q)+ \epsilon_{01}(q)\bm Q_{\lambda=1}^{\rm (true)}(q).
\end{align}
The coefficients of the error terms  $\epsilon_{0i}(q)$ should be small
in magnitude but can not be completely zero.
The error in the normalization specified by $\epsilon_{00}(q)$ is not essential
for the analysis below, so we  put $\epsilon_{00}(q)=0$.
To simplify the notation, we denote the ODE (\ref{eq:mfRPA ODF wo Q2}) by
\begin{align}
\frac{d\bm Q_\lambda(q)}{dq}=\bm g_\lambda(q) \bm Q_\lambda(q)
\end{align}
with
\begin{align}
 \bm g_\lambda(q) =\frac{1}{\partial_qV}
\left[\left(\bm A+ \bm B \right)\left(\bm A- \bm B \right)
 +   \partial_qV\bm D_{\rm} 
  -\omega^2_\lambda
  \right].
\end{align}
We shall consider the simplest integration from $q=q_0-\delta q$ to $q=q_0$ with the
forward Euler method.
Then, $\bm Q_{\lambda=0}^{\rm (calc)}(q_0)$ is given by
\begin{align}
 &\bm Q_{\lambda=0}^{\rm (calc)}(q_0)
=\left[\bm I+\delta q\bm g_0(q_0-\delta q)\right] \bm Q_{\lambda=0}^{\rm (calc)}(q_0-\delta q)
\notag\\
=&
\left[\bm I+\delta q\bm g_0(q_0-\delta q)\right]
\bm Q_{\lambda=0}^{\rm (true)}(q_0-\delta q) 
+\epsilon_{01}
 \left[\bm I+\delta q\bm g_0(q_0-\delta q)\right]
 \bm Q_{\lambda=1}^{\rm (true)}(q_0-\delta q).
 \label{eq:Q_0(calc)(q0)}
\end{align}
The first term gives $\bm Q_{\lambda=0}^{\rm (true)}(q)$ at the next step.
\begin{align}
\left[\bm I+\delta q\bm g_0(q_0-\delta q)\right]
\bm Q_{\lambda=0}^{\rm (true)}(q_0-\delta q) 
=\bm Q_{\lambda=0}^{\rm (true)}(q_0)+O(\delta q^2)  
\end{align}
In the second term of Eq. (\ref{eq:Q_0(calc)(q0)}), the evolution operator for $\lambda=0$
is operated on the $\lambda=1$ component.
By rewriting $\bm g_{0}(q)$ as
\begin{align}
&\bm g_{0}(q)
=\bm g_{1}(q)
+\frac{\Delta \omega_{10}^2(q)}{\partial_qV(q)}
\end{align}
with $\Delta \omega_{10}^2(q)=\omega_1^2(q)-\omega_0^2(q)$,
the second term can be rewritten as
\begin{align}
&\epsilon_{01}
 \left[\bm I+\delta q\bm g_0(q_0-\delta q)\right]
\bm Q_{\lambda=1}^{\rm (true)}(q_0-\delta q)
\notag\\
=&
\epsilon_{01}
\left[
\bm Q_{\lambda=1}^{\rm (true)}(q_0) 
+\delta q \frac{\Delta \omega^2_{10}(q_0-\delta q)}{\partial_qV(q_0-\delta q)}
\bm Q_{\lambda=1}^{\rm (true)}(q_0-\delta q) 
\right]+O(\delta q^2)
\notag\\
=&
\epsilon_{01}
\left[I+\delta q \frac{\Delta \omega_{10}(q_0-\delta q)}{\partial_qV(q_0-\delta q)} 
\right]\bm Q_{\lambda=1}^{\rm (true)}(q_0) 
+O(\delta q^2),
\end{align}
Finally, Eq. (\ref{eq:Q_0(calc)(q0)}) is rewritten as
\begin{align}
 &\bm Q_{\lambda=0}^{\rm (calc)}(q_0)
=\bm Q_{\lambda=0}^{\rm (true)}(q_0)
+\epsilon_{01}
\left[I+\delta q \frac{\Delta \omega^2_{10}(q_0-\delta q)}{\partial_qV(q_0-\delta q)} 
\right]\bm Q_{\lambda=1}^{\rm (true)}(q_0) 
+O(\delta q^2).
\label{eq:Q(q0)calc with FDF1 in 2D}
\end{align}
One can see that, by a single step of the forward Euler integration, 
the error is transformed in the following way.
\begin{align}
\epsilon_{01}(q_0-\delta q) 
\rightarrow 
\epsilon_{01}(q_0)= 
\epsilon_{01}(q_0-\delta q) 
\left[1+\delta q \frac{\Delta \omega^2_{10}(q_0-\delta q)}{\partial_qV(q_0-\delta q)} 
\right].
\end{align}%
%
When $\delta q$ and $\partial_qV(q_0-\delta q)$ have the same sign, that
is, when the ODE is solved in the uphill direction, it follows from $\Delta \omega^2_{10}>0$ that
\begin{align}
1+\delta q \frac{\Delta \omega^2_{10}(q_0-\delta q)}{\partial_qV(q_0-\delta q)} >1,
\end{align}
which amplifies the numerical error.
When $\delta q$ and $\partial_qV(q_0-\delta q)$ have the opposite signs,
that is, when the ODE is solved in the downhill direction, the condition 
\begin{align}
-1<1+\delta q \frac{\Delta \omega^2_{10}(q_0-\delta q)}{\partial_qV(q_0-\delta q)} < 1
\end{align}
is met for sufficiently small $|\delta q|$, and the numerical error is  attenuated.

Similarly, 
after a single step of the backward Euler integration, 
the error is transformed as follows.
\begin{align}
\epsilon_{01}(q_0-\delta q) 
\rightarrow 
\epsilon_{01}(q_0)= 
\epsilon_{01}(q_0-\delta q) 
\left[1-\delta q \frac{\Delta \omega^2_{10}(q_0)}{\partial_qV(q_0)} 
\right]^{-1}.
\end{align}
In this case, the error decays when the ODE is integrated in the downhill direction.
When it is integrated upward, the error grows if the following condition is satisfied.
\begin{align}
-1 < 1-\delta q \frac{\Delta \omega^2_{10}(q_0)}{\partial_qV(q_0)} 
\Leftrightarrow 
\delta q \frac{\Delta \omega^2_{10}(q_0)}{\partial_qV(q_0)} < 2.
\end{align}
If the opposite inequality 
\begin{align}
\delta q \frac{\Delta \omega^2_{10}(q_0)}{\partial_qV(q_0)} > 2 
\label{eq:rdq>2}
\end{align}
is satisfied, then the error is attenuated.
However, for $|\delta q| \ll 1$, the condition (\ref{eq:rdq>2}) for the error
attenuation can be
satisfied only in the immediate vicinity of an equilibrium point.
At $q=q_0=m\delta q$, a point $m$ steps away from the equilibrium point $q=0$, 
\begin{align}
\delta q \frac{\Delta \omega^2_{10}(q_0)}{\partial_qV(q_0)} 
=\delta q \frac{\Delta \omega^2_{10}(m\delta q)}{\partial_q^2V(0)\cdot m\delta q+O(\delta q^2)} 
=\frac{1}{m}\frac{\omega_1^2(0)-\omega^2_{0}(0)}{\omega_0^2(0)}+O(\delta q) .
\end{align}
There, the condition (\ref{eq:rdq>2}) implies that $\omega_1^2(0) \gtrsim (2m+1)\omega_0^2(0)$.
After possible error attenuation over the first few steps from the minimum, 
the error grows with each step of the upward integration.  
So far, we have considered the Euler method, but the essential point of the analysis
does not change if we employ higher-order formulae such as the trapezoidal formula.
We shall denote the error amplification/attenuation factors in the forward and backward
Euler methods by
\begin{align}
 X_{\rm FDF1}(q_0)&=\left[1+\delta q \frac{\Delta
 \omega^2_{10}(q_0-\delta q)}{\partial_qV(q_0-\delta q)}\right] ,\\
 X_{\rm BDF1}(q_0)&=\left[1-\delta q \frac{\Delta \omega^2_{10}(q_0)}{\partial_qV(q_0)}\right]^{-1}. 
\end{align}
Here, F(B)DF1 stands for the forward (backward) difference formula of the first order.
Note that the vicinity of a potential equilibrium point is a dangerous region,
where the error amplification factor becomes large in magnitude.
Conversely, in the intermediate region away from equilibrium points, 
one can expect a moderate error amplification.

While we have considered a two-dimensional system so far,
the extension to the general case is straightforward.
The calculated value of $\bm Q_{\lambda}$ in the general case can be written as
\begin{align}
 \bm Q_{\lambda}^{\rm (calc)}(q)
 =\bm Q_{\lambda}^{\rm (true)}(q)
 + \sum_{\mu}\epsilon_{\lambda\mu}(q)\bm Q_{\mu}^{\rm (true)}(q),
\end{align}
and then Eq. (\ref{eq:Q(q0)calc with FDF1 in 2D}) is generalized as
\begin{align}
 &\bm Q_{\lambda}^{\rm (calc)}(q_0)
=\bm Q_{\lambda}^{\rm (true)}(q_0)
+\sum_{\mu\neq\lambda}\epsilon_{\mu\lambda}
\left[I+\delta q \frac{\Delta \omega^2_{\mu\lambda}(q_0-\delta q)}{\partial_qV(q_0-\delta q)} 
\right]\bm Q_{\mu}^{\rm (true)}(q_0) 
+O(\delta q^2)
\end{align}
with
\begin{align}
 \Delta \omega^2_{\mu\lambda}(q)=\omega^2_\lambda(q)-\omega^2_\mu(q).
\end{align}
By a single step of the forward Euler integration from $q=q_0-\delta q$ to $q=q_0$,
$\epsilon_{\lambda\mu}$ is transformed as
\begin{align}
\epsilon_{\lambda\mu}(q_0-\delta q) 
\rightarrow 
\epsilon_{\lambda\mu}(q_0)= 
\epsilon_{\lambda\mu}(q_0-\delta q) 
\left[1+\delta q \frac{\Delta \omega^2_{\mu\lambda}(q_0-\delta q)}{\partial_qV(q_0-\delta q)} 
\right].
\end{align}
With the backward Euler method, it is transformed as
\begin{align}
\epsilon_{\lambda\mu}(q_0-\delta q) 
\rightarrow 
\epsilon_{\lambda\mu}(q_0)= 
\epsilon_{\lambda\mu}(q_0-\delta q) 
\left[1-\delta q \frac{\Delta \omega^2_{\mu\lambda}(q_0)}{\partial_qV(q_0)} 
\right]^{-1}.
\end{align}
When the ODE is integrated upward, the higher-mode (lower-mode) components are amplified (attenuated).
Conversely,
when the ODE is integrated downward, the lower-mode (higher-mode) components are amplified (attenuated).

Now it is clear why the solution of the Villars ATDHF equations from a saddle point 
is stable.
For the lowest mode, the solution around a saddle point is unique.
If the calculated value of $\hat Q_{\lambda=0}(q)$ contains the higher-mode components
as contaminants, they are attenuated with each step of the downward integration.
This is the reason why the downward integration from a saddle point is numerically stable.
On the other hand, when integrating the  ODE  upward from a minimum, 
the solution for the lowest mode contains arbitrary constants that are not determined
by the initial condition, one has to fix the degrees of freedom of those arbitrary 
constants.
Even if this arbitrariness of the solution is removed, 
a slight contamination from higher-mode components grows 
with each step of integrating the ODE upward, 
which breaks down the computation.
In paper (I),  we have proposed a prescription 
to integrate the ODE from $q=0$ to the first step $q=\delta q$, 
which corresponds to the first-order difference formula. 
To reduce the numerical errors, the second-order two-point formula would be favorable.
However, the two-point formula using $\bm g_\lambda(q=0)$ and $\bm g_\lambda(q=\delta q)$
is not available because $\bm g_\lambda(q=0)\bm Q_\lambda(q=0)$ is of the indeterminate form 
of ``0/0'' and not defined at the equilibrium point $q=0$.

Before discussing an algorithm for stably solving the ODE for $\bm Q_\lambda$,
we analyze the ODE for $\bm Q_\lambda^{(L)}$.
As shown in paper (I),
the ODE for $\bm Q^{(L)}$ is given by
\begin{align}
 \frac{d\bm Q^{(L)}_\lambda(q)}{dq}
=\bm g^{(L)}_\lambda(q) \bm Q^{(L)}_\lambda(q) 
 =-\bm g^T_\lambda(q) \bm
 Q^{(L)}_\lambda(q).
\end{align}
We denote the calculated and true values of $\bm Q^{(L)}_\lambda(q)$ by
$\bm Q^{(L;{\rm calc})}_\lambda(q)$ and $\bm Q^{(L;{\rm true})}_\lambda(q)$, respectively.
Then, the calculated $\bm Q^{(L)}_\lambda$ is written as
\begin{align}
 \bm Q_{\lambda}^{(L;{\rm calc})}(q_0)=\bm Q_{\lambda}^{(L;{\rm true})}(q_0)
+\sum_{\mu}\epsilon^{(L)}_{\lambda\mu}\bm Q_{\mu}^{(L;{\rm true})}(q_0).
\end{align}
Integrating the ODE for $\bm Q^{(L)}$ from $q=q_0-\delta q$ to $q=q_0$ with the forward Euler method, we have
\begin{align}
 &\bm Q_{\lambda}^{(L;{\rm calc})}(q_0)
=\bm Q_{\lambda}^{(L; {\rm true})}(q_0)
+\sum_{\mu\neq\lambda}\epsilon_{\mu\lambda}
\left[I-\delta q \frac{\Delta \omega^2_{\mu\lambda}(q_0-\delta q)}{\partial_qV(q_0-\delta q)} 
\right]\bm Q_{\mu}^{(L;{\rm true})}(q_0) 
+O(\delta q^2).
\end{align}
Again, we have ignored the non-essential contribution from $\epsilon^{(L)}_{00}$.
One can see that the error coefficient $\epsilon_{\lambda\mu}^{(L)}$ is transformed as
\begin{align}
\epsilon_{\lambda\mu}^{(L)}(q_0-\delta q) 
\rightarrow 
\epsilon_{\lambda\mu}^{(L)}(q_0)= 
\epsilon_{\lambda\mu}^{(L)}(q_0-\delta q) 
\left[1-\delta q \frac{\Delta \omega^2_{\mu\lambda}(q_0-\delta q)}{\partial_qV(q_0-\delta q)} 
\right].
\end{align}
With the backward Euler method, it is transformed as
\begin{align}
\epsilon_{\lambda\mu}^{(L)}(q_0-\delta q) 
\rightarrow 
\epsilon_{\lambda\mu}^{(L)}(q_0)= 
\epsilon_{\lambda\mu}^{(L)}(q_0-\delta q) 
\left[1+\delta q \frac{\Delta \omega^2_{\mu\lambda}(q_0-\delta q)}{\partial_qV(q_0-\delta q)} 
\right]^{-1}.
\end{align}
When the ODE for $\bm Q^{(L)}$ is integrated upward, the lower-mode (higher-mode) components are amplified (attenuated).
When the ODE for $\bm Q^{(L)}$ is integrated downward, 
the higher-mode (lower-mode) components are amplified (attenuated).
Hence, in the ODE for $\bm Q^{(1)}_\lambda$ and that for $\bm Q^{(L)}_\lambda$,
the growing components and the decaying components are interchanged.
When integrating the ODE for $\bm Q^{(L)}$ upward (downward),
the lowest mode $\bm Q_{\lambda=0}^{(L)}(q)$ is numerically stable (unstable). 

In the case with $\hat Q^{(2)}$, the ODE for $\bm Q^{(1)}$ is given by
\begin{align}
\frac{d\bm Q_\lambda(q)}{dq}=\bm h_\lambda(q) \bm Q_\lambda(q)
\end{align}
with
\begin{align}
 \bm h_\lambda(q) =\frac{1}{3}\frac{1}{\partial_qV}
 \left[\left(\bm A+ \bm B \right)\left(\bm A- \bm B \right)
 +   3\partial_qV\bm D_{\rm} +\partial_qV\bm C_{\lambda} 
  -\omega^2_\lambda
  \right].
\end{align}
By the same analysis,
the same result on the error amplification/attenuation holds
for the case with $\hat Q^{(2)}$ as for the case without $\hat Q^{(2)}$,
simply replacing
\begin{align}
 \frac{\Delta\omega^2_{\mu\lambda}}{\partial_qV}
 \rightarrow
\frac{1}{3} \frac{\Delta\omega^2_{\mu\lambda}}{\partial_qV},
\label{eq:r to r_3}
\end{align}
and this is the case for $\bm Q^{(L)}_\lambda(q)$.


\section{Determination of the collective path}

\subsection{A possible algorithm for determining the collective path}

\begin{figure}[h]
\centering
  \includegraphics[width=0.7\columnwidth]{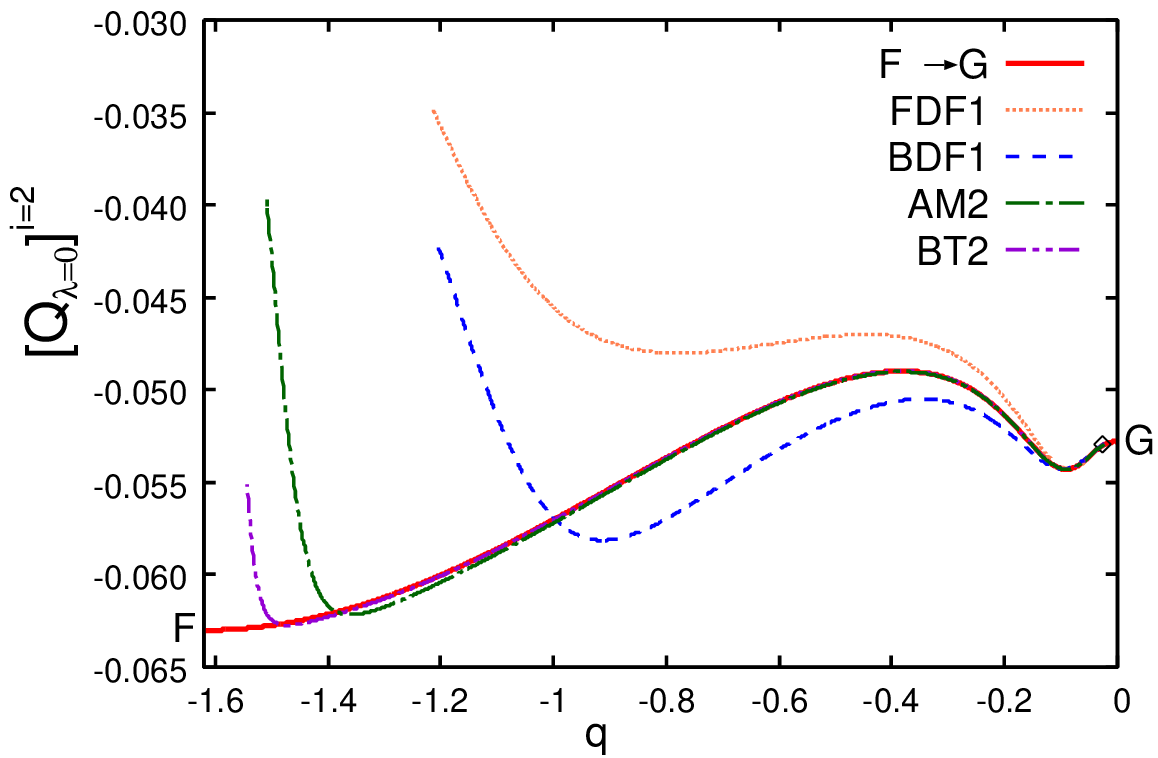}
  \caption{$\left[\bm Q_{\lambda=0}\right]^{i=2}$ calculated from an
  ordinary point $q=-0.024$ toward the saddle point F with $\delta
  q=-0.001$ in comparison with that calculated from the saddle point F
  to the minimum G.  The starting point is indicated by an open
  diamond.  The results obtained with the FDF1, BDF1, AM2 and BT2
 formulae are  plotted with the dotted, dashed, dash-dotted, and dash-double-dotted
 lines, respectively.}
  \label{fig:N21chi4dq0.0025_F_uns1pw_Fx}
\end{figure}

In this section, 
we shall consider an algorithm for solving the ODE for the lowest mode
from a minimum to a saddle point and determining the collective path. 
As seen in the previous section, the error growth factor diverges at an
equilibrium point, so the errors are largely amplified in the neighborhood
of the equilibrium.
In the intermediate region away from equilibrium points, 
the error amplification is expected to be moderate. 
Figure \ref{fig:N21chi4dq0.0025_F_uns1pw_Fx} shows the numerical results of $\bm Q_{\lambda=0}(q)$
obtained by solving the ODE from a non-equilibrium point 
($q=-0.024$) which is a
little away from G $(q=0)$ in the upward direction toward F. 
As the ODE can be stably solved from a saddle point to a minimum, 
we adopt the solution at $q=-0.024$ obtained by solving
the ODE from F to G as the initial value for the upward integration. 
As the error is attenuated with each step of the integration from F to G, 
the error in the solution at $q=-0.024$ is expected to be sufficiently
small. 
In this section, we regard the solution obtained by solving the ODE from F to G as the true value.
In Fig. \ref{fig:N21chi4dq0.0025_F_uns1pw_Fx},
we compare the results obtained with four finite-difference methods
in comparison with that obtained by solving the ODE from F to G.
The first two methods are FDF1 and BDF1, i.,e., the forward and backward Euler methods, respectively.
The third one (AM2) is the Adams-Moulton method of the second order~\cite{Haier1993}, i.e., the
trapezoidal formula,
\begin{align}
 \bm Q_{\lambda}(q_0)
 =\left[I-\frac{\delta q}{2}\bm g_\lambda(q_0)\right]^{-1}
 \left[I+\frac{\delta q}{2}\bm g_\lambda(q_0-\delta q)\right] \bm
 Q_{\lambda}(q_0-\delta q) +O(\delta q^3).
\end{align}
The last one denoted by BT2 is
derived from the backward Taylor expansion up to the second order,
\begin{align}
 \bm Q_{\lambda}(q_0-\delta q)
  =\left\{
 I-\frac{\delta q}{2}
 \left[ \bm g_\lambda (q_0)+\bm g_\lambda(q_0-\delta q)\right]
+\frac{1}{2}\delta q^2\bm g_\lambda ^2(q_0)
 \right\}
 \bm Q_{\lambda}(q_0)+O(\delta q^2),
\end{align}
from which we obtain the following formula (BT2) 
\begin{align}
 \bm Q_{\lambda}(q_0)
 =&
\left\{
 I-\frac{\delta q}{2}
 \left[ \bm g_\lambda (q_0)+\bm g_\lambda(q_0-\delta q)\right]
+\frac{1}{2}\delta q^2\bm g_\lambda ^2(q_0)
 \right\}^{-1}
 \bm Q_{\lambda}(q_0-\delta q)
\notag\\
&\hspace{21em} +O(\delta q^2).
\end{align}
While the results with the Euler methods immediately begin to deviate from the ``true'' value,
the results with the second-order formulae agree with the true value
over most of the region between F and G.
However, in both cases of AM2 and BT2,
as approaching the saddle point to a certain extent,
the calculated value starts to rapidly deviate from the true value, and
the computation breaks down.
This is because $\partial_qV(q)$ approaches 0 and the amplification
factor behaves divergently.
We can observe that, while the result with AM2 begins to slightly deviate from the true solution around $q=-1.0$, 
the result with BT2 agrees well with the true solution in regions closer to 
the saddle point than AM2.
Note that the accuracy of the solution is affected by the local truncation error 
as well as the error amplification/attenuation.
Although the error amplification factor $X$ introduced above may be useful to interpret the behavior of the calculated solutions, it is not the only factor to determine the accuracy of the solution.
However, it is worthwhile to observe the following point.
The error amplification factors of AM2 and BT2 are given by
\begin{align}
 X_{\rm AM2}&=\frac{1+\frac{1}{2}r(q_0-\delta q)\delta q}{1-\frac{1}{2}r(q_0)\delta q}, \label{eq:XAM2}\\
 X_{\rm BT2}&=\frac{1}{1-\frac{1}{2}[r(q_0)+r(q_0-\delta q)]\delta q+\frac{1}{2}r^2(q_0)\delta q^2} \label{eq:XBT2}
\end{align}
with
\begin{align}
r(q)=\frac{\Delta\omega^2_{10}(q)}{\partial_qV(q)}.
\end{align}
With the AM2 formula, one can see that
there is a risk of growing the error largely in the limit of
$r(q_0)\delta q\rightarrow 2$. 
On the other hand, the denominator of $X_{\rm BT2}$ can be rewritten with
$\bar r(q_0)=\frac{1}{2}[r(q_0)+r(q_0-\delta q)]$ as follows.
\begin{align}
X_{\rm BT2}^{-1}
&=1-\bar r(q_0)\delta q+\frac{1}{2}\bar r^2(q_0)\delta q^2+O(\delta q^3)
 \notag\\
 &=\left[ 1-\frac{1}{2}\bar r(q_0)\delta q\right]^2+\frac{1}{4}\bar r^2(q_0)\delta q^2+O(\delta q^3) 
\end{align}
As long as the $O(\delta q^3)$ contribution is sufficiently small, 
the denominator of $X_{\rm BT2}$ is non-zero, from which one may expect that
the error amplification is milder than in the AM2 integration.
   
\begin{figure}[h]
\centering
  \includegraphics[width=0.7\columnwidth]{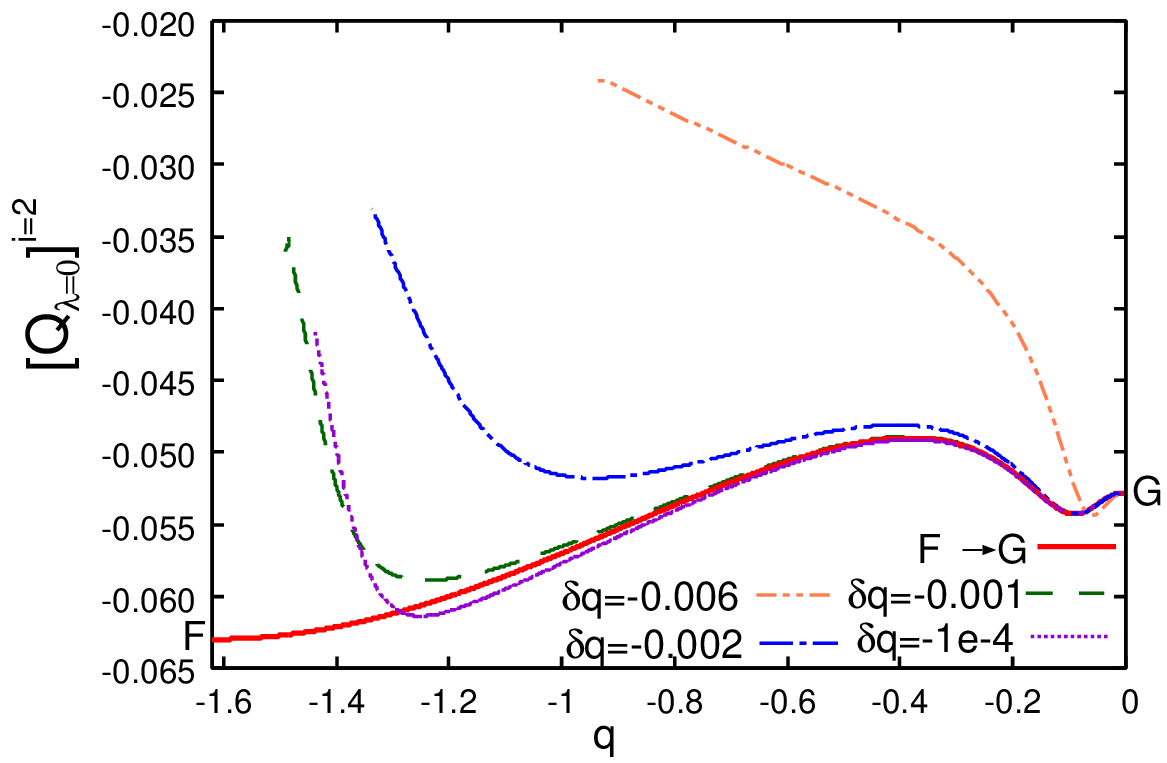}
  \caption{$\left[\bm Q_{\lambda=0}\right]^{i=2}$ calculated from an
 ordinary point $q=-0.016$ toward the saddle point F with the BT2 formula
 in comparison with
 that calculated from the saddle point F to the minimum G.
 The results obtained with $\delta q=-0.006,-0.002, -0.001$ and
 $-1.0\times 10^{-4}$ are
 plotted with the dash-double-dotted, dash-dotted, dashed, and dotted
 lines, respectively.
 }            
  \label{fig:N21chi4dq0.0025_F_fix_vs_adp}
\end{figure}

Figure \ref{fig:N21chi4dq0.0025_F_fix_vs_adp} shows the results
of similar calculations starting from a ``true'' solution,
but with different step sizes
$\delta q=-0.006,-0.002, -0.001$,  and $-1.0\times 10^{-4}$.
In these calculations, the BT2 formula was employed.
For $\delta q=-0.006$,
the deviation from the true solution is noticeable at an early stage.
However, as the step size is reduced to $\delta q=-0.002$ and $-0.001$, 
the agreement with the true solution becomes better up to farther points.
Comparing the numerical results for 
$\delta q=-0.001$ and $\delta q=-1.0\times 10^{-4}$,
no significant improvement is observed in the results even though 
the step size is reduced at the expense of a tenfold increase in computational cost.
As with standard ODEs, a smaller step size does not necessarily yield 
higher accuracy due to the accumulation of truncation and round-off errors. 
In the present case, although reducing $|\delta q|$ decreases the error amplification per step, 
the increased number of steps can result in a larger total error amplification.

\begin{figure}[h]
\centering
  \includegraphics[width=0.7\columnwidth]{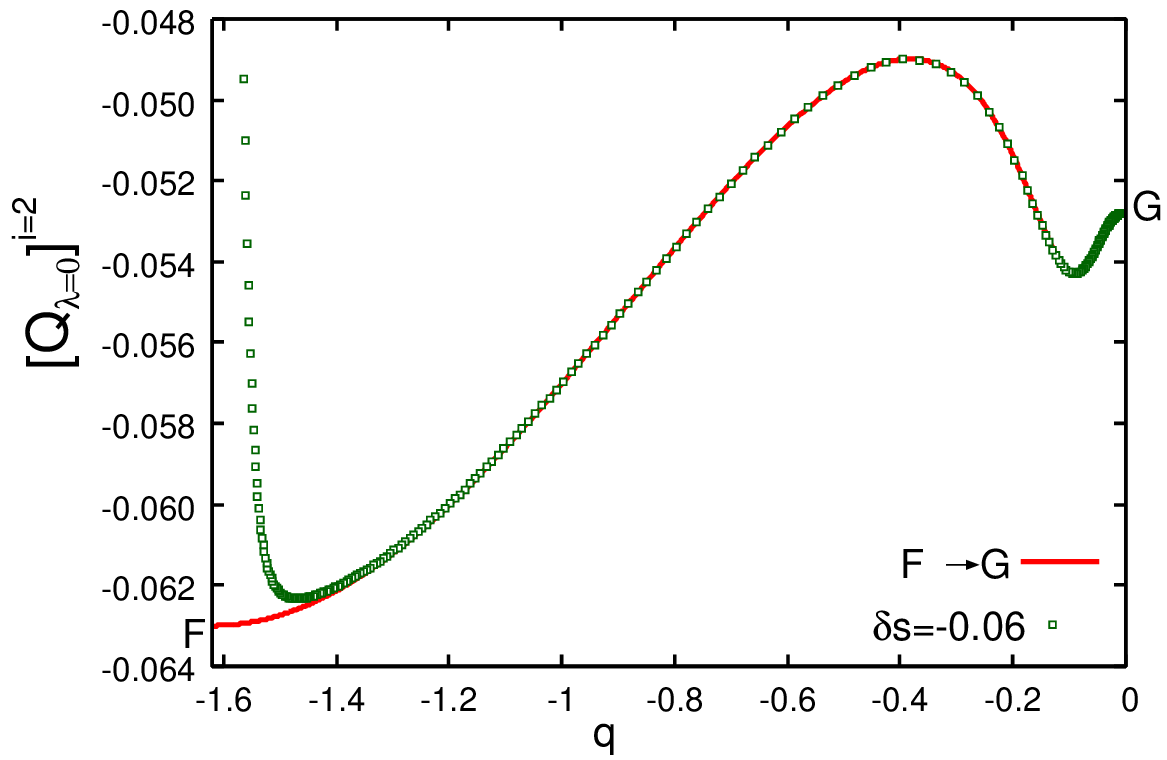}
 \caption{
 $\left[\bm Q_{\lambda=0}\right]^{i=2}$ calculated
 from an ordinary point $q=-0.01$ toward the saddle point F with the BT2 formula,
 using the adaptive step size with $\delta s=-0.06$ and $\nu=1$.
 }            
\label{fig:N21chi4dq0.0025_F_adp}
\end{figure}

In Fig. \ref{fig:N21chi4dq0.0025_F_adp}, we show the result obtained with
a variable step size.
Here, we employ the variable step size parameterized as follows.
\begin{align}
 \delta q(q)=\frac{\delta s}{[\rho_{\rm max}(q)]^\nu}
\end{align}
with
\begin{align}
 \rho_{\rm max}={\rm max}\left\{|\rho_0|, |\rho_1|\right\},
\end{align}
where $\rho_{0,1}$ are eigenvalues of $\bm g_{\lambda =0}(q)$.
$\delta s$ are $\nu$ are parameters of computation, and
we have employed $\delta s=-0.06$ and $\nu=1$.
As 
$\rho_{\rm max}^{-1} \propto |\partial_qV|$,
$\delta q$ is small in the vicinity of a equilibrium, 
and it is large in the region away from the equilibrium point.
In this calculation, 
we have solved the ODE upward, employing 
the true solution at a non-equilibrium point $q=-0.01$ as the initial value.
We can observe that, around $q=-1.4$,
the deviation from the true solution begins to grow.
The number of steps required to reach  $q=-1.418$ 
from $q=-0.01$ is 200, 
demonstrating that the computation proceeds more efficiently 
than with a fixed step size.

The key findings so far can be summarized as follows:
\begin{itemize}
 \item If one directly integrates the ODE using the solution at
       $q=\delta q$ obtained by the method proposed in paper (I),
       the errors grow and the computation breaks down prematurely.
\item If the numerical error in the initial value is sufficiently small,
      the ODE can be solved up to regions close to the saddle point
      using an appropriate difference scheme.
\item It is more efficient to use a variable step size that becomes
      smaller near the equilibrium point and larger in the intermediate
      regions, rather than a fixed step size.
 \item As one approaches the saddle point, the error amplification
       factor increases in magnitude, so at least in the neighborhood of
       the saddle point, some measure must be taken to suppress the
       growth of errors.
\end{itemize}
In light of these findings, we put forward a prescription to determine
the collective path and report the results obtained with it.
Here, we solve the ODE by dividing the computation into the five stages
in the following:

 \begin{enumerate}[label=(\Roman*), start=0]
 \item[0.] Obtain the solution at $q=\delta q$ by the method presented in paper I.
 \item[I.] From $q=\delta q$, integrate the ODE upward
       and subsequently downward so that numerical errors are attenuated.       
 \item[II.] Solve the ODE with the BT2 scheme toward the saddle point. 
 \item[III.] Upon approaching the saddle point, incorporate an error-suppressing
       term in the difference scheme and continue to solve the ODE to
       the saddle point. 
 \item[IV.] Once one reaches the saddle point, solve the ODE from the saddle
       point in the downhill direction and obtain a more accurate solution. 
\end{enumerate}

\begin{figure}[h]
\centering
 \includegraphics[width=0.7\columnwidth]{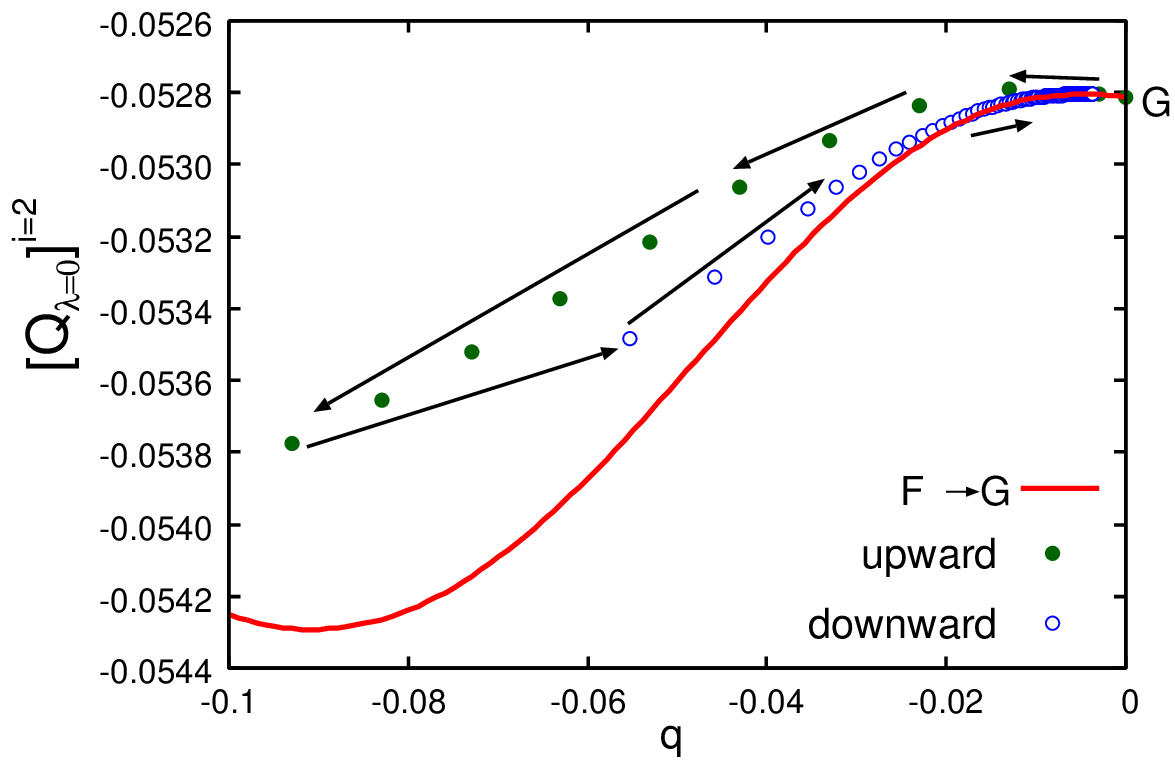}
 \caption{
 $\left[\bm Q_{\lambda=0}\right]^{i=2}$ integrated
 from $q=-0.003$ upward by 9 steps with $\delta q=0.01$ 
and downward by 120 steps
 with $\delta s=15.0$ and $\nu=2$. 
 }            
\label{fig:N21chi4_stageI_1vs9}
\end{figure}

\begin{figure}[h]
\centering
 \includegraphics[width=0.7\columnwidth]{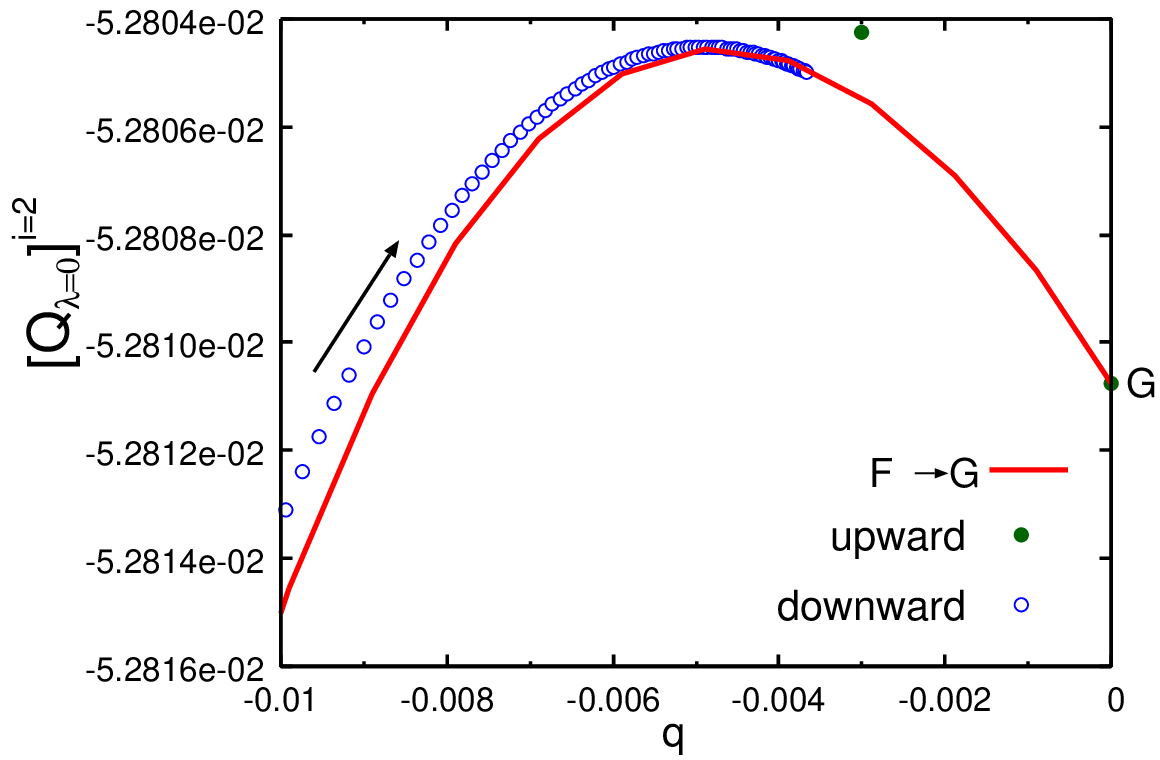}
 \caption{
 Same as Fig. \ref{fig:N21chi4_stageI_1vs9}, but magnified near G.
 }            
\label{fig:N21chi4_stageI_1vs9_mag}
\end{figure}

In the following, we describe the numerical computation
 carried out to obtain the solution from G to F for $\chi=4$ 
 in accordance with the above strategy. 
First, we determine the solution at the first step from G ($q=0$).
As shown in paper (I), 
$\bm Q_{\lambda=0}(q)$ contains the contribution from an arbitrary
constant $c_{01}$.
Here, we employed $\delta q=-0.003$ for the first step from G,
and the solution $\bm Q_{\lambda=0}(\delta q)$ was determined
with the method presented in paper (I) by setting $c_{01}=0$.

Figures \ref{fig:N21chi4_stageI_1vs9} 
shows the calculated results of $\left[\bm Q_{\lambda=0}\right]^{i=2}$ in
stage I, and 
Fig. \ref{fig:N21chi4_stageI_1vs9_mag} is its enlarged view near the
minimum G.
The results obtained with the upward integration from the first step and with the
subsequent downward integration are plotted with filled and open circles, respectively.
In Fig. \ref{fig:N21chi4_stageI_1vs9_mag},
one can see a slight discrepancy between the true solution and
the solution at $q=-0.003$ obtained in stage 0, which is an approximate solution obtained
with the $O(\delta q^2)$ contribution ignored.
As shown in the previous section, the upward integration for $\bm Q_{\lambda=0}(q)$ is unstable.
If one integrates the ODE using this solution at $q=\delta q$,
the discrepancy is amplified with each step, that leads to
an early break down of the computation.
The purpose of stage I is to reduce numerical errors
in the solution obtained in stage 0 and prepare a good initial value
for stage II.

In stage I, the solution is refined by ascending and descending the
potential slope, thereby reducing numerical errors.
This procedure is similar to the kick-and-roll method by
Goeke and Reinhard \cite{Goeke1981}.
A distinctive feature of our method is that
we employ different step sizes  and difference
schemes for the upward and downward integrations.
In particular, we employ a variable step size for the downward
integration. 
For the ascent, we advanced by 9 steps with $\delta q=0.01$ from
$q=-0.003$ using the BDF1 scheme, and  for the descent, we proceeded by 120 steps with
a variable  step size with $\delta s=15.0$ and $\nu=2$ using the BT2 scheme.
The reason why we use a relatively large fixed step size for the ascent
and a variable step size for the descent is the following.
In the neighborhood of the equilibrium with $\partial_qV=0$,
the error amplification factor is large in magnitude.
As for the ascent, using a small step size is inefficient 
in terms of error suppression, as it requires correspondingly more steps.
Therefore, we prefer to pass quickly through the dangerous region
by using a somewhat larger step size.
For the descent, it was observed that the step size needs to be
decreased as approaching the minimum.
This can be attributed to the following consideration.
As the eigenvalues $\rho_i$ of $\bm g_{\lambda=0}$ becomes large
near the equilibrium point,
for the difference scheme based on the expansion in powers of $\delta q$
to be valid, $|\delta q\rho_i|$ should be sufficiently small.
The reason to employ the BT2 formula for the downward integration
is that its error attenuation is faster than the BDF1 scheme thanks
to the $O(\delta q^2)$ term.

In stage I, we determined the parameters for the step sizes and the
step numbers through trial and error.
To approach the saddle point sufficiently in stage II, 
the integrations in stage I must have already
reduced the numerical error to a sufficiently lower level.
Whether the error has been sufficiently reduced in stage I
is assessed by how closely the upward integration can approach the
saddle point.
The proximity to the saddle point can be estimated from
the calculate value of $\partial_qV(q)$.
If the error has not been sufficiently reduced, a rapid growth of the
error occurs before reaching the vicinity of the saddle point.
The parameter set used in this calculation shown here is only one
example;
any other combination of values is acceptable as long as the solution
can be obtained sufficiently close to the saddle point.
In this algorithm, we simply set the arbitrary constant $c_{01}=0$ to determine the
solution at the first step $q=\delta q$.
The choice of the value of $c_{01}$ may not affect the
final results, however, because we first ascend and descend the potential slope
to reduce numerical errors in stage I.

In stage II, using this error-reduced solution as the initial
condition,
we integrate the ODE with a variable step size up to the vicinity of the
saddle point E or F.
In the integration from G to F for $\chi=4$,
we set $\delta s=-0.07$ and $\nu=1$, whereas for the integration from G to E,
we set $\delta s=0.04$ and $\nu=1$.
As the magnitude of the error-amplification factor becomes large near the saddle
point, the calculation will eventually fail if it is continued without
modification.
Accordingly, before the error begins to blow up just as seen in Figs.
\ref{fig:N21chi4dq0.0025_F_uns1pw_Fx} and
\ref{fig:N21chi4dq0.0025_F_fix_vs_adp},
we replace the difference scheme with the one that incorporates
a term for suppressing the error growth as shown below.
\begin{align}
 &\bm Q_{\lambda}(q_0)\notag\\
 =&
\left\{
 I-\frac{\delta q}{2}
 \left[ \bm g_\lambda (q_0)+\bm g_\lambda(q_0-\delta q)\right]
+\frac{1}{2}\delta q^2\bm g_\lambda ^2(q_0) \right.\notag\\
&\left. \hspace{12em} +\beta\delta q^\alpha\bm g_\lambda ^n(q_0)
 \right\}^{-1}\bm Q_{\lambda}(q_0-\delta q).
\end{align}
The $\beta\delta q^\alpha\bm g_\lambda ^n(q_0)$ term is the error-suppressing term.
When this evolution operator is operated on $\bm Q^{\rm
(true)}_{\lambda=1}$, the error amplification factor is estimated as
\begin{align}
 X_{\rm BT2s}
 =\left[
 1-\delta q\frac{\Delta \omega^2_{10}}{\partial_qV}
 +\frac{1}{2}\delta q^2\left(\frac{\Delta \omega^2_{10}}{\partial_qV}\right)^2
+\beta\delta q^\alpha\left(\frac{\Delta \omega^2_{10}}{\partial_qV}\right)^n
 \right]^{-1}.
\end{align}
The error can be suppressed by adjusting the values of
$(\alpha,\beta,n)$ such that $|X_{\rm BT2s}|<1$.
For $n>2$, the contribution from the error-suppressing term becomes dominant in the limit of
$\partial_qV\rightarrow 0$.
Note that the parametrization of $\beta\delta q^\alpha$ is redundant
and can be replaced with one parameter $\xi=\beta\delta q^\alpha$.
This redundant parametrization may be useful for adjusting the parameters, however.
For the $\bm Q_{\lambda=0}^{\rm (true)}$ component, the effect of the
suppressor should not dominate over those of
the $O(1),O(\delta q)$, and $O(\delta q^2)$ terms, 
that requires $\alpha>2$ and $\beta$ which is not so large,
in other words, $|\beta\delta q^\alpha| \ll \delta q^2$.

In integrating the ODE for $\bm Q_{\lambda=0}(q)$ upward in stages
I-III, we solve the ODE for  $\bm Q_{\lambda=0}^{(L)}(q)$ as well.
As mentioned above, the upward integration for $\bm Q_{\lambda=0}^{(L)}(q)$ is stable,
and $\bm Q_{0}^{(L)}(q)$ satisfies
\begin{align}
 \bm Q_{0}^{(L)}(q)\cdot \bm Q_{0}(q)=1
 \label{eq:(QL,Q1)=1}
\end{align}
by definition.
The normalization of $\bm Q_{\lambda=0}(q)$ can be corrected such that
Eq. (\ref{eq:(QL,Q1)=1}) is satisfied at each step.

\begin{figure}[tb]
\centering
\begin{minipage}[b]{0.5\columnwidth}
    \centering
    \includegraphics[width=0.8\columnwidth]{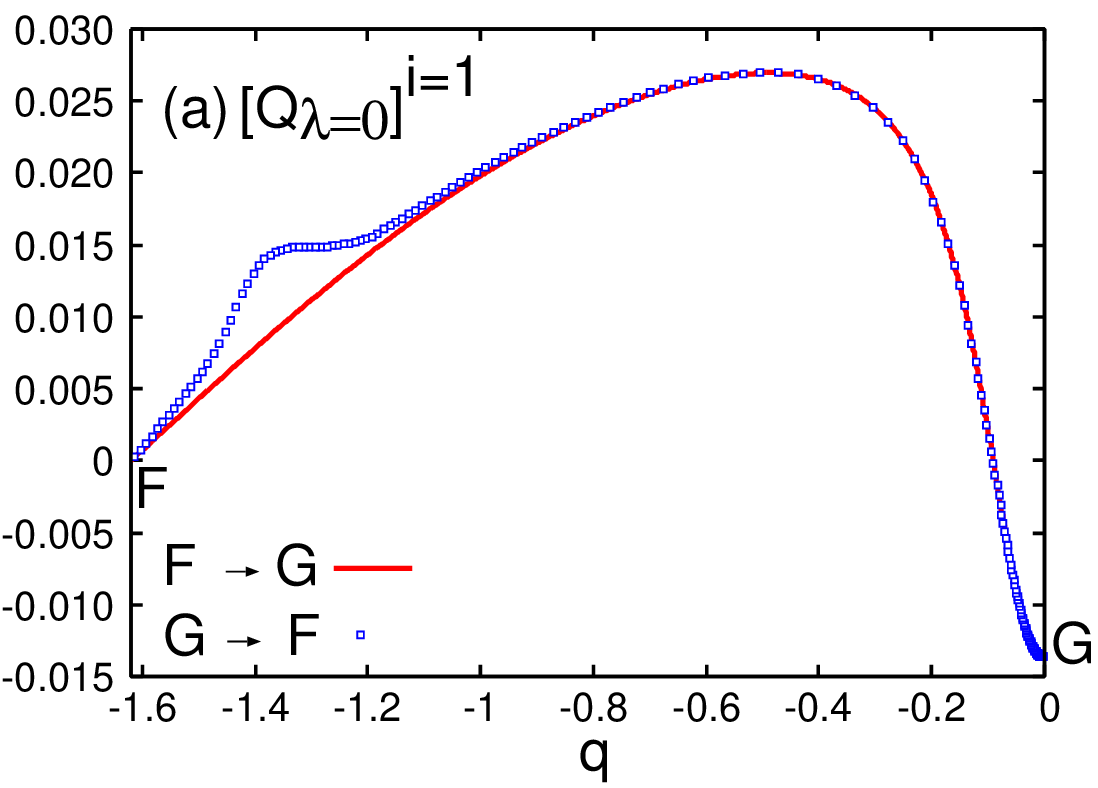}
    \label{fig:N21chi4dq0.0025_GtoF_1vs8}
\end{minipage}
 \hspace{-4em}
\begin{minipage}[b]{0.5\columnwidth}
    \centering
    \includegraphics[width=0.8\columnwidth]{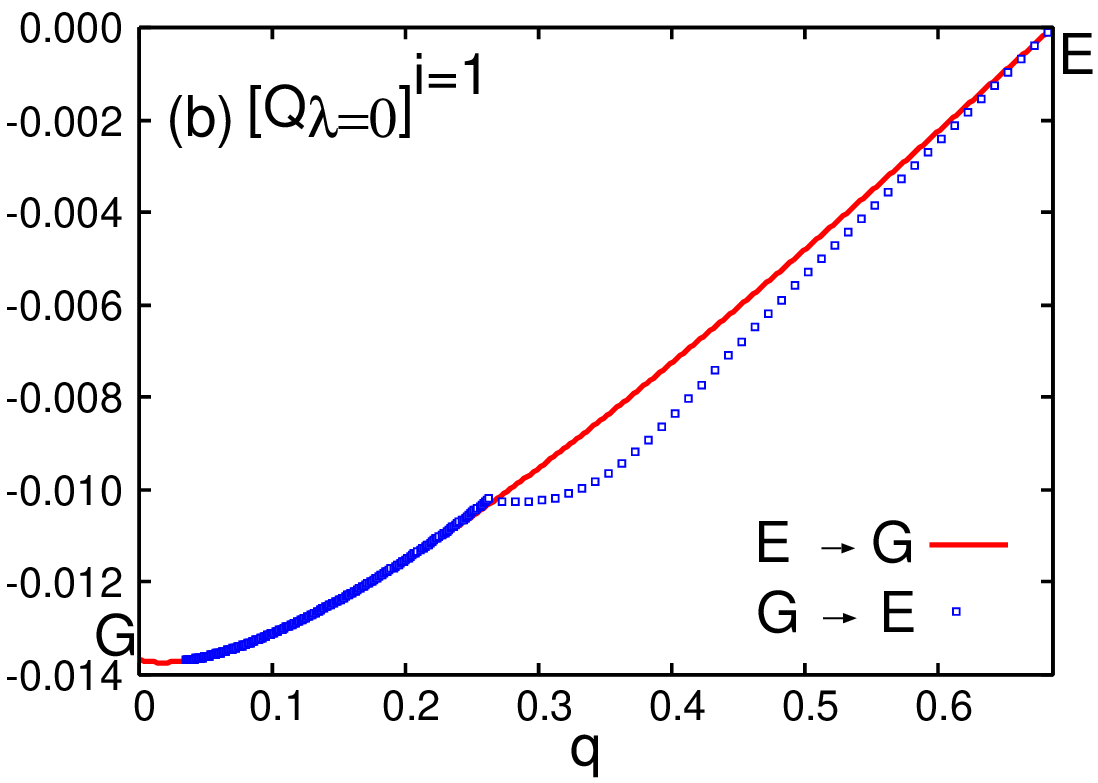}
    \label{fig:N21chi4dq0.0025_GtoE_1vs8}
\end{minipage}
\begin{minipage}[b]{0.5\columnwidth}
    \centering
    \includegraphics[width=0.8\columnwidth]{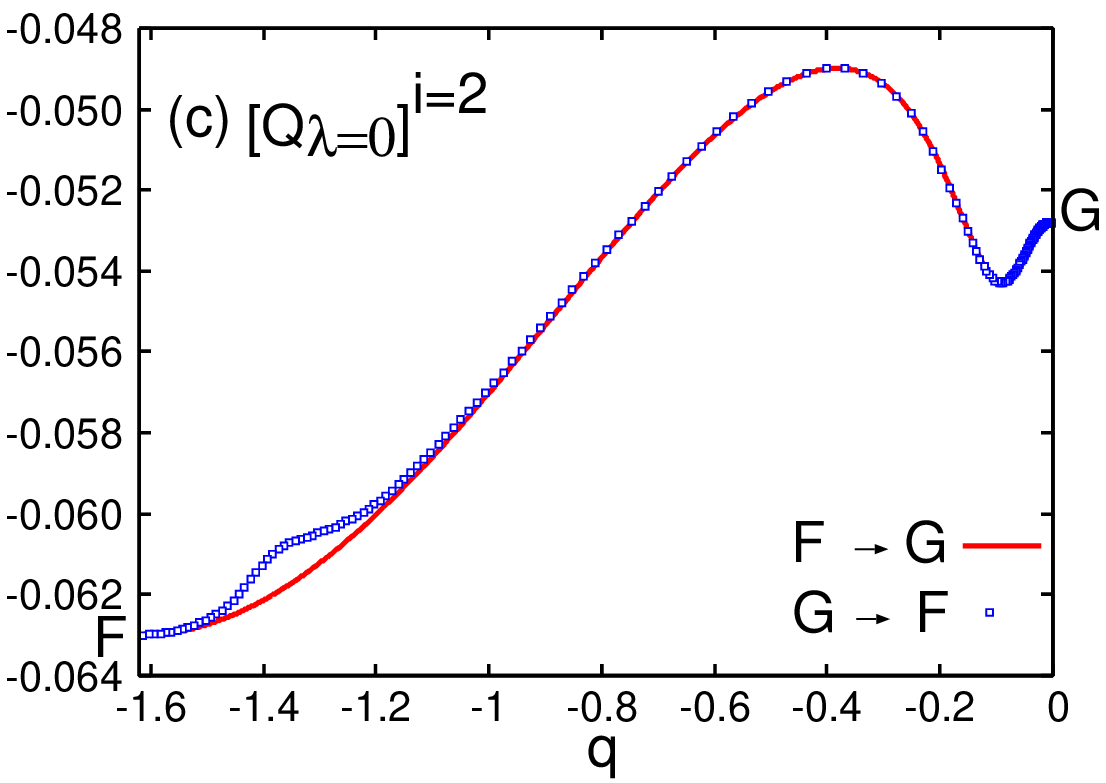}
    \label{fig:N21chi4dq0.0025_GtoF_1vs9}
\end{minipage}
 \hspace{-4em}
\begin{minipage}[b]{0.5\columnwidth}
    \centering
    \includegraphics[width=0.8\columnwidth]{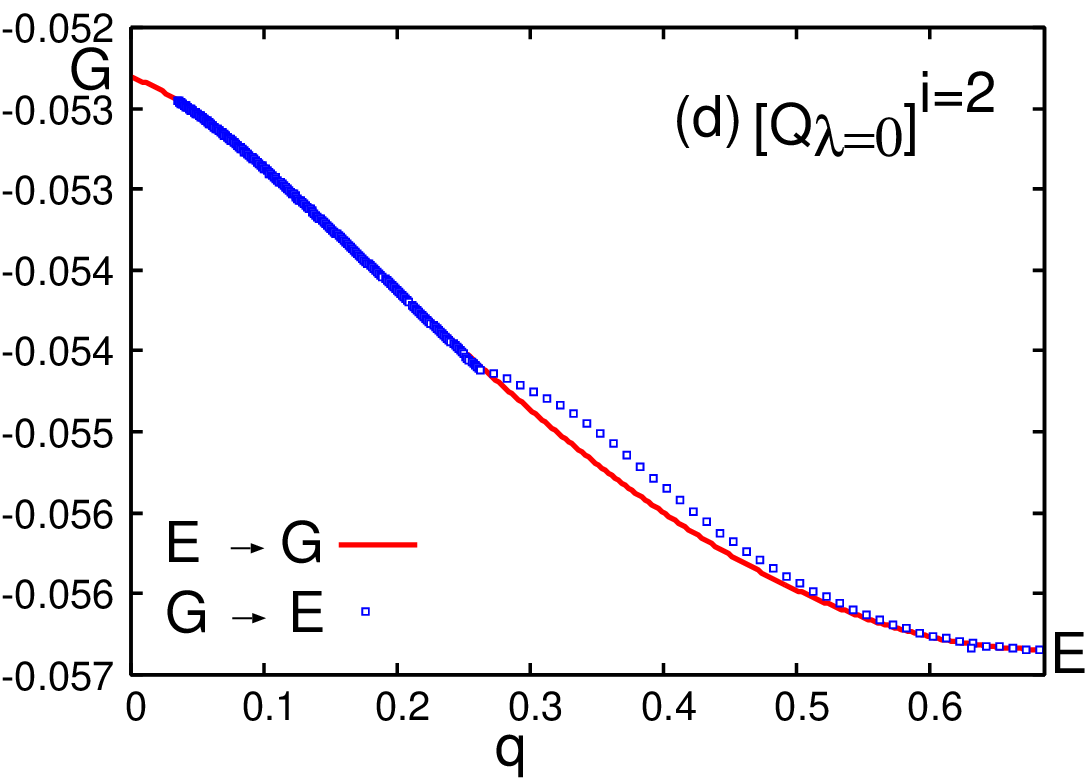}
    \label{fig:N21chi4dq0.0025_GtoE_1vs9}
\end{minipage}
 \caption{$\bm Q_{\lambda=0}(q)$ obtained in stages II and
 III for the computation from G to F (left) and that from G to E (right).
 The solutions obtained with the calculation from F to G and from E to G
 are also plotted with solid lines.
 }
\label{fig:N21chi4dq0.0025_GtoF_1vs89}
\end{figure}

In Fig. \ref{fig:N21chi4dq0.0025_GtoF_1vs89},
we show $\bm Q_0(q)$ from G to F and that from G to E obtained in stages
II and III. 
(Note that the horizontal scales differ between the G-to-F and G-to-E panels.)
We switched from stage II to stage III at $q=-1.193$ in the calculation
from G to F, and at $q=0.262$ in the calculation from G to E.
We set the parameters $(\alpha=3,n=4)$ and $\delta q=-0.01$ (fixed)
in both of the G-to-F and G-to-E calculations.
We used $\beta=10$ and $\beta=0.5$ for the G-to-F and G-to-E calculations, respectively. 
Again, these parameter sets are only  examples that work.
For each of the saddle points,
any other combination of values is acceptable
as long as the saddle point is reached.
In either case,
due to the error-suppressing term, the errors attenuate and the
calculated values converge toward the true solution. At the saddle
point, the calculated values coincide with the RPA solutions.



\subsection{Comparison with the conventional ASCC calculation}

\begin{figure}[tb]
\centering
 \includegraphics[width=0.6\columnwidth]{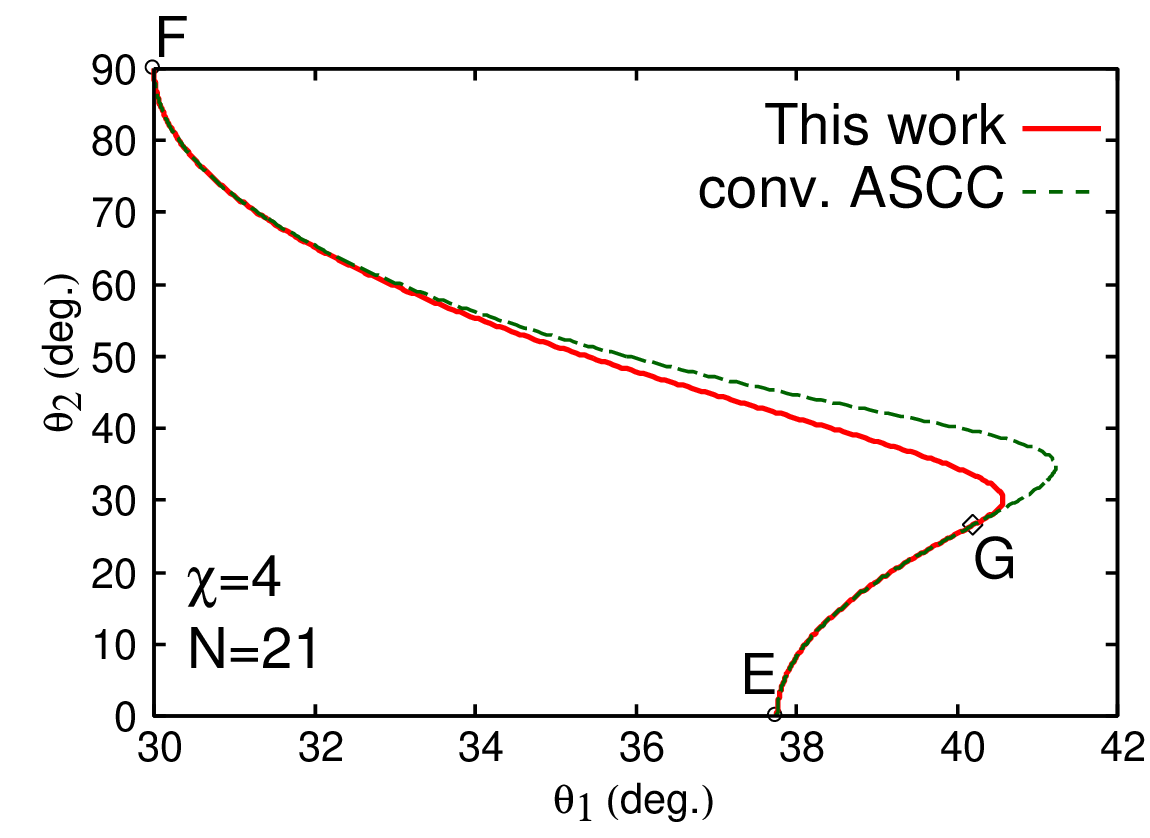}
 \caption{Comparison of the collective paths obtained with the ASCC
 equations with and without the $O(p^2)$ equation for $\chi=4$.
 }
\label{fig:N21chi4dq0.005_ATDHFASCC_paths}
\end{figure}


\begin{figure}[h]
 \centering 
 \begin{minipage}[h]{0.5\columnwidth}
  \centering
 \includegraphics[width=0.8\columnwidth]{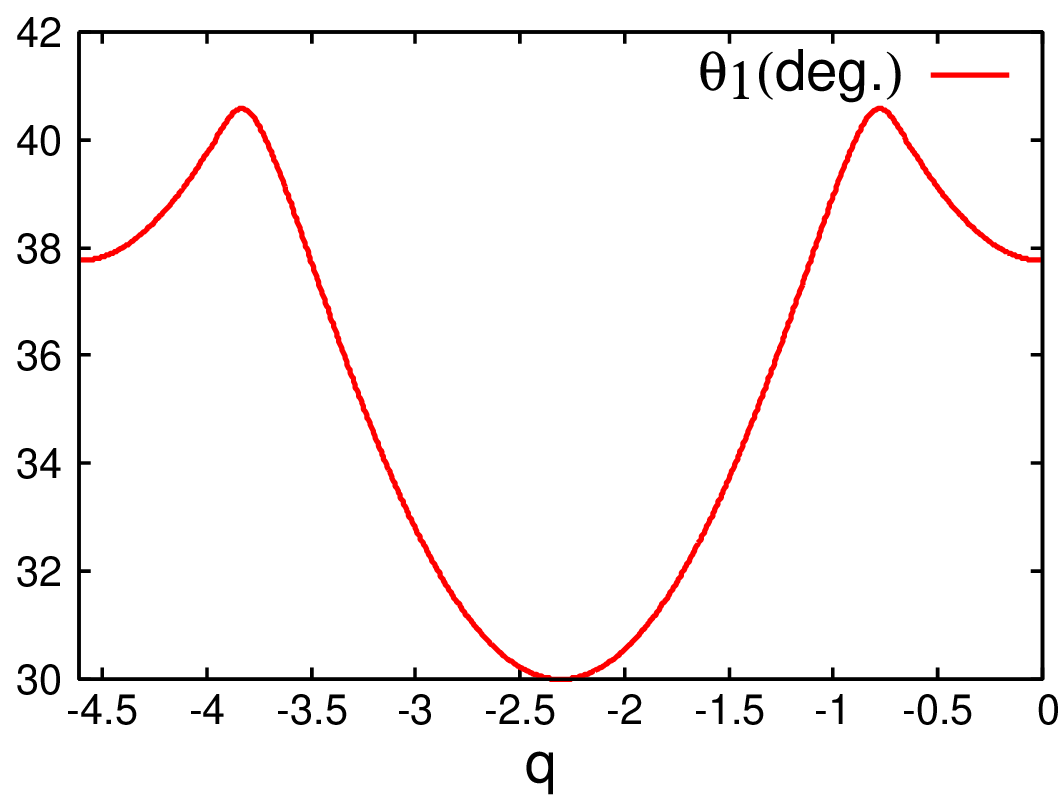}
    \label{fig:N21chi4dq0.005_theta1}
 \end{minipage}
 \hspace{-3em}
 \begin{minipage}[h]{0.5\columnwidth}
\centering
 \includegraphics[width=0.8\columnwidth]{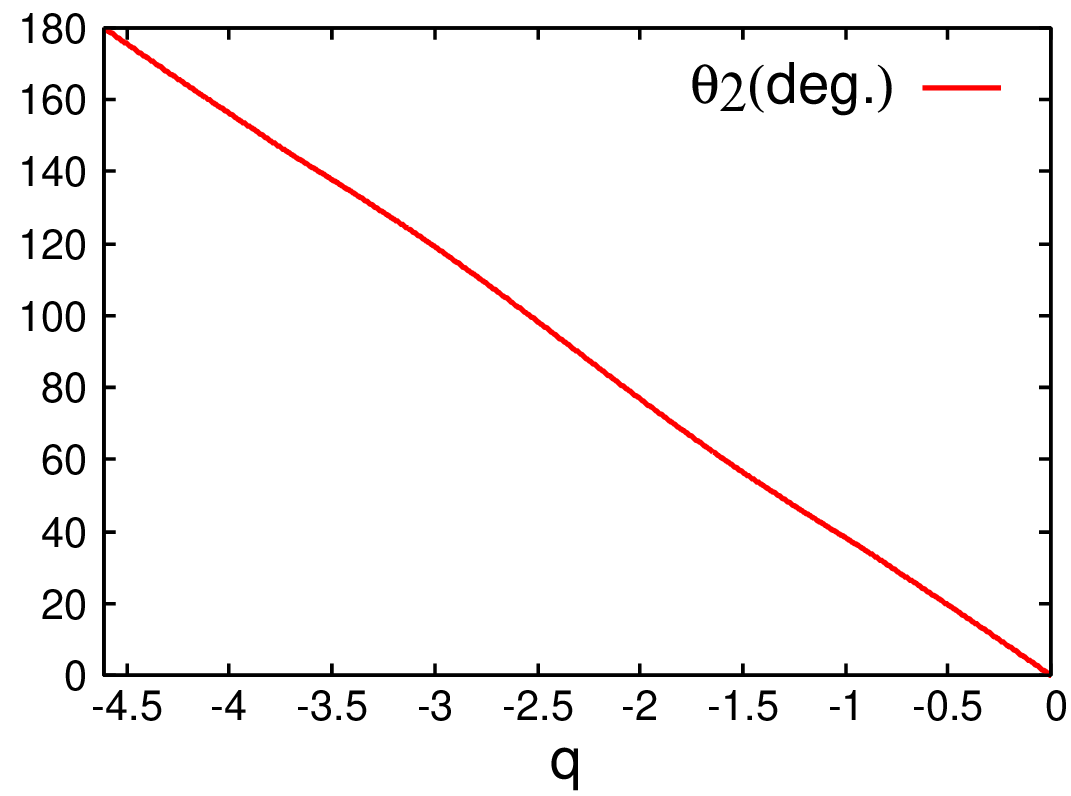}
  \label{fig:N21chi4dq0.005_theta2}
 \end{minipage}
 \begin{minipage}[h]{0.5\columnwidth}
  \centering
 \includegraphics[width=0.8\columnwidth]{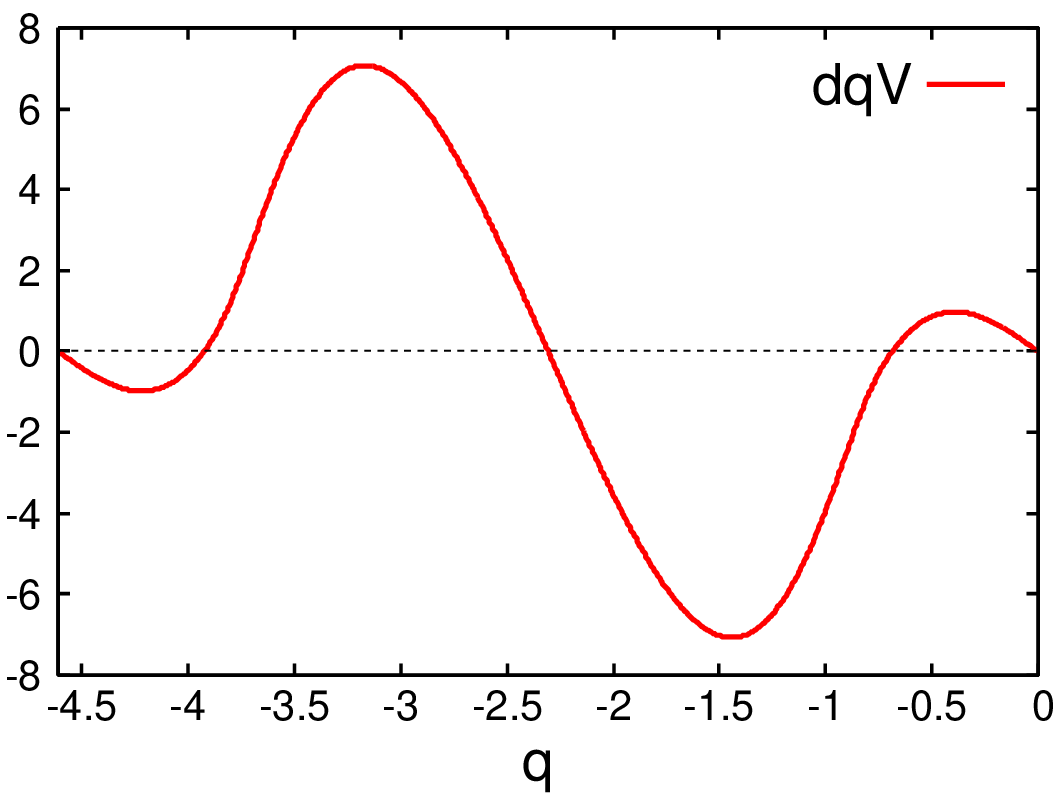}
    \label{fig:N21chi4dq0.005_dqV}
 \end{minipage}
 \hspace{-3em}
 \begin{minipage}[h]{0.5\columnwidth}
\centering
 \includegraphics[width=0.8\columnwidth]{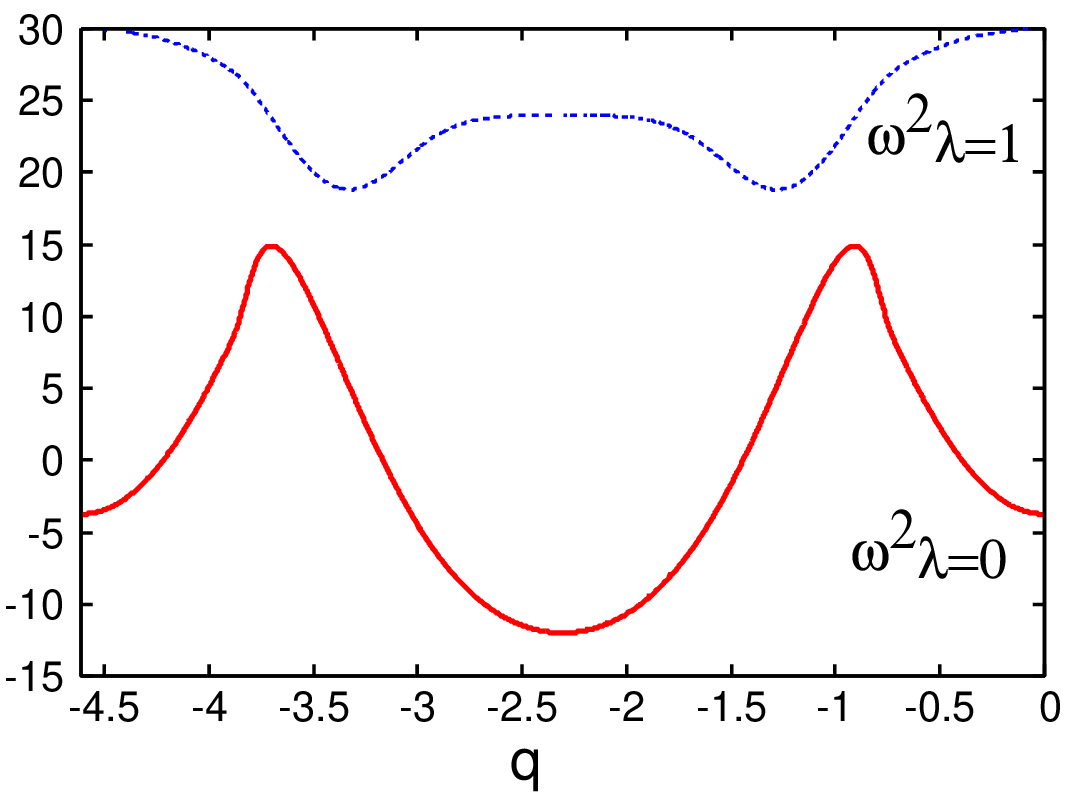}
  \label{fig:N21chi4dq0.005_omega2_0th1st}
 \end{minipage}
 \begin{minipage}[h]{0.5\columnwidth}
  \centering
 \includegraphics[width=0.8\columnwidth]{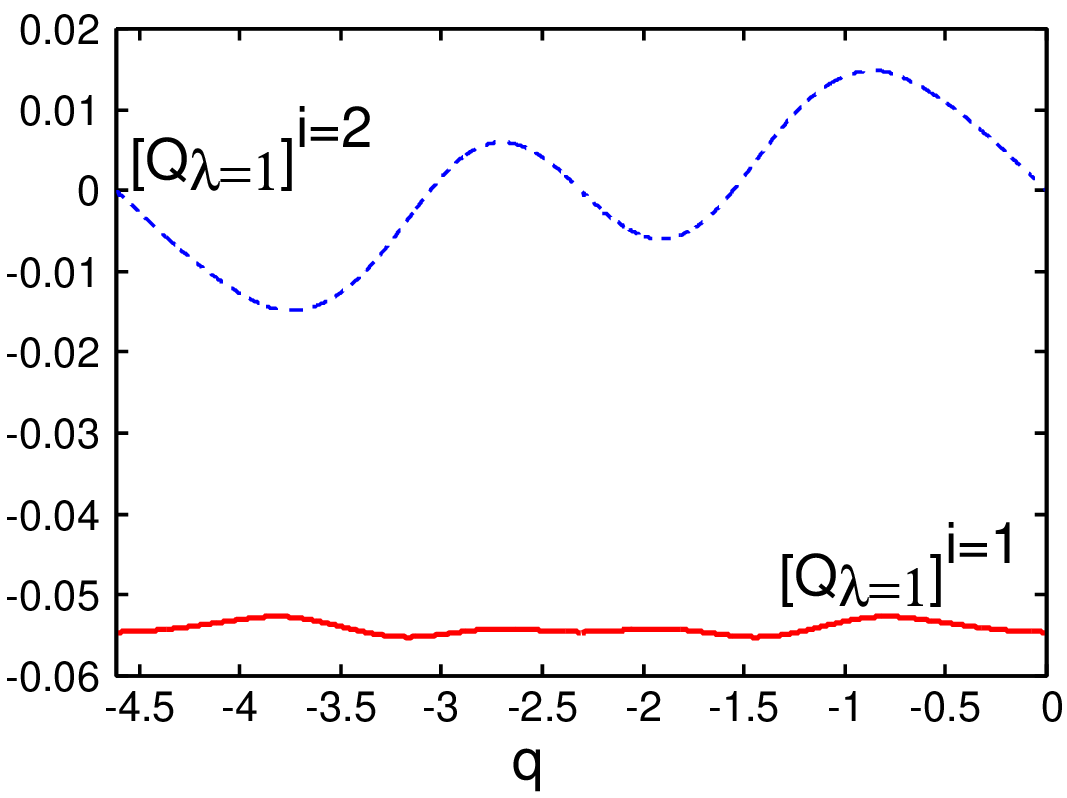}
    \label{fig:N21chi4dq0.005_Q1st}
 \end{minipage}
 \hspace{-3em}
 \begin{minipage}[h]{0.5\columnwidth}
\centering
 \includegraphics[width=0.8\columnwidth]{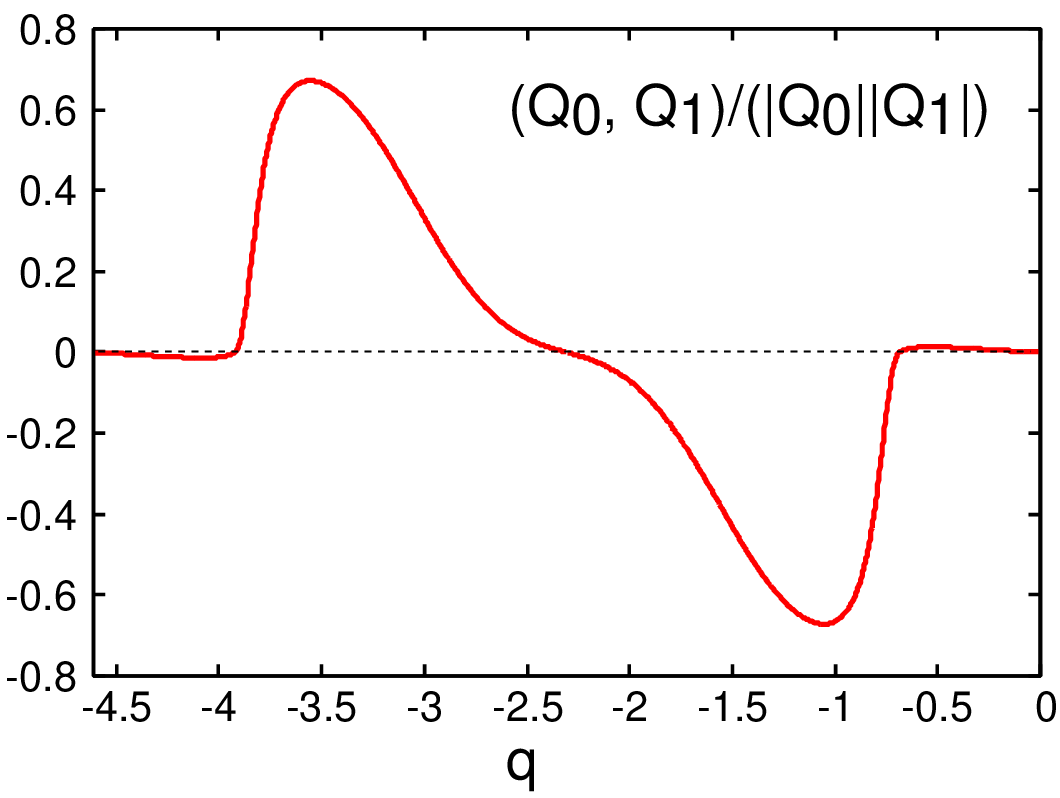}
  \label{fig:N21chi4dq0.005_overlap}
 \end{minipage}
 \caption{
 Calculated results of $\theta_1, \theta_2, \partial_qV,
 \omega_\lambda^2, \bm Q_{\lambda=1}$, and the overlap $\bm Q_0\cdot \bm
 Q_1/(|\bm Q_0||\bm Q_1|)$ for $\chi=4$.
 }
\label{fig:N21chi4dq0.005_locals}
\end{figure}

\begin{figure}[tb]
\centering
 \includegraphics[width=0.55\columnwidth]{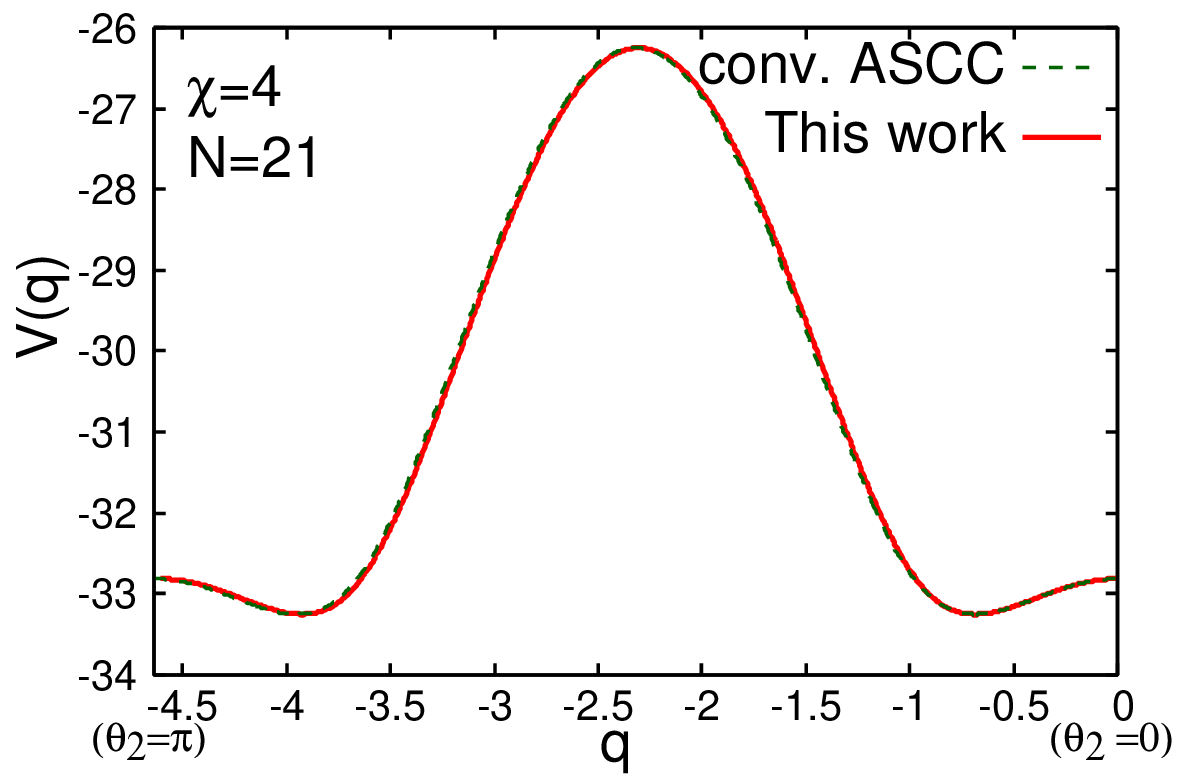}
 \caption{Collective potential $V(q)$ calculated
 with the ASCC equations without the $O(p^2)$ equation
in comparison with that obtained with the conventional ASCC equations .}
\label{fig:N21chi4dq0.005_ATDHFASCC_V}
\end{figure}
\begin{figure}[tb]
 \centering 
 \begin{minipage}[h]{0.5\columnwidth}
  \centering
 \includegraphics[width=0.9\columnwidth]{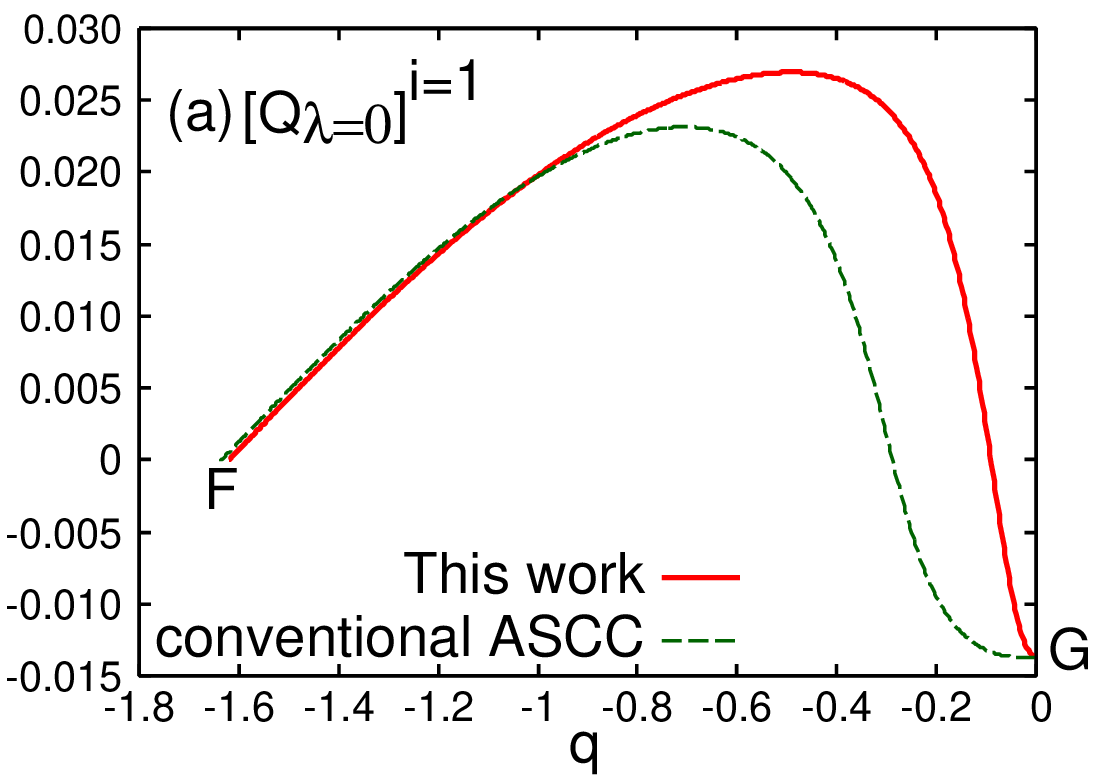}
  \label{fig:N21chi4dq0.025_Qu_GtoF_1vs8}
 \end{minipage}
 \hspace{-2em}
 \begin{minipage}[h]{0.5\columnwidth}
\centering
 \includegraphics[width=0.9\columnwidth]{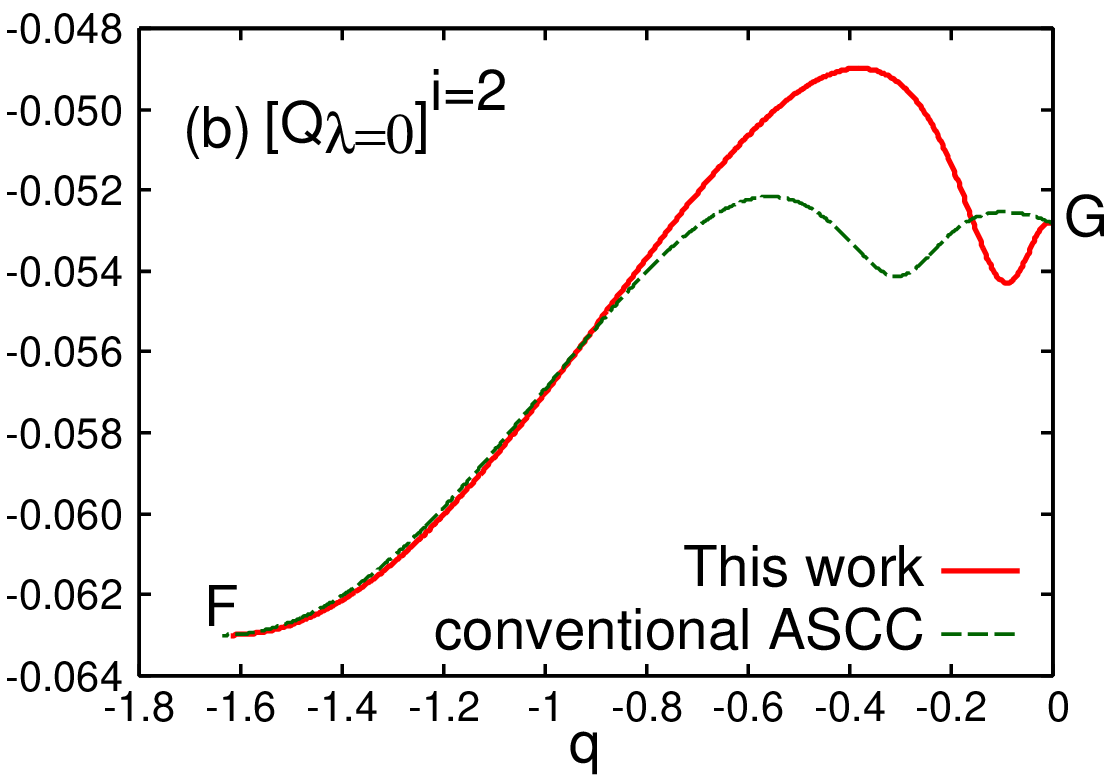}
  \label{fig:N21chi4dq0.025_Qu_GtoF_1vs9}
 \end{minipage}
 \caption{$\bm Q_{0}(q)$ calculated
 with the ASCC equations without the $O(p^2)$ equation
in comparison with that obtained with the conventional ASCC equations .} 
\label{fig:N21chi4dq0.025_Qu_GtoF} 
\end{figure}
\begin{figure}[h]
 \centering 
 \begin{minipage}[h]{0.5\columnwidth}
  \centering
 \includegraphics[width=0.9\columnwidth]{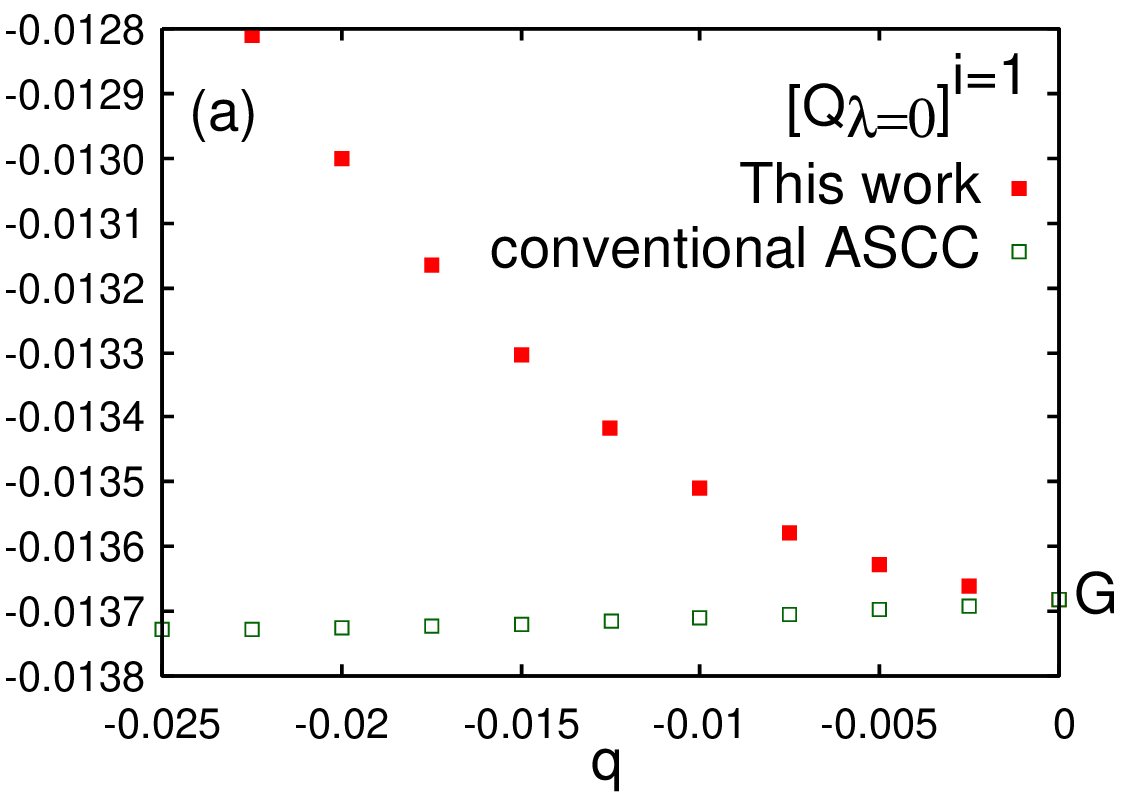}
  \label{fig:N21chi4dq0.025_Qu_G_1vs8}
 \end{minipage}
 \hspace{-2em}
 \begin{minipage}[h]{0.5\columnwidth}
\centering
 \includegraphics[width=0.9\columnwidth]{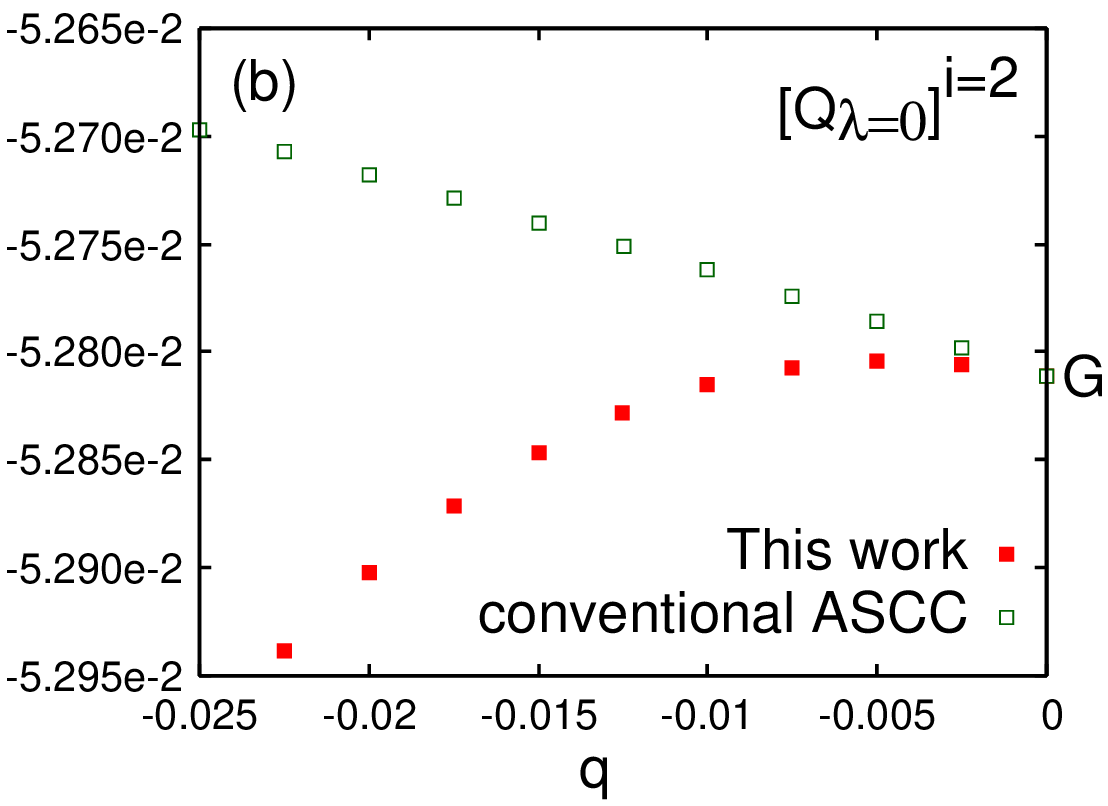}
  \label{fig:N21chi4dq0.025_Qu_G_1vs9}
  \end{minipage}
\caption{Same as Fig. \ref{fig:N21chi4dq0.025_Qu_GtoF}, but magnified near G.}
\label{N21chi4dq0.025_Qu_G_1vs89}
\end{figure}

Figure \ref{fig:N21chi4dq0.005_ATDHFASCC_paths}
shows the collective path obtained by solving the ASCC equations
without the $O(p^2)$ equation (the reformulated Villars equations)
for $\chi=4$  in comparison with that obtained by 
the conventional ASCC equations.
The former is obtained by connecting the path calculated from E to G and
that calculated F to G.
While $\theta_2$ is defined for $[-\pi, \pi]$,
we show the region $0^\circ \leq \theta_2\leq 90^\circ$
because there is a symmetry with respect to reflections at
$\theta_2=0$ and $\theta_2=\frac{\pi}{2}$.
We can see that the two calculated results coincides with each other in the
neighborhood of the saddle point, but the difference between the two
is noticeable in the region $30^\circ\lesssim
\theta_2\lesssim 50^\circ$.

We plot in Fig. \ref{fig:N21chi4dq0.005_locals}
the calculated results for
$\theta_{i=1,2}, \partial_qV, \omega^2_\lambda, \bm Q_{1}$ and the overlap (\ref{eq:overlap})
obtained by solving the ASCC equations without the $O(p^2)$ equation.
For the highest mode $\lambda=1$, we first solved the equations for $\lambda=0$ 
from the saddle point E or F to G, and subsequently solve the equations for $\lambda=1$ 
in the opposite direction from G to the saddle point.

In Fig. \ref{fig:N21chi4dq0.005_ATDHFASCC_V}, the collective potential $V(q)$
obtained with the ASCC equations with and without the $O(p^2)$ equation are compared.
Only the region $0\leq \theta_2\leq 180^\circ$ is plotted here.
The two calculated results almost coincides with each other.
In both of the calculations, the saddle point E ($\theta_2=0^\circ$) is chosen 
to be the origin $q=0$,
and the values of $q$ at the other E ($\theta_2=180^\circ$) are almost identical.
(The difference is too small to be distinguished in the figure.)

The calculated $\left[\bm Q_{\lambda=0}(q)\right]^{i=2}$
obtained in the two calculations are compared in
Fig. \ref{fig:N21chi4dq0.025_Qu_GtoF},
and Fig. \ref{N21chi4dq0.025_Qu_G_1vs89} is the enlarged view near G.
The ODE in the present approach
was solved from F to G while the conventional ASCC equations
were solved from G to F.
Although the calculated result obtained with the ODE from F to G reproduces
the RPA solution at G, the two calculated results
begin to deviate immediately as the point moves away from G.
This behavior contrasts with that near the saddle point F.
As seen in paper I, the solution to the ODE for $\bm Q_{\lambda=0}$
contains arbitrary constants that are not determined by the initial condition.
As as a prescription to avoid this arbitrariness, we pointed out a
possibility that one may use $\bm Q_{\lambda=0}(\delta q)$ determined by
the conventional ASCC equations.
The numerical results in Figs.\ref{fig:N21chi4dq0.025_Qu_GtoF} and \ref{N21chi4dq0.025_Qu_G_1vs89}
suggest that this prescription may not be satisfactory.





\begin{table}[!h]
 \caption{Excitation energies and parity of $(n_1, n_2)$ for $\chi=4$ .
ATDHF and ASCC stand for
the present approach and the conventional ASCC theory, respectively. 
 }
\label{table_Ex_chi4}
\centering
\begin{tabular}{ccccc}
\hline
%
ATDHF	&	ASCC	&	Exact	&  $n_1$ &	$n_2$ \\
\hline
0	&	0	&	0	&	even	&	even \\
1.431E-03&1.427E-03	&2.378E-03	&	odd	&	even \\
1.331	&	1.312	&	1.105	&	even	&	odd \\
1.343	&	1.323	&	1.113	&	odd	&	odd \\
3.372	&	3.331	&	3.478	&	even	&	even \\
3.462	&	3.417	&	3.515	&	odd	&	even \\
6.523	&	6.485	&	5.108	&	even	&	even \\
7.850	&	7.771	&	5.224	&	odd	&	even \\
5.130	&	5.090	&	5.459	&	even	&	odd \\
5.608	&	5.545	&	5.775	&	odd	&	odd \\
\hline
\end{tabular}
\end{table}

Table \ref{table_Ex_chi4} shows the calculated excitation energies for
$\chi=4$ in comparison with the exact solution.
The assignment of each level is based on the parity of the occupation
numbers for the level 1 and 2 ($n_1, n_2$).
In the three-level Lipkin model, the number parity of the occupation
number for each level is conserved.
The eigenstates are good parity states with respect to the occupation
number of each level.
When the total particle number $N$ is fixed,
the eigenstates fall into four sectors determined by
the parity of $(n_1,n_2)$ \cite{Meredith1988}.
This parity corresponds to the reflection symmetry of $\theta_2$:
the reflection $\theta_2\rightarrow \pi-\theta_2$ is associated with
the parity of $n_1$, 
while the reflection $\theta_2\rightarrow -\theta_2$ corresponds to
the parity $n_2$ \cite{Calixto2021, Mayorgas2023}.

\begin{figure}[h]
 \centering 
 \begin{minipage}[h]{0.5\columnwidth}
  \centering
 \includegraphics[width=0.9\columnwidth]{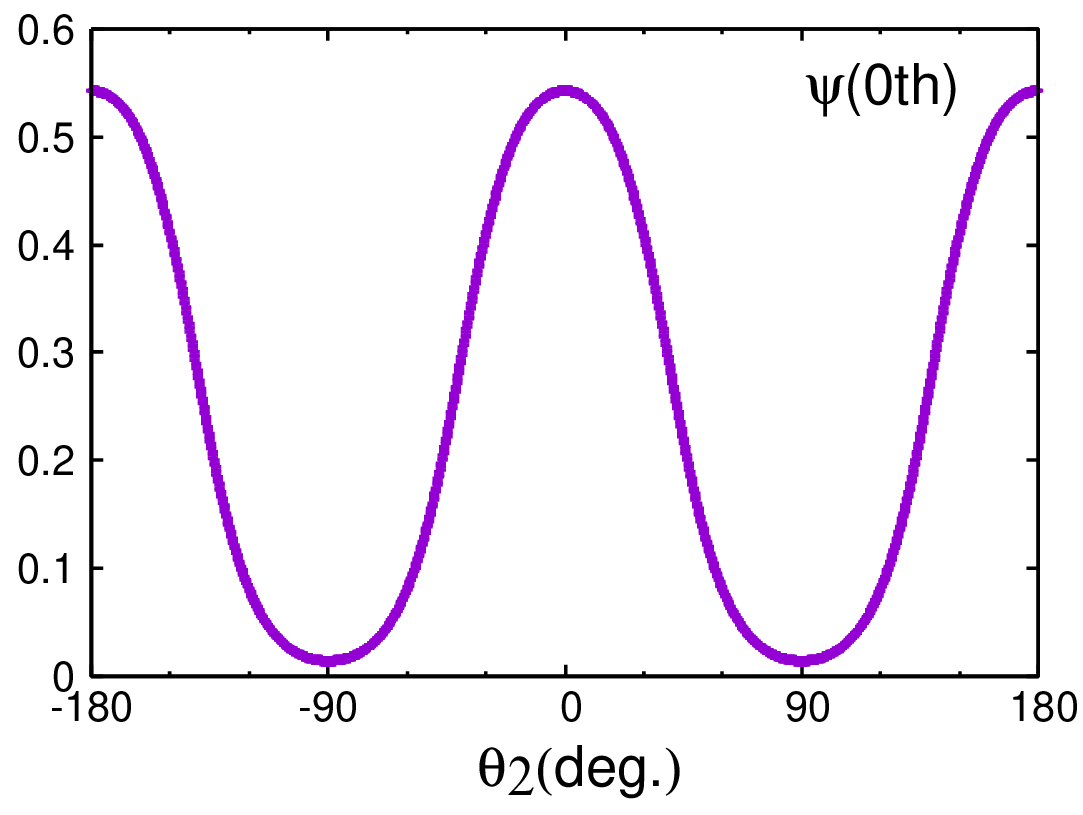}
    \label{fig:wf_N21chi4dq0.005_ATDHF_0th}
 \end{minipage}
\hspace{-2em}
 \begin{minipage}[h]{0.5\columnwidth}
  \centering
 \includegraphics[width=0.9\columnwidth]{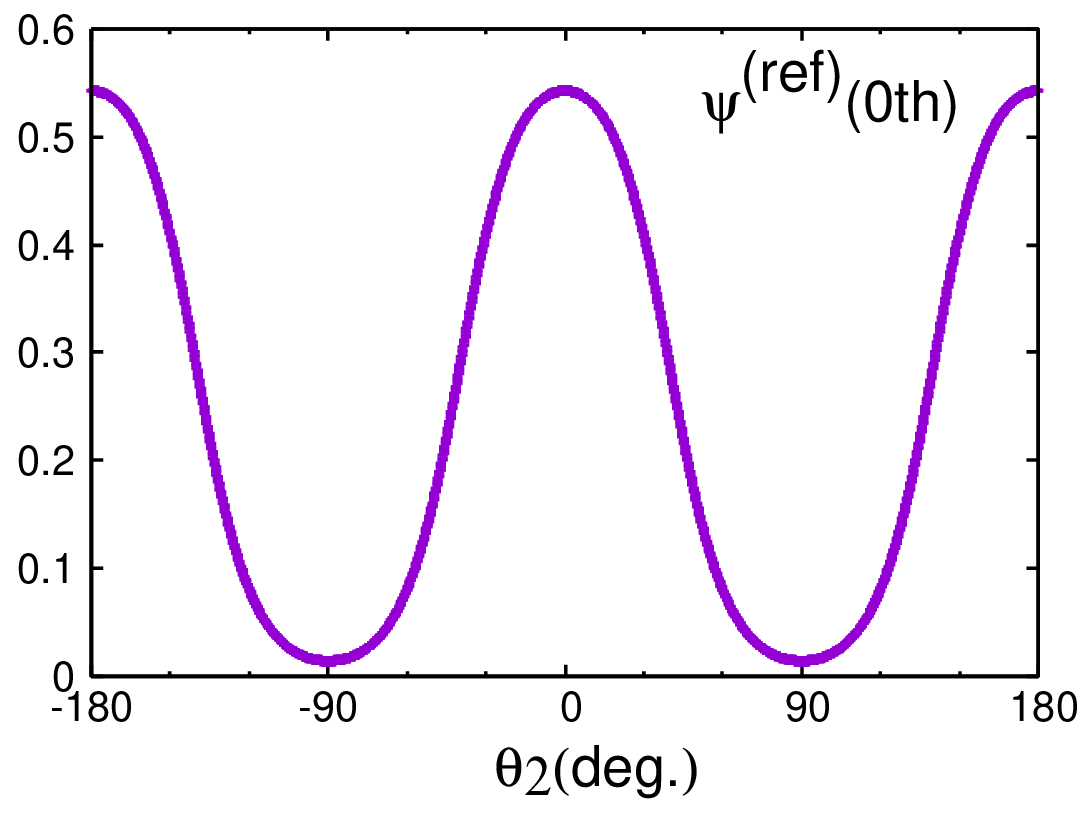}
    \label{fig:wf_N21chi4dq0.005_ATDHF_0th_n1refl}
 \end{minipage}
 \begin{minipage}[h]{0.5\columnwidth}
  \centering
 \includegraphics[width=0.9\columnwidth]{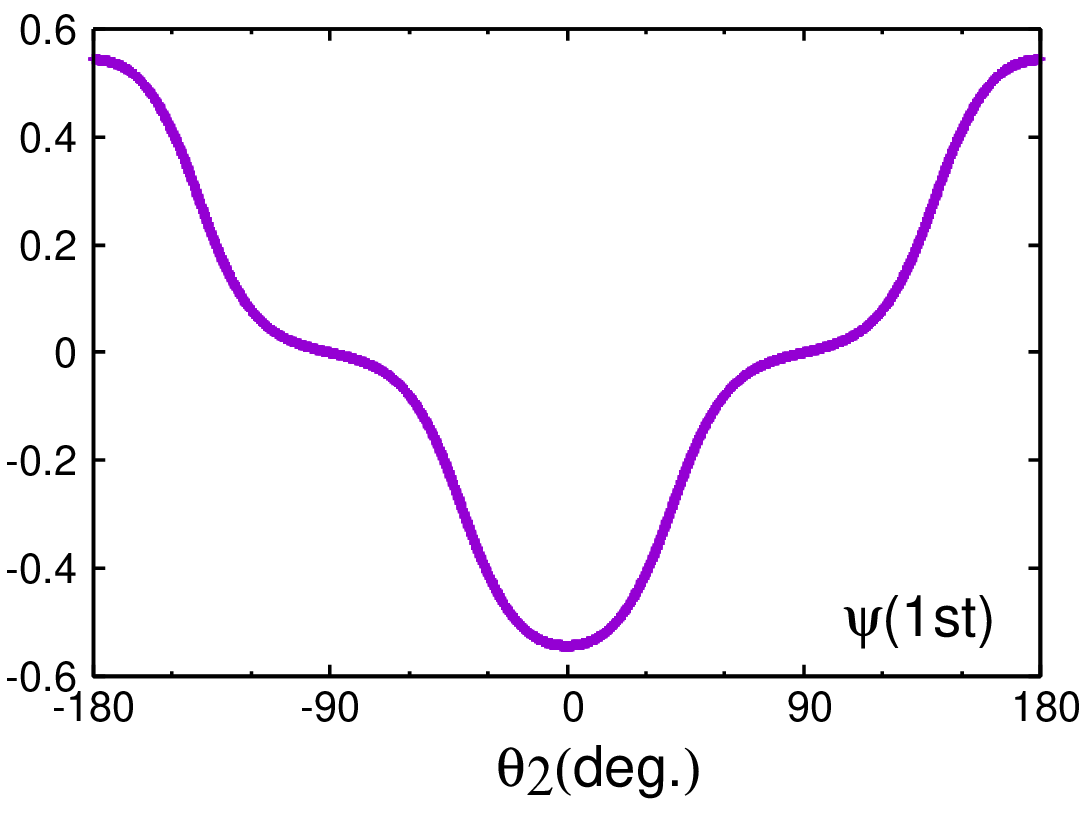}
    \label{fig:wf_N21chi4dq0.005_ATDHF_1st}
 \end{minipage}
\hspace{-2em}
 \begin{minipage}[h]{0.5\columnwidth}
  \centering
 \includegraphics[width=0.9\columnwidth]{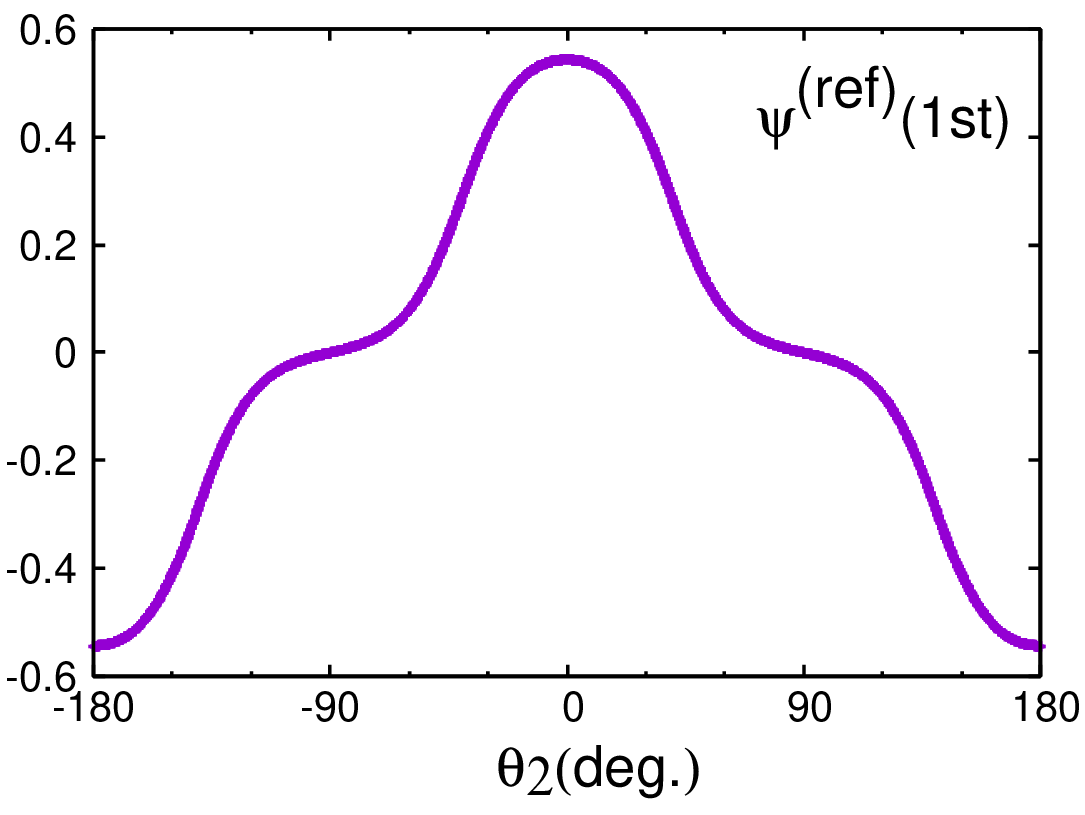}
    \label{fig:wf_N21chi4dq0.005_ATDHF_1st_n1refl}
 \end{minipage}
 \begin{minipage}[h]{0.5\columnwidth}
  \centering
 \includegraphics[width=0.9\columnwidth]{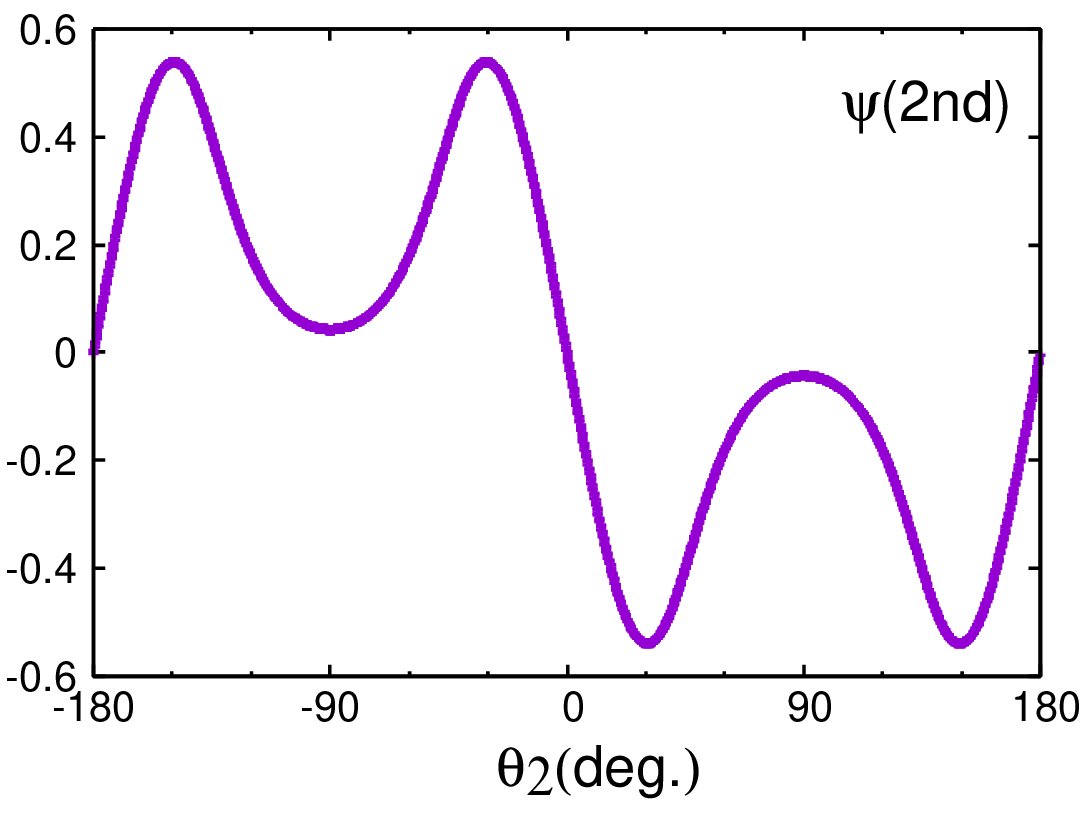}
    \label{fig:wf_N21chi4dq0.005_ATDHF_2nd}
 \end{minipage}
\hspace{-2em}
 \begin{minipage}[h]{0.5\columnwidth}
  \centering
 \includegraphics[width=0.9\columnwidth]{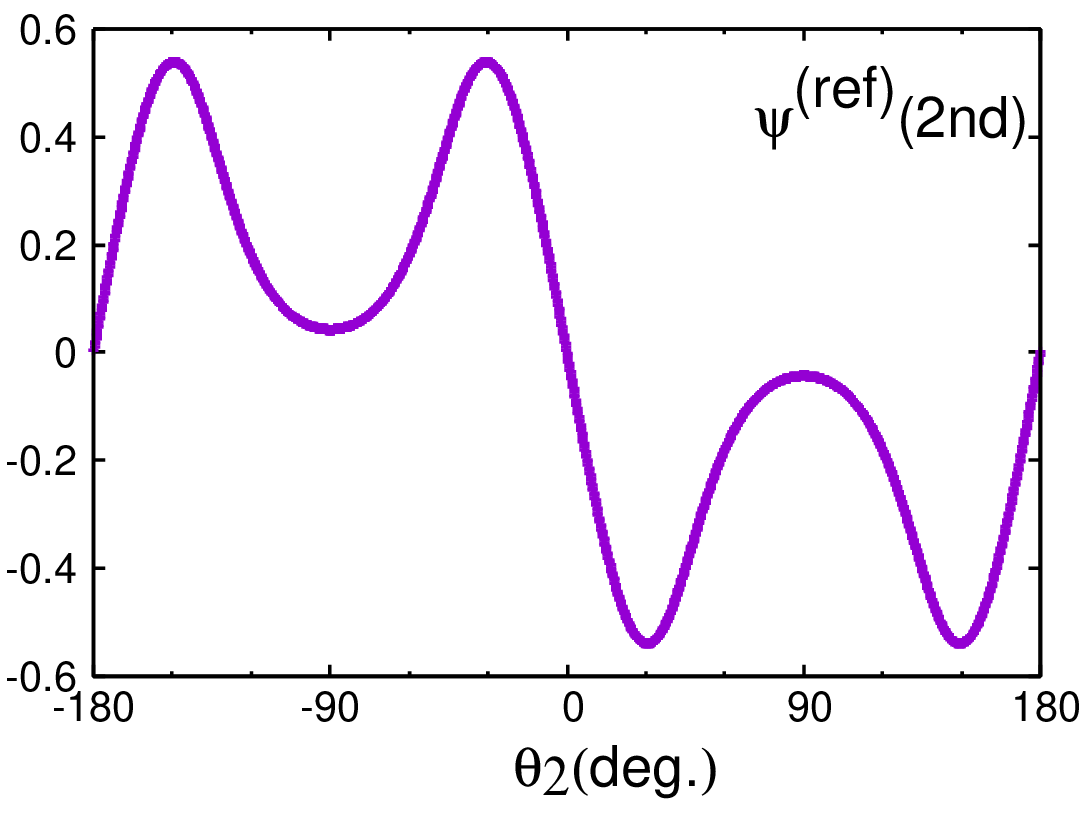}
    \label{fig:wf_N21chi4dq0.005_ATDHF_2nd_n1refl}
 \end{minipage}
 \begin{minipage}[h]{0.5\columnwidth}
  \centering
 \includegraphics[width=0.9\columnwidth]{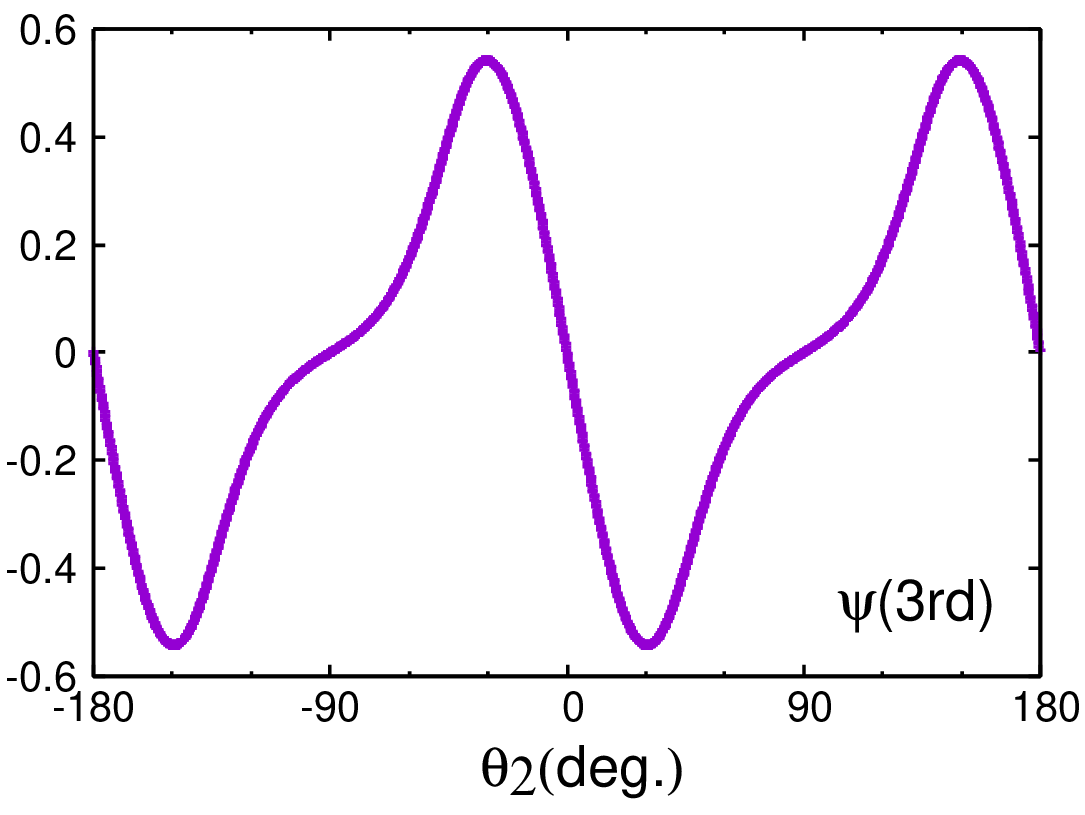}
    \label{fig:wf_N21chi4dq0.005_ATDHF_3rd}
 \end{minipage}
\hspace{-2em}
 \begin{minipage}[h]{0.5\columnwidth}
  \centering
 \includegraphics[width=0.9\columnwidth]{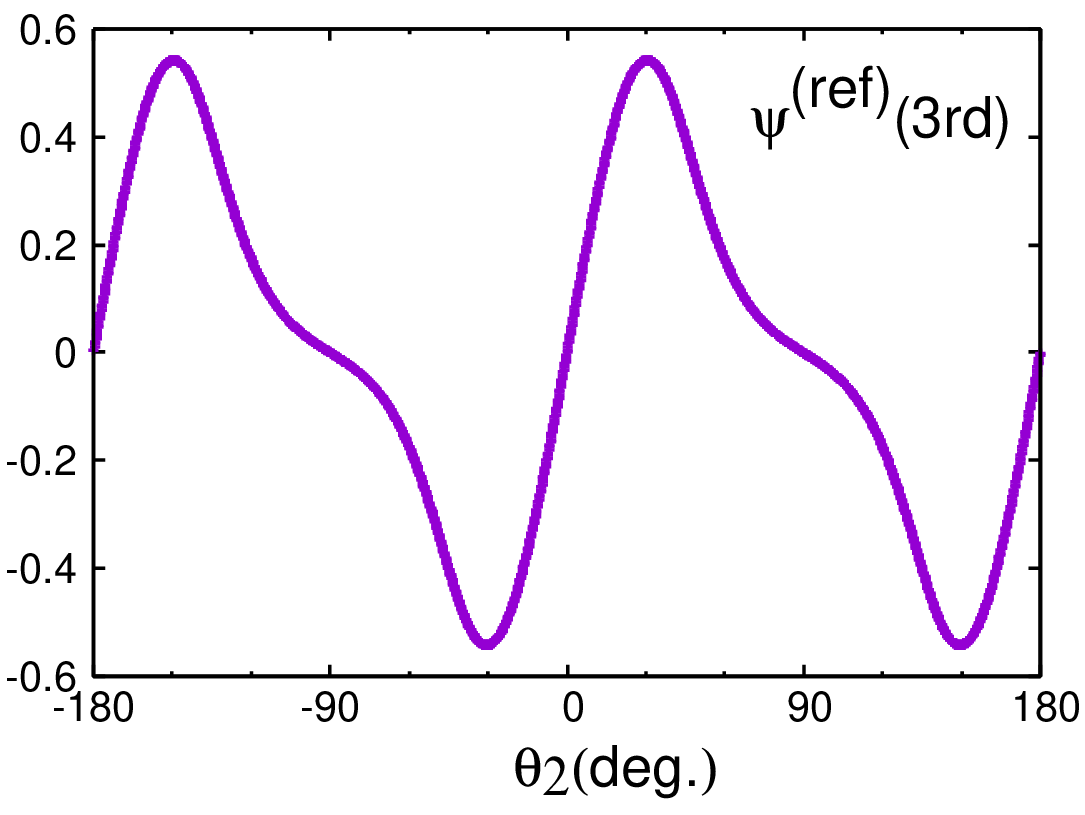}
    \label{fig:wf_N21chi4dq0.005_ATDHF_3rd_n1refl}
 \end{minipage}
 \caption{Collective wave functions $\phi_n(q(\theta_2))=\psi_n(\theta_2)$ (left) and
 their reflections $\psi^{\rm (ref)}(\theta_2)$ (right).}
\label{fig:wf_N21chi4dq0.005_ATDHF}
\end{figure}

We show the collective wave functions from the ground state the third
excited states obtained with the present approach
in Fig. \ref{fig:wf_N21chi4dq0.005_ATDHF}.
Here, although the collective wave functions are functions of $q$,
we plot them as functions of $\theta_2$, i.e.,  
\begin{align}
\phi_n(q(\theta_2))=\psi_n(\theta_2)
\end{align}
to see the reflection symmetry of each state.
Note that there is a one-to-one correspondence between $q$ and $\theta_2$,
which can be seen in Fig. \ref{fig:N21chi4dq0.005_locals}.
In the left column of Fig. \ref{fig:wf_N21chi4dq0.005_ATDHF}, we plot $\psi_n(\theta_2)$ 
while in the right column, we plot the reflected functions
$\psi_n(\pi-\theta_2)$ about $\theta_2=\pi/2$.
Since the domain $-\pi< \theta_2 \leq \pi$ implies
$0 \leq \pi-\theta_2 < 2\pi$,
we shift the region $(\pi, 2\pi)$ to
$(-\pi, 0)$ in the right column so that both columns share the same domain.
In other words, we plot in the right column
\begin{align}
\psi_n^{\rm (ref)}(\theta_2)=
 \begin{cases}
  \psi_n(\pi-\theta_2) \,\,\,(0 \leq \theta_2 \leq \pi)  \\
  \psi_n(\pi-\theta_2-2\pi)=\psi_n(-\pi-\theta_2) \,\,\,(-\pi < \theta_2 < 0)
 \end{cases}.
\end{align}
From the left column, 
one can see that
$\psi_{n=0,1}(\theta_2)$ are even under the reflection
$\theta_2\rightarrow -\theta_2$, while $\psi_{n=2,3}(\theta_2)$
are odd.
This reflection symmetry corresponds to the parity of $n_2$.
By comparing $\psi_n(\theta_2)$ with $\psi_n^{\rm(ref)}(\theta_2)$,
it is also seen that the zeroth and second states are even under the reflection about
$\theta_2=\pi/2$, while the first and third states are odd.
This reflection symmetry is associated with the parity of $n_1$.

As shown in Table \ref{table_Ex_chi4}, 
the excitation energies of the low-lying states 
obtained with the present approach and the
conventional ASCC theory agree closely.
This result can be expected from the calculated collective potential
shown in Fig. \ref{fig:N21chi4dq0.005_ATDHFASCC_V}.
Although the $n_2$-parities of the 6th-7th excited states and the 
the 8th-9th excited states are swapped relative to the exact solution,
the ATDHF/ASCC theory nonetheless reproduces the global structure of the
spectrum quite well, especially given its one-dimensional nature.
The close agreement between the excitation energies
from the present and conventional ASCC approaches suggest that
the conventional ASCC theory serves as a good prescription to
avoid the numerical instability in the ATDHF theory.


%
%

\begin{figure}[h]
\centering
\begin{minipage}[b]{0.5\columnwidth}
    \centering
    \includegraphics[width=0.9\columnwidth]{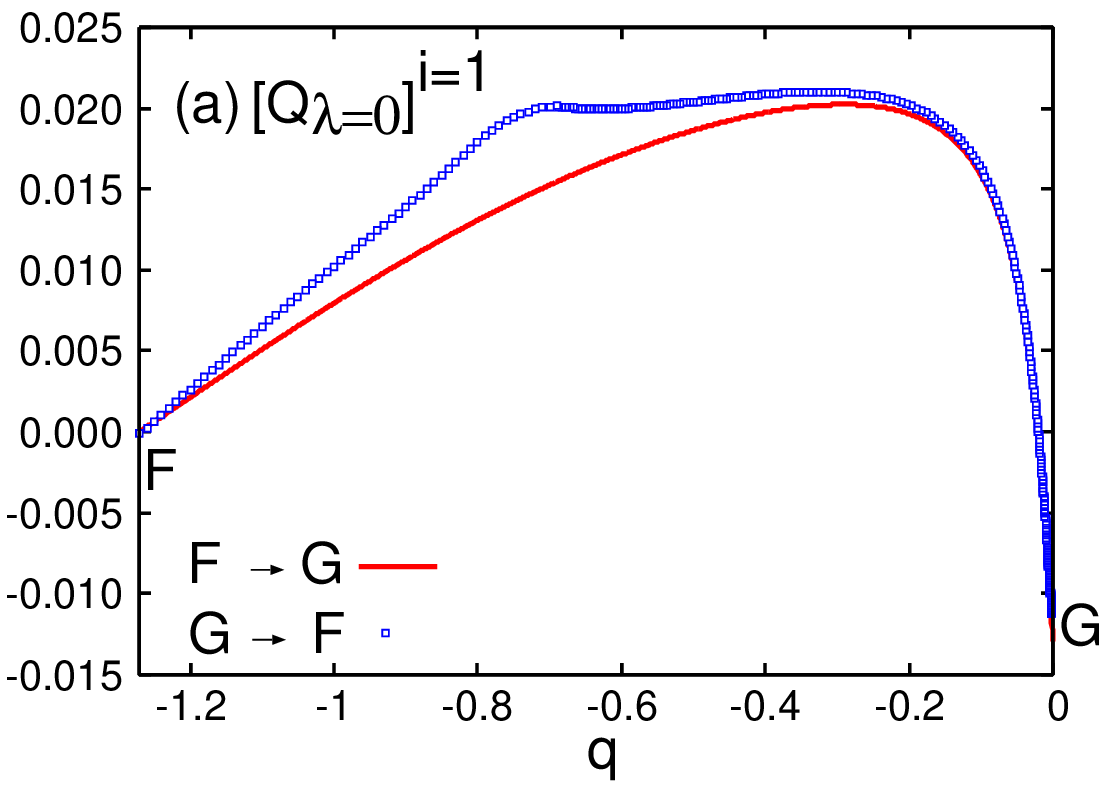}
    \label{fig:N21chi6dq0.0005_GtoF_1vs8}
\end{minipage}
\begin{minipage}[b]{0.5\columnwidth}
    \centering
    \includegraphics[width=0.9\columnwidth]{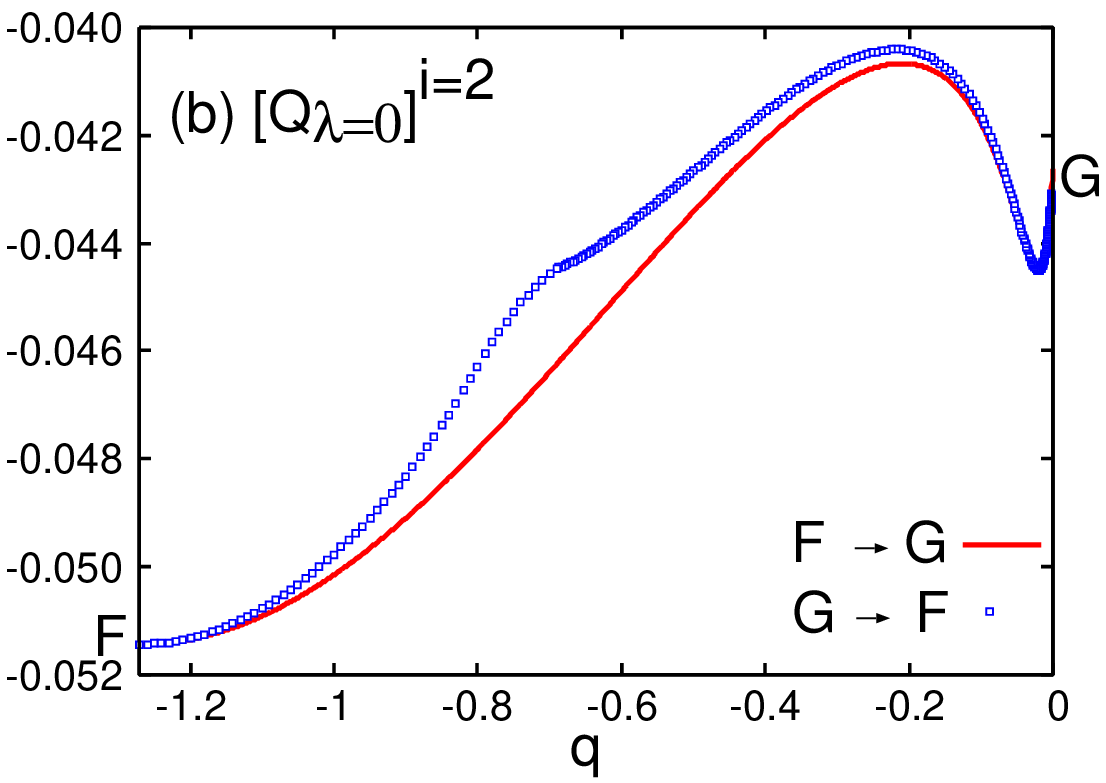}
    \label{fig:N21chi6dq0.0005_GtoF_1vs9}
\end{minipage}
 \caption{$\bm Q_{\lambda=0}(q)$
 calculated from G to F with $(n, \alpha, \beta, \delta q)=(6,3,2.0,-0.01)$ 
for $\chi=6$ in comparison with the result of
 the calculation from F to G. 
 }
\label{fig:N21chi6dq0.0005_GtoF_1vs89}
\end{figure}

\begin{figure}[h]
\centering
 \includegraphics[width=0.6\columnwidth]{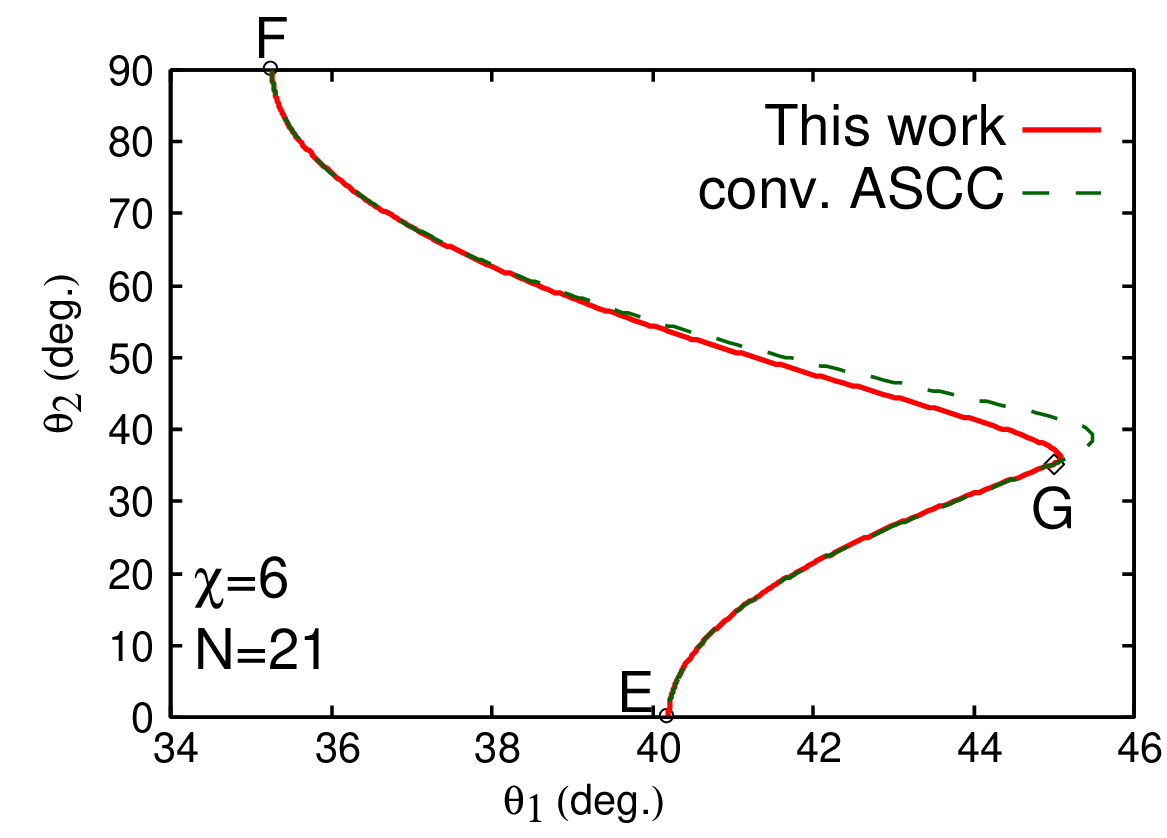}
 \caption{Comparison of the collective paths obtained with the ASCC
 equations with and without the $O(p^2)$ equation for $\chi=6$. }
\label{fig:N21chi6dq0.005_ATDHFASCC_paths}
\end{figure}

\begin{table}[!h]
 \caption{Excitation energies and
parity of $(n_1, n_2)$ 
 for $\chi=6$.}
\label{table_Ex_chi6}
\centering
\begin{tabular}{ccccc}
\hline
%
ATDHF	&	ASCC	&	Exact	&  $n_1$ &	$n_2$ \\
\hline
0	&	0	&	0	&	even	&	even \\
3.67E-03&	6.45E-03&	4.53E-03&	odd	&	even	\\
0.889	&	0.878	&	0.603	&	even	&	odd	\\
0.900	&	0.890	&	0.611	&	odd	&	odd	\\
3.77	&	3.74	&	4.20	&	even	&	even	\\
3.84	&	3.81	&	4.23	&	odd	&	even	\\
6.11	&	6.08	&	6.89	&	even	&	odd	\\
6.47	&	6.44	&	7.12	&	odd	&	odd	\\
8.19	&	8.16	&	7.35	&	even	&	even	\\
9.39	&	9.33	&	7.60	&	odd	&	even	\\
 \hline
\end{tabular}
\end{table}

Finally, we briefly present the results for $\chi=6$.
We show $\bm Q_{\lambda=0}(q)$ calculated from G to F
in Fig. \ref{fig:N21chi6dq0.0005_GtoF_1vs89},
the comparison of the collective paths in
Fig. \ref{fig:N21chi6dq0.005_ATDHFASCC_paths},
and the excitation energies in Table \ref{table_Ex_chi6}.
Also in the case of $\chi=6$, the difference between the excitation
energies obtained with the present and conventional ASCC approaches is small.
In this case, the parity of $(n_1, n_2)$ of each state has been perfectly
reproduced for the states shown in Table \ref{table_Ex_chi6}.


\section{Concluding remarks}

In this paper, we have investigated the numerical instability of the Villars ATDHF equation
rewritten into the ODE for the collective-coordinate operator $\hat Q$ 
at non-equilibrium points of the collective potential.
In paper I, we have seen that some of arbitrary constants $c_{\lambda
i}$ in the general
solution around an equilibrium point remain undermined by the initial condition, depending on
the potential curvature and the mode of interest, which can be a source
of the numerical instability.
In this paper we have seen that, even if the degrees of freedom of such arbitrary constants are fixed, numerical instability can occur because the numerical errors grow with each step of
integration, depending on the potential gradient and the mode of
interest.
We have proposed a possible algorithm for solving the ODE for $\hat
Q(q)$ from a potential minimum to a saddle point to determine the
collective path and shown that the ODE for $\hat Q_{\lambda =0}(q)$
can be solved from the minimum to the saddle point 
with the algorithm in the case of the three-level Lipkin model.
We have seen that the excitation energies obtained with
present and conventional approaches are almost identical,
which suggests that the conventional ASCC theory serves as
 a good prescription to avoid the numerical instability in the ATDHF theory.
As mentioned in Sec. 1, this work is the first step toward the application of the ASCC theory
with $\hat Q^{(2)}(q)$ to realistic systems.
In the following, we briefly outline several directions for future work.

First, although we have outlined a possible algorithmic approach to solve
the ODE for $\hat Q(q)$ and determine the collective path,
the algorithm presented in this paper may not necessarily be optimal in terms of efficiency.
For example, in stage I,
the parameters for the step sizes and the step numbers were determined through trial and error. 
Developing more efficient and robust algorithms is left for future investigation.
%
%

Second, in this paper, we have considered the ATDHF/ASCC theories without
the pairing correlation.
We have compared the numerical results obtained
by solving the ASCC equations with and without the $O(p^2)$ equation
and seen that the difference between the numerical results obtained
the two ASCC approaches is small.
However, this may not necessarily be the case when the pairing
correlation is included.
The extension including the pairing correlation as well as $\hat Q^{(2)}$
is an important task.

Third, the model we have employed here is two-dimensional. 
In the general case with the dimension $D>2$,
there are intermediate modes that are neither the lowest nor the highest modes.
For an intermediate mode, 
regardless of whether the integration is performed in the uphill or downhill
direction,
the calculated value always contains other modal components
that grow with each step of integration.
The development of algorithm for solving the ODE for intermediate modes
is left for future work.

Finally, in this paper, we have performed numerical experiments for  the ASCC theory
without $\hat Q^{(2)}$.
As shown in this series of papers,
the ODE for $\bm Q^{(1)}_\lambda$ in the case with $\hat Q^{(2)}$
is of the same form as that in the case without $\hat Q^{(2)}$.
Therefore, the algorithm presented in this paper may be applicable to
the ASCC theory with $\hat Q^{(2)}$.
The application to the ASCC theory with $\hat Q^{(2)}$ 
will be reported in a forthcoming paper.

\section*{Acknowledgments}
This work was supported by JSPS KAKENHI Grant Number JP21K03563.


\appendix

\section{Integration from a potential maximum}

\begin{figure}[tb]
 \centering 
 \begin{minipage}[h]{0.5\columnwidth}
  \centering
 \includegraphics[width=0.9\columnwidth]{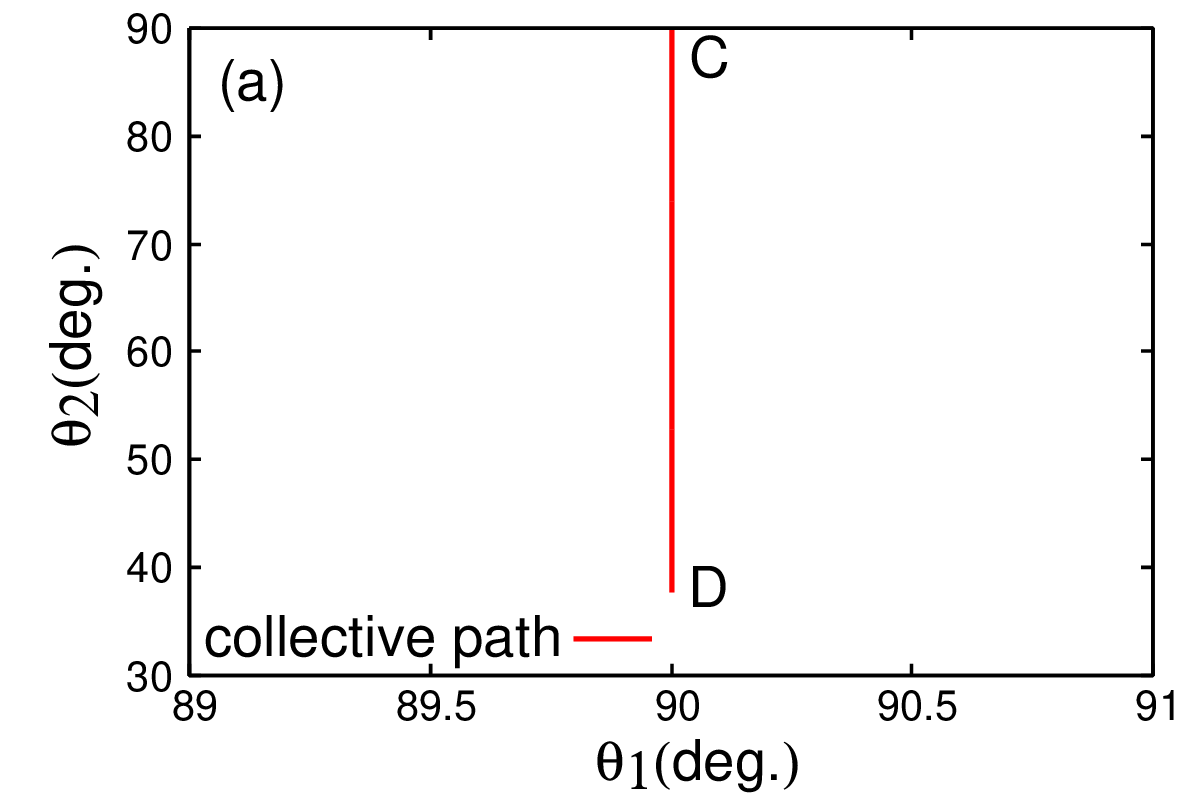}
    \label{fig:N21chi4dq0.01_CtoD_path}
 \end{minipage}
 \hspace{-2em}
 \begin{minipage}[h]{0.5\columnwidth}
\centering
 \includegraphics[width=0.9\columnwidth]{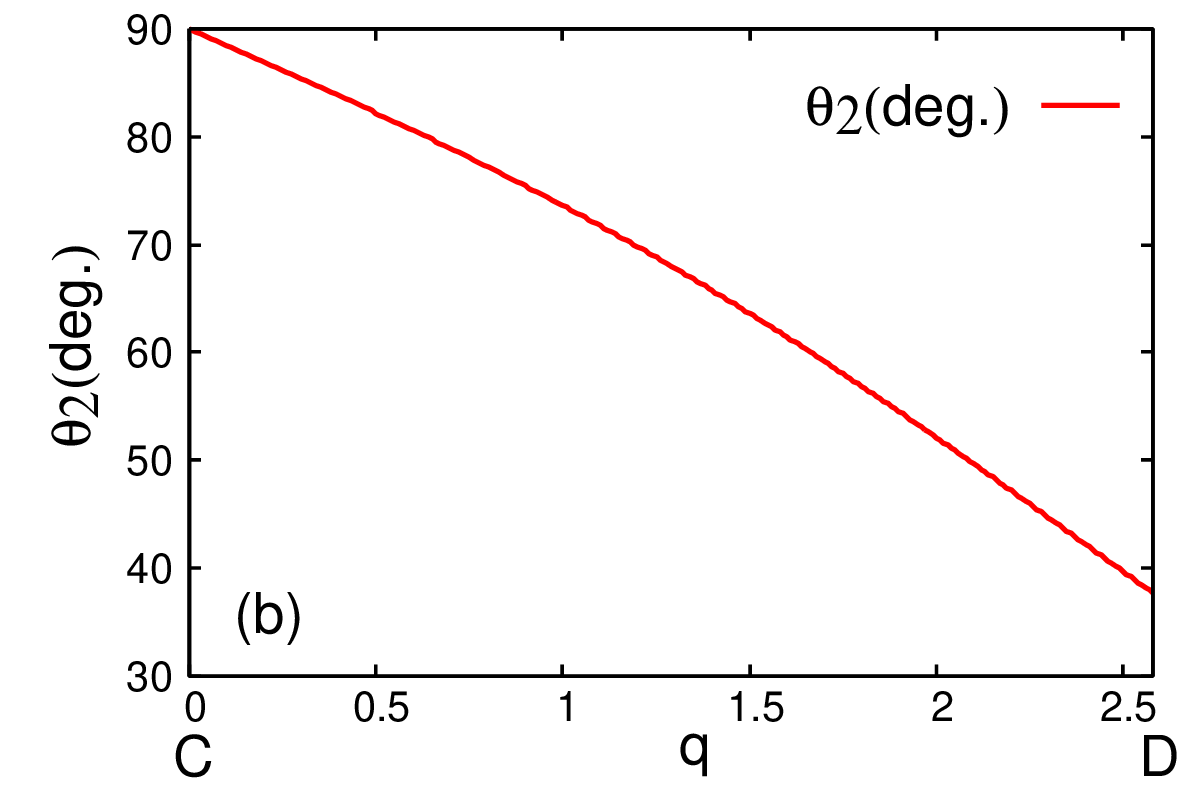} 
  \label{fig:N21chi4dq0.01_CtoD_theta2} 
 \end{minipage}
 \begin{minipage}[h]{0.5\columnwidth}
  \centering
 \includegraphics[width=0.9\columnwidth]{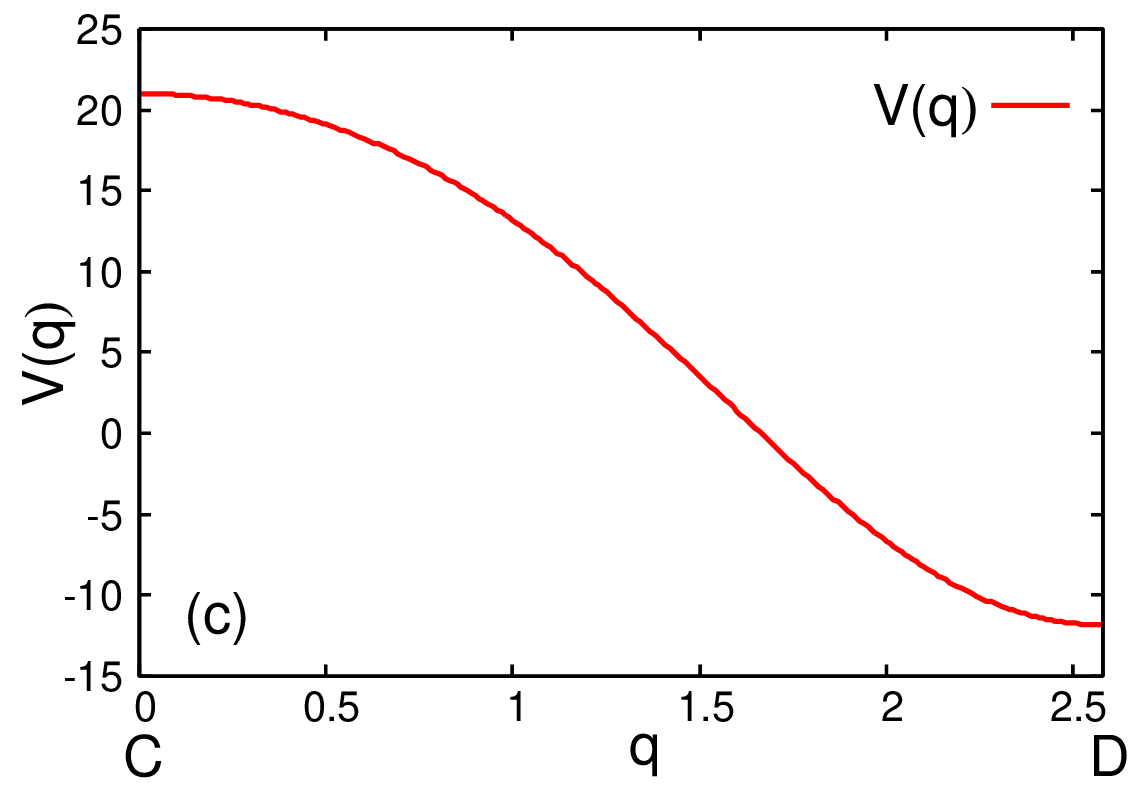}   
    \label{fig:N21chi4dq0.01_CtoD_V}   
 \end{minipage}
 \hspace{-2em}
 \begin{minipage}[h]{0.5\columnwidth}
\centering
 \includegraphics[width=0.9\columnwidth]{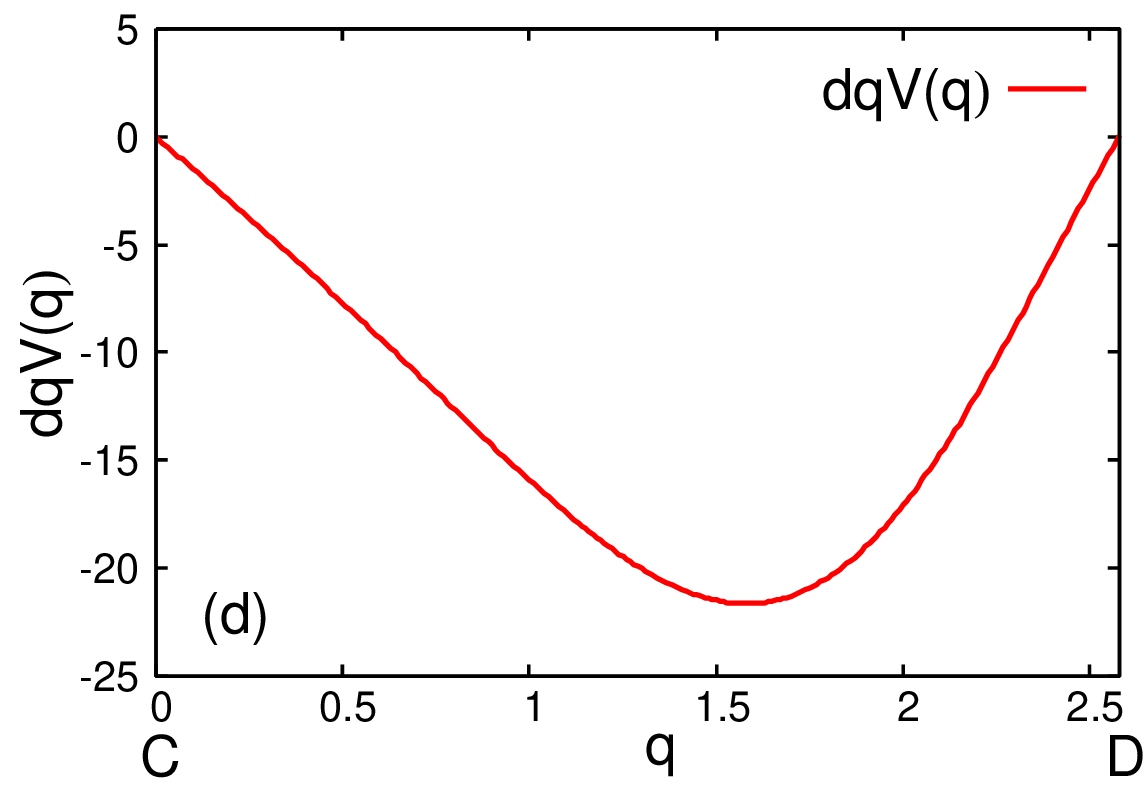}   
    \label{fig:N21chi4dq0.01_CtoD_dqV}   
 \end{minipage}
 \begin{minipage}[h]{0.5\columnwidth}
  \centering
 \includegraphics[width=0.9\columnwidth]{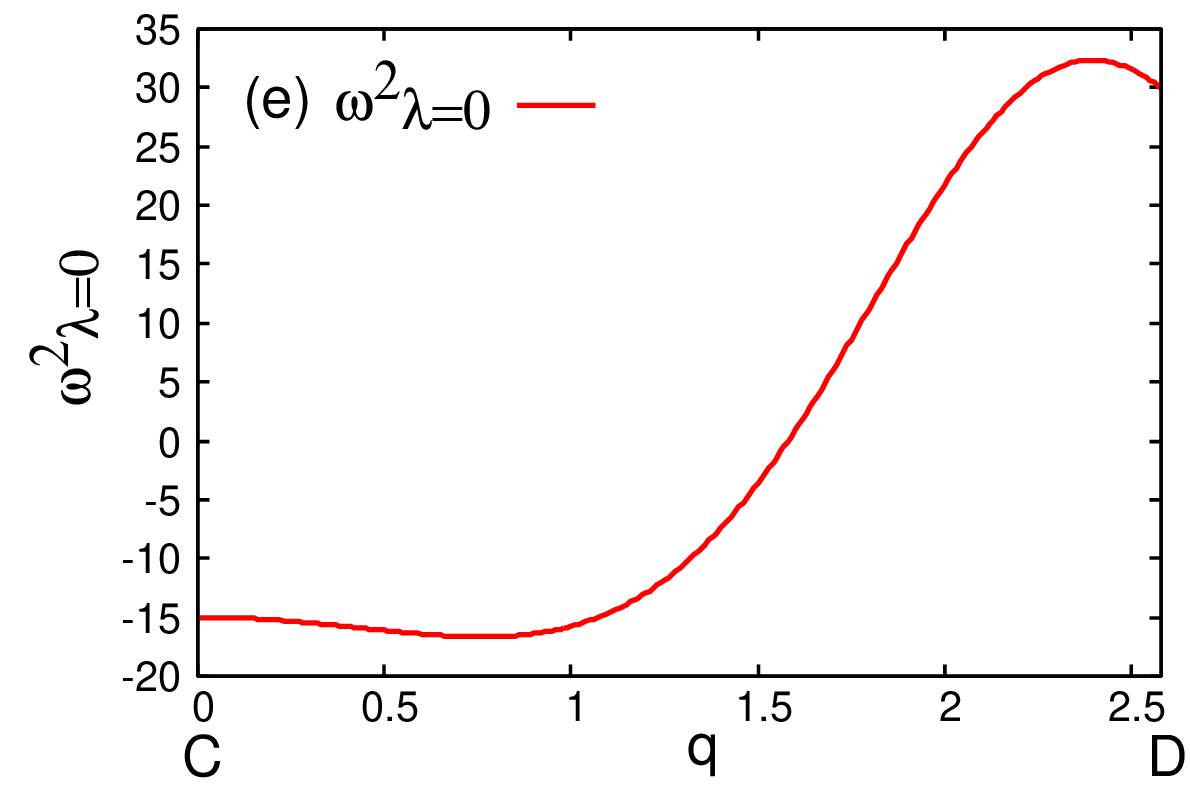}   
    \label{fig:N21chi4dq0.01_CtoD_omega2_0th}   
 \end{minipage}
 \hspace{-2em}
 \begin{minipage}[h]{0.5\columnwidth}
\centering
 \includegraphics[width=0.9\columnwidth]{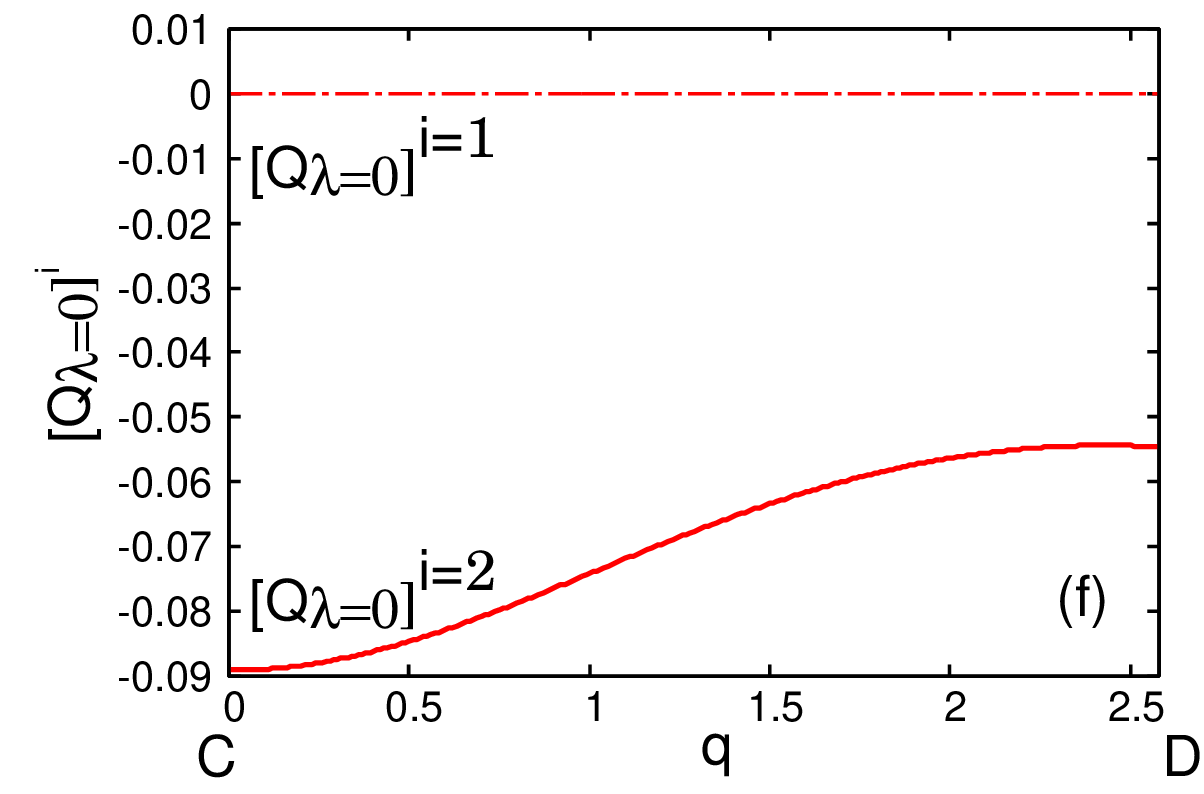}   
    \label{fig:N21chi4dq0.01_CtoD_Q_0th}   
 \end{minipage} 
 \caption{Calculated results obtained with the integration from the
 maximum C to the saddle point D:
(a) the collective path, (b) $\theta_2(q)$, (c) $V(q)$, (d) $\partial_qV(q)$, (e) $\omega_{\lambda=0}^2(q)$, and (f) $\bm Q_{\lambda=0}(q)$. }
\label{fig:CtoD}
\end{figure}

Here, we show the numerical results of the calculation from the maximum C
for the lowest mode $\hat Q_{\lambda=0}$.
In this calculation, we have employed the fixed step size $\delta q=0.01$.
In paper (I), we have seen that the solution around a maximum is unique,
which is not consistent with Ref. \cite{Mukherjee1981}.
In this calculation, we used the backward Euler formula from $q=0$ to $q=\delta q$ and 
the trapezoidal formula (AM2) for $q>\delta q$, respectively.
We did not observe numerical instability through the calculation and
obtained the results shown in Fig. \ref{fig:CtoD}.
The obtained collective  path connects the maximum C and the saddle
point D.
This numerical result supports the conclusions on the uniqueness of the
solution and the stability of the computation in papers (I) and (II).

\end{document}